\documentclass[
    reprint,
    aps,
    prl,
    superscriptaddress,
    amsmath,
    amssymb,
    floatfix,
    nofootinbib
]{revtex4-2}

\usepackage[normalem]{ulem}

\usepackage{graphicx}
\usepackage{bm}
\usepackage{dcolumn}
\usepackage{xcolor}
\usepackage[colorlinks=true,
            linkcolor=blue,
            citecolor=blue,
            urlcolor=blue]{hyperref}

\usepackage{bbm}
\usepackage{subfiles}
\usepackage{subcaption}
\usepackage{caption}

\usepackage{cancel}
\usepackage{slashed}
\usepackage{multirow}
\usepackage{ulem}
\usepackage{myfuncs}

\begin{document}

\title{Direct Detection of Atomic Dark Matter}

\author{Zackaria Chacko}
\email{zchacko@umd.edu}
\affiliation{Maryland Center for Fundamental Physics, Department of Physics, University of Maryland, College Park, MD 20742, USA}

\author{David Curtin}
\email{d.curtin@utoronto.ca}
\affiliation{Department of Physics, University of Toronto, Toronto, Ontario M5S 1A7, Canada}

\author{Ina Flood}
\email{iflood@umd.edu}
\affiliation{Maryland Center for Fundamental Physics, Department of Physics, University of Maryland, College Park, MD 20742, USA}

\author{Michael Geller}
\email{micgeller@tauex.tau.ac.il}
\affiliation{School of Physics and Astronomy, Tel Aviv University, Tel-Aviv 69978, Israel}

\author{Keegan Humphrey}
\email{keegan.humphrey@mail.utoronto.ca}
\affiliation{Department of Physics, University of Toronto, Toronto, Ontario M5S 1A7, Canada}

\author{Yuhsin Tsai}
\email{ytsai3@nd.edu}
\affiliation{Department of Physics and Astronomy, University of Notre Dame, South Bend, IN 46556}

\date{\today}

\date{\today}

\begin{abstract}

We conduct the first systematic study of direct detection of atomic dark matter (aDM). 
We consider a framework in which aDM makes up a subcomponent of the total dark matter density, and where the Standard Model (SM) interacts with the dark sector through kinetic mixing between the photon and the dark photon. 
To account for
the large astrophysical variation in possible aDM distributions in the Milky Way,
we adopt benchmarks for limiting cases where
the aDM forms an atomic halo, an ionized halo, or an ionized disk.
In most of parameter space, we expect the aDM in our Milky Way to be ionized.
Cooling rates that are similar to or faster than the SM 
then favor the ionized disk distribution.
For this case, we find that dark electrostatic plasma effects arising from gravitational focusing and collisional capture of aDM by the Earth and Sun play an important role. These celestial bodies can support a macroscopic dark electrostatic potential that repels dark protons while attracting dark electrons. As a result, the  sensitivity of direct detection experiments is altered by orders of magnitude compared to the naive estimates, greatly enhancing the signal for dark electrons while suppressing that of dark protons. 
Slow cooling rates favor an ionized halo distribution, which predicts very fast dark electrons and hence excellent reach for direct detection.
For a dark gauge coupling larger than its electromagnetic counterpart in the SM, there is a window where an atomic halo is the most likely distribution. For this case, we present direct detection constraints that incorporate the effects of dark atomic form factors and the mean free path in the galaxy.

\end{abstract}

\maketitle

\textbf{Introduction --- }
The nature of the particles that constitute dark matter (DM) is perhaps the most important open question in fundamental physics. The answer to this question has deep implications for cosmology, astrophysics, and particle physics. 
Numerous experiments have been conducted for the purpose of detecting DM and discovering its properties. These include an array of direct detection (DD) experiments, indirect detection experiments, and searches at beam dumps and colliders. Although these experiments have been successful in ruling out much of the parameter space of many well-motivated models (see \cite{cirelli2025darkmatter,yu20252024tasilecturesdark}
and references therein), there has been, as of yet, no confirmed discovery of DM. 

An attractive class of DM models is based on theories that contain dark analogs of the proton, electron, and photon, with the dark proton and dark electron together constituting a subcomponent of DM. This framework has been labeled ``atomic DM" (aDM)~\cite{kaplan2010atomic}, and is 
well motivated both from a top-down perspective, most notably by neutral naturalness~\cite{Chacko:2005pe, Chacko:2016hvu, Craig:2016lyx,Barbieri:2016zxn,Farina:2015uea,Alonso-Alvarez:2023bat} and Nnaturalness~\cite{Arkani-Hamed:2016rle}, as well as from a bottom-up perspective by analogy to the structure of the Standard Model (SM)~\cite{Blinnikov:1982eh} and apparent tensions between simulations of cold, non-interacting DM and data on dwarf galaxy scales~\cite{Bullock:2017xww,Governato:2009bg,Garrison_Kimmel_2019,Relatores_2019}.
aDM can give rise to a rich set of cosmological and astrophysical signals~\cite{Chacko:2018vss,Bansal:2021dfh,Bansal:2022qbi, Barron:2025dys,Barron:2026nks,Curtin:2019lhm, Curtin:2019ngc, Curtin:2020tkm,Hippert:2021fch,Armstrong:2023cis, Zu:2023rmc,Cabral:2026tjb,Roy:2023zar,Gemmell:2023trd,Roy:2024bcu, Vogel:2013raa,Shandera:2018xkn,Ryan:2021dis,Gurian:2021qhk,Ryan:2021tgw,Gurian:2022nbx,Singh:2020wiq,MandacaruGuerra:2026zqk}. 
For a clear review of aDM, see Ref.~\cite{Cline:2021itd}. In general, we expect the photon and its dark counterpart to mix kinetically~\cite{Holdom:1985ag, Gherghetta:2019coi}. Such a photon portal interaction could allow aDM to be discovered in DD experiments~\cite{Foot:2010hu,Cline:2012is, Chacko:2021vin,Iles:2024zka,Braat:2025jvg}, (see also \cite{Kaplan:2011yj,Fan:2013bea}).

Since aDM has self-interactions, it can form bound states and can cool by emitting dark photons. Its dynamics in our Milky Way could therefore be as complicated as the dynamics of baryons~\cite{Fan:2013yva, Fan:2013tia,Ghalsasi:2017jna,Gemmell:2023trd,Roy:2024bcu,MandacaruGuerra:2026zqk}.
The distribution of aDM in the Milky Way depends on the parameters of the theory. 
If dark recombination is efficient, the aDM is in the form of dark atoms prior to galaxy formation. 
For some range of aDM parameters, the binding energy may then be so high, or the atomic scattering so infrequent, that the dark protons and electrons in the galaxy continue to remain bound in atoms, retaining the same halo distribution as the primary cold DM component. 
Alternatively, if dark recombination is inefficient, or
if the binding energy is small and atomic scattering efficient, the aDM will either remain ionized, or become
ionized during the process of galaxy formation. 
In that case, depending on the parameters of the model, the aDM may have cooled so slowly that it remains in an ionized halo, or cooled rapidly to form an ionized dark disk.

In this letter, we perform a first systematic study of the reach of current and near-future DD experiments for aDM via the photon portal. 
We analyze the limiting cases when the aDM distribution in the Milky Way is in the form of an ionized halo, an atomic halo, or an ionized disk. 
We find that across most of parameter space, the aDM in the Milky Way is ionized. However, there is a window of parameter space corresponding to larger values of the dark gauge coupling such that the dark fine structure constant is larger than its electromagnetic counterpart in the SM, $\alpha_D > \alpha_{em}$, where dark recombination is efficient and atoms are not ionized during galaxy formation, either due to the large atomic binding energy or the infrequency of inter-atomic scattering.
For this case, we present DD projections that include the screening effects of the dark atomic form factor and the impact of the mean free path in the galaxy on the velocity distribution. 

If aDM is ionized but cools inefficiently, the resulting ionized halo predicts very fast dark electrons, and we can hence demonstrate excellent reach at DD experiments. 
The reason for this is that, in an ionized dark plasma in local thermal equilibrium, the dark electron population has a boosted velocity dispersion relative to the dark protons.

The ionized disk case is the most motivated for the wide range of parameters for which the dark %
gauge coupling is comparable to or smaller than its electromagnetic couterpart in the SM,
and the aDM cooling rate is faster than or comparable to the SM~\cite{Chacko:2021vin}. Simulations have confirmed that a dark disk generally forms under those circumstances~\cite{Roy:2024bcu}. 
While the precise parameters of the dark disk as a function of aDM parameters are unknown in general, we study the benchmark case of a dark disk comoving with the Sun, where the characteristic velocity is entirely dominated by the local stellar velocity dispersion, $v_0 = 20~\mathrm{km/s}$~\cite{Dehnen:1997cq,Lopez-Santiago:2006kjq}.
This is a physically motivated worst-case scenario for DD since it minimizes the local aDM velocity. However, discovery is still possible because of the boosted velocity dispersion of the dark electron population relative to that of the dark protons.
DD of dark electrons in electron recoil experiments is therefore one of the most promising discovery opportunities for aDM, with a reach that is highly sensitive to the dark electron velocities.

Our analysis of the ionized disk case reveals that long-range dark photon interactions, via dark electrostatic plasma effects, can significantly modify the aDM velocity distribution at the Earth's surface. 
This is because, when the aDM is ionized with slow velocity dispersion (less than or comparable to the escape velocity of the Sun or Earth at the Earth's surface), 
the dark plasma responds to both the gravitational potential of celestial bodies and the capture of aDM particles.
Previous analyses~\cite{Chacko:2021vin} neglected gravity and hence missed this effect.
As a result, the  sensitivity of electron-recoil DD experiments to dark electrons can be increased by orders of magnitude in the cross section.

\textbf{The aDM Framework --- }
The minimal particle content of an aDM model~\cite{kaplan2010atomic} consists of a dark proton, dark electron, and dark photon, which we denote as $p_D$, $e_D$, and $A^\mu_D$, respectively. The Lagrangian takes the form,
\begin{align}
    \mathcal{L_D} = & - \frac{1}{4} F^{\mu \nu}_DF_{\mu \nu, D} %
    + \bar p_D ( i \slashed{\partial } + g_D \slashed{A}_D - m_{p_D} ) p_D \nonumber \\
    & + \bar e_D ( i \slashed{\partial } - g_D \slashed{A}_D - m_{e_D} ) e_D \;.
\end{align}
 In this expression, $F^{\mu \nu}_D$ represents the dark photon field strength and $g_D$ the dark gauge coupling constant. We assume that the dark proton is much heavier than the dark electron, $m_{p_D} \gg m_{e_D}$. Our primary focus is on the range $10^{-4} \leq m_{e_D}/m_{p_D} \leq 10^{-2}$. We further assume that the surviving aDM population takes the form of an asymmetric relic of dark protons and electrons with net zero dark electric charge. Efficiently annihilating away the symmetric component motivates $m_{p_D} \lesssim 10~\mathrm{TeV}$ (see, e.g., the review in Ref.~\cite{cirelli2025darkmatter}). However, we show sensitivity projections for $m_{p_D}$ up to 1 PeV for illustration, with the understanding that dark protons this heavy may require additional mechanisms to deplete the symmetric component.
 
 We include in the Lagrangian a term that gives rise to kinetic mixing~\cite{Holdom:1985ag} between the SM photon and the dark photon,
\begin{align}
    \mathcal{L_{\rm int}} = &  - \frac{\epsilon}{2} F_{\mu\nu} F_D^{\mu\nu}  \;.
\end{align}
The mixing is controlled by the dimensionless parameter $\epsilon$. In our framework, this is the only non-gravitational interaction between the SM and the aDM fields. The DD cross section depends on the combination $\kappa \equiv \epsilon g_D/e$, which is constrained to be small by astrophysical and cosmological considerations~\cite{Vogel:2013raa,Fung:2023euv}. 
For an ultraviolet completion of aDM which includes chiral matter at the Planck scale, naive dimensional analysis suggests that higher-loop graviton exchange generates $\epsilon \sim 10^{-13}$~\cite{Gherghetta:2019coi}. Our results suggest that even mixings this small may be within the ultimate reach of DD experiments.

To characterize aDM, we need two additional cosmological parameters. The first is the ratio $\xi$ of the dark sector temperature $T_D$ to the SM photon temperature $T_{\rm SM}$ in the early Universe, $\xi \equiv T_D/T_{\rm SM}$. The efficiency of dark recombination depends on this parameter, which is bounded from above by the cosmological limits on dark radiation. The second parameter is the fraction of DM in aDM, denoted by $f_D$. This is generally taken to be $f_D \lesssim 0.2$ to satisfy bounds on DM self-interactions from the Bullet Cluster~\cite{Clowe:2006eq}, %
though cosmological considerations may require the stronger constraint $f_D \lesssim 0.01$ in certain regions of aDM parameter space with larger $\xi$~\cite{Bansal:2022qbi,Barron:2025dys,Barron:2026nks}. The non-aDM component of DM is assumed to be composed of conventional cold dark matter (CDM).

\textbf{Local Distribution of aDM --- }
In this section, we study the early thermal history of the aDM subcomponent of DM, with the aim of understanding the plausible range of local distributions in the galaxy at the present time. This will set the stage for our study of the DD signals.

In the early universe, the SM protons and electrons are in the form of an ionized plasma. Once the temperature falls below the binding energy of hydrogen, the protons and electrons recombine to form neutral hydrogen atoms. They remain in this form until the epoch of galaxy formation. During the formation of the Milky Way, hydrogen atoms fall into the gravitational potential of the dominant CDM halo, undergo collisions with each other to shock-heat and ionize, then cool and collapse to form the Milky Way disk. 
The aDM sub-component of DM is expected to undergo broadly analogous processes provided certain conditions are satisfied. The resulting dynamics could therefore be as complicated as the dynamics of SM baryons. However, we can bracket the true physical behavior and resulting local distribution of aDM with some limiting benchmarks.
Throughout, we assume the local CDM distribution is thermal, with a velocity dispersion of $v_0 = 220~\mathrm{km/s}$ in the galactic frame, cut off by the galactic escape speed $v_{esc, gal} = 544~\mathrm{km/s}$~\cite{Dehnen:1997cq,Smith:2006ym,Nesti:2013uwa}. The Earth's velocity relative to the CDM halo is given by $v_E = 233~\mathrm{km/s}$.

As the universe cools below the binding energy of the dark atoms, the ionized aDM plasma will undergo recombination. In the SM, this process is very efficient and leads to an ionization fraction $x_{SM} \ll 1$. 
When keeping all other parameters of the theory fixed (namely, $g_D$, $f_D$, $\xi$, and the ratio $m_{e_D}/m_{p_D}$), increasing the dark proton mass will eventually cause recombination to become inefficient and freeze out early, leaving a dark ionization fraction $x_D$ such that $(1-x_D) \ll 1$. In such a scenario, the aDM plasma is expected to remain ionized even after the formation of the Milky Way.
The dark proton mass above which recombination is inefficient (which we denote by $m_{p_D}^{ion}$) is estimated to be \cite{Cyr-Racine:2012tfp} 
\begin{eqnarray}
\label{eqn:m_{p_D}^{ion}}
    m_{p_D}^{ion} &\approx & 130 \text{ GeV } \left (\frac{\alpha_D}{\alpha_{em}}\right )^2 \left (\frac{f_D}{0.01} \right )^{1/2} \nonumber \\
    &  & \times \left ( \frac{m_{e_D} / m_{p_D}}{10^{-4}} \right )^{-1/2} \left ( \frac{\xi}{10^{-1}}\right )^{-1/2} \;.
\end{eqnarray}
Here $\alpha_D$ represents the dark fine structure constant, $\alpha_D \equiv g_D^2/4 \pi$, 
and we have taken the ratio of the aDM plasma temperature $T_{D}$ during recombination to the dark atomic binding energy $E_b$ to be $T_D / E_b = 0.007$ \cite{Cyr-Racine:2012tfp}. (The value of $m_{p_D}^{ion}$ is relatively insensitive to this choice.) 

There is a lower bound on $\xi$ arising from the energy density transferred to the dark sector through the kinetic mixing between the photon and its dark counterpart. We can estimate this bound as a function of $\epsilon$ by considering the channel $e^+e^- \to \gamma_D \gamma_D$ \cite{Vogel:2013raa}. 
We find that for small $\epsilon$, the two sectors never come to thermal equilibrium \cite{Vogel:2013raa}, and the temperature ratio , evolved from freeze-in until $e^+e^-$ annihilation, can be estimated as 
\begin{equation}
    \label{e.xilowerbound}
    \xi \gtrsim \epsilon^{1/2} \left(\alpha_D \alpha_{em} \frac{M_{pl}}{m_e}\right)^{1/4} \sim 0.2 \left(\frac{\epsilon}{10^{-10}}\right)^{1/2} \left(\frac{\alpha_D}{\alpha_{em}}\right)^{1/4}.
\end{equation}
Combining Eqns.~(\ref{eqn:m_{p_D}^{ion}}) and (\ref{e.xilowerbound}), we obtain an upper bound on $m_{p_D}^{ion}$ as a function of $\epsilon$,
\begin{align}
    m_{p_D}^{ion} \lesssim & 100 \text{ GeV } \left (\frac{\alpha_D}{\alpha_{em}}\right )^{15/8} \left (\frac{f_D}{0.01} \right )^{1/2} \nonumber \\
    & \times \left ( \frac{m_{e_D} / m_{p_D}}{10^{-4}} \right )^{-1/2} \left ( \frac{\epsilon}{10^{-10}} \right )^{-1/4} \;.
    \label{e.lowerboundmpdion}
\end{align}
As we shall see, $\epsilon \sim 10^{-10}$ is roughly the reach of current detectors. Near-future experiments are expected to have sensitivity to $\epsilon$ close to $10^{-13}$. 
For $m_{p_D} \gtrsim m_{p_D}^{ion}$, most of the aDM in our galaxy is expected to still be primordially ionized.

As an aside, we note that Eqn.~\eqref{e.xilowerbound} has an important and not previously appreciated consequence for the \emph{cosmological} signatures of aDM: while the contribution of the dark photon to the energy density in dark radiation, $\Delta N_\mathrm{eff} \propto \xi^4$, could be unobservably small, the same may not be true for dark acoustic oscillations (DAOs), which can produce currently detectable signals for $f_D \sim 1\%$ -- $10\%$ if the oscillation scale satisfies $k_\mathrm{DAO} \lesssim 50 \mathrm{Mpc}^{-1}$~\cite{Bansal:2022qbi, Barron:2025dys, Yuan:2026zlr}. 
If dark recombination is efficient, this oscillation scale is set by the dark atomic binding energy and the dark sector temperature,
\begin{equation}
k_\mathrm{DAO} \sim k_{\rm rec}\sim
  0.1\,h \,\mathrm{Mpc}^{-1}\left(  \frac{\alpha_D^2m_{e_D}}{\alpha_{em}^2 m_{e}}\right)\left(\frac{0.2}{\xi}\right)\, .
\end{equation}
This cosmological observable can now be related to the kinetic mixing using the lower bound on dark sector temperature from Eqn.~\eqref{e.xilowerbound}:
\begin{equation}\label{e.DAOscale}
k_{\rm DAO}\lesssim
  3\,h \,\mathrm{Mpc}^{-1}\left(  \frac{\alpha_D^{7/4}m_{e_D}}{\alpha_{em}^{7/4} m_{e}}\right)\left(\frac{10^{-13}}{\epsilon}\right)^{1/2}\, ,
\end{equation}
where we have inserted the 
 kinetic mixing of $\epsilon \sim 10^{-13}$ expected from naive dimensional analysis~\cite{Gherghetta:2019coi}.
This suggests a deep connection between cosmological probes of aDM, astrophysical probes of aDM through its effect on galactic structure (most sensitive to the binding energy, as we discuss below), and the direct detection reach discussed in this work.

For $m_{p_D} \lesssim m_{p_D}^{ion}$, in order for aDM to become ionized during Milky Way formation, the kinetic energy of dark atoms must be larger than their atomic binding energy~\cite{Rosenberg:2017qia}, $E_b = \frac{1}{2} m_{e_D} \alpha_D^2$.
Therefore, 
$\alpha_D$ must satisfy
\begin{equation}
\label{e.ionizationcondition}
    \alpha_D \lesssim  
    \left( \frac{2 T_\mathrm{vir}/\bar m}{m_{e_D}/m_{p_D}} \right)^{1/2} \approx 0.4 \times 10^{-3} \left(\frac{m_{e_D}}{m_{p_D}}\right)^{-1/2} \;,
\end{equation}
where $T_{vir}$ represents the virial temperature and $\bar m \equiv (m_{e_D} + m_{p_D})/2$.
We take for the value of the ratio $T_{vir} /\bar m \approx 1.3\times 10^{-7}$ in our Milky Way halo~\cite{Nesti:2013uwa}.
This simple criterion is accurate to within a factor of $2$ when compared to simulations where they are available~\cite{Roy:2023zar,Roy:2024bcu}.
If Eqn.~\eqref{e.ionizationcondition} is satisfied,  collisions between dark atoms during the early stages of galaxy formation leave the aDM in the Milky Way almost completely ionized. Of course, this also requires the dark atoms to collide with each other in the first place. 

The cross section for collisions that transfer enough energy to ionize is given by the Thomson ionization formula \cite{smirnov2001physics}: 
\begin{align}
    \sigma_{ion} \approx \frac{4 \pi \alpha
    _D^2}{(m_{H_D} v^2)^2} \left ( \frac{m_{H_D} v^2}{m_{e_D} \alpha_D^2} - 1\right ) \Theta\left(1-\frac{m_{e_D} \alpha_D^2}{m_{H_D} v^2}\right) \ ,
\end{align}
where $m_{H_D}$ is the dark hydrogen mass. This determines the thermally averaged ionization mean free path in the limit $m_{e_D} \alpha_D^2 \ll m_{H_D} v_0^2$, 
\begin{align}
    l_{ion}^{-1} = n_F\langle \sigma_{ion} \rangle \approx 4 \pi n_F b_{90} a_0 = \frac{8 \pi n_F}{m_{e_D} m_{H_D} v_0^2} \;.
\end{align}
Here $b_{90} \equiv 2\alpha_D / (m_{H_D} v_0^2)$ is the impact parameter corresponding to scattering by $90^\circ$~\cite{smirnov2001physics}, $a_0 \equiv (\alpha_D m_{e_D})^{-1}$ is the dark atomic Bohr radius, and $n_F \equiv f_D \rho_{DM}/m_{p_D}$ is the average number density of aDM in the Milky Way. In the opposite regime, $m_{e_D} \alpha_D^2 \gtrsim m_{H_D} v_0^2$, i.e. $T_{vir}/E_b \lesssim 1$, the inverse length $l_{ion}^{-1}$ is Boltzmann suppressed and ionization is inefficient. Then, for $T_{vir}/E_b \gtrsim 1$, the number of ionizing collisions per particle over the lifetime of our galaxy can be estimated as:
\begin{eqnarray}
    N_{coll,atom}^{ion} & \sim & 2 \left (\frac{10^{-4}}{m_{e_D}/m_{H_D}}\right )\left (\frac{100 \ \text{GeV}}{m_{H_D}}\right )^3 \nonumber \\  
    & &  \times \left ( \frac{220\rm \ km/s}{v_0}\right )^2 \left (\frac{f_D}{0.01} \right ) \ .
    \label{e.Nionization}
\end{eqnarray}
If $N_{coll,atom}^{ion} \ll 1$, aDM will not ionize during Milky Way formation even if the binding energy is low enough. Adopting the benchmark value for $v_0$, we define $m_{p_D}^{coll}$ as the value of the dark proton mass above which collisional ionization is inefficient,
\begin{eqnarray}
    m_{p_D}^{coll} &\sim& 100 \text{ GeV } \left (\frac{f_D}{0.01} \right )^{1/3}  \left ( \frac{m_{e_D} / m_{p_D}}{10^{-4}} \right )^{-1/3}
    \ . \ \ \ \  \ 
\end{eqnarray}

We  therefore define the \emph{atomic halo} benchmark aDM distribution, which is most motivated when $m_{p_D} \lesssim m_{p_D}^{ion}$ and either $E_b > T_{vir}$ or $m_{p_D} \gtrsim m_{p_D}^{coll}$.
The atomic halo distribution 
is identical to that of CDM, except that we set $v_{esc, gal} = \infty$ when the mean free path for an order one angular deflection is $\lesssim 10~\mathrm{kpc}$.

\begin{figure}
    \centering
    \begin{tabular}{c}
  \includegraphics[width=0.9\linewidth]{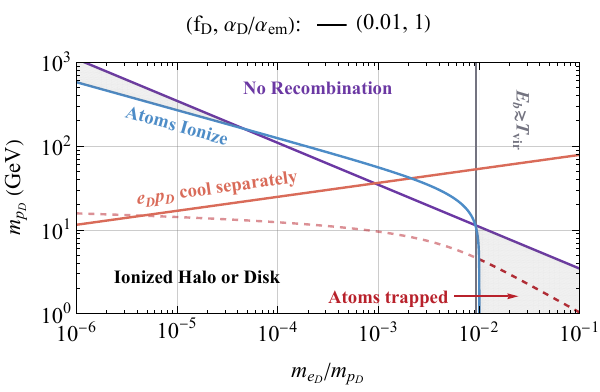}
 \\
 \includegraphics[width=0.9\linewidth]{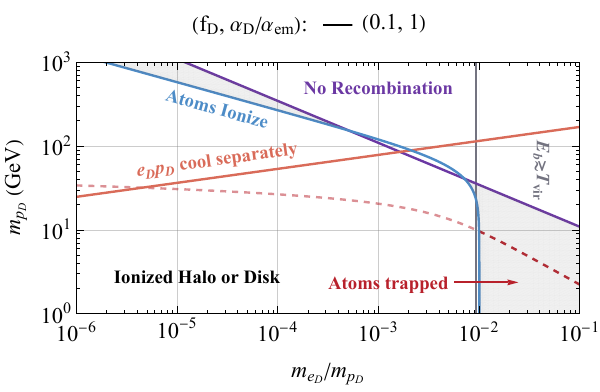}
 \\\includegraphics[width=0.9\linewidth]{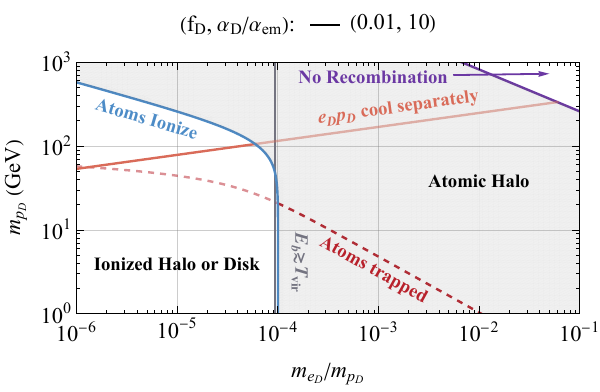}
  \end{tabular}
    \caption{
    Approximate distribution of aDM in our Milky Way, shown in the $(m_{e_D}/m_{p_D}, m_{p_D})$ plane for $\epsilon = 10^{-10}$ and different values of $(f_{D}$ and $ \alpha_D)$.
    Above (below) the straight purple ``No Recombination" line, the aDM is expected to
    remain primordially ionized (efficiently recombine)
    at the onset of Milky Way formation, see Eqn.~\eqref{e.lowerboundmpdion}.
    To the right of the vertical gray line, the dark binding energy is too high for dark atoms to be ionized during the formation of the Milky Way halo, see Eqn.~\eqref{e.ionizationcondition}. 
    Below the curved light blue  ``Atoms Ionize'' line, atomic collisions efficiently ionize aDM during Milky Way formation, see Eqn.~\eqref{e.Nionization}.  
    The atomic halo is therefore favored in the gray shaded regions, with dark atoms trapped ($v_{esc,gal} \to \infty$) below the red dashed line (see Eqn.~\eqref{e.Nsollatomscreened}). 
    In the white regions, most of aDM is expected to be ionized in our Milky Way. 
    Above the straight orange line,  $e_D$ and $p_D$ are decoupled and cool separately in the halo, see Eqn.~\eqref{e.NcolleDpD}.
    Below the orange line, $e_D$ and $p_D$ are in equilibrium and remain as an ionized halo or collapse into an ionized disk, depending on the cooling rate.
    We see that most of the aDM in our galaxy is expected to be in ionic form for $\alpha_{D} \lesssim \alpha_{em}$ (top and middle panels, $f_D = 0.01$ and $0.1$, respectively), and in atomic form for $\alpha_D > \alpha_{em}$ (bottom panel). 
    }
    \label{f.galactic_paramspace}
\end{figure}

To determine when such an order one angular deflection is likely to occur, we
 discuss atomic collisions in two extreme limits. If $\alpha_D < v_0 \sqrt{m_{p_D} / m_{e_D}} \approx \alpha_{em} \sqrt{(m_{p_D}/m_{e_D})/100}$, the interaction  which dominates deflection is unscreened collisions. The inverse of the mean free path is then given by \cite{smirnov2001physics,swanson2008plasma}
\begin{align}
\ell_{H_D}^{-1} \sim 4 \pi n_F b_{90}^2 \ln \left ( \frac{a_0}{b_{90}}\right ) \;.
\end{align}
Then, over the lifetime of the Milky Way, the average number of collisions of each dark atom can be estimated as,

\begin{align}
    N_\mathrm{coll, atom}^\mathrm{unscreened} \sim 2 \left (\frac{10 \  \text{GeV}}{m_{H_D}}\right )^3 \left (\frac{f_D}{1 \%} \right ) \left (\frac{\alpha_{D}}{\alpha_{em}}\right)^2 \;.\label{e.Nsollatomunscreened}
\end{align}
For larger $\alpha_D$ or larger $m_{e_D}/m_{p_D}$, the cross section for collisions is geometric,\footnote{This simple estimate corresponds to a hard-sphere approximation for the dark atoms, which qualitatively characterizes the number of atomic collisions. It neglects the long-range van der Waals attraction between atoms, which becomes significant for $E_b \gg T_{vir}$~\cite{Cline:2013pca}. This can increase the cross section significantly, but increases the mass below which atoms are trapped in Fig.~\ref{f.galactic_paramspace} by at most a factor of a few, so this level of precision is not needed for our purposes.} and the inverse of the mean free path is given by \cite{swanson2008plasma}
\begin{align}
    \ell_{H_D}^{-1} \approx 4\pi n_F a_0^2 \sim \frac{4\pi n_F}{(\alpha_D m_{e_D})^2} \ .
\end{align}
The corresponding average number of collisions is
\begin{eqnarray}
    \nonumber
    N_\mathrm{coll, atom}^\mathrm{screened} & \sim & 0.1 \left (\frac{10^{-2}}{m_{e_D}/m_{H_D}}\right )^{2}
    \left (\frac{10 \ \text{GeV}}{m_{H_D}}\right )^3 \\
    && \times \left (\frac{f_D}{1 \%} \right ) \left (\frac{\alpha_{em}}{\alpha_{D}}\right)^2 \ .\label{e.Nsollatomscreened}
\end{eqnarray}
These rough estimates for collisional timescales are remarkably robust when considered across an entire NFW or Burkert profile~\cite{Nesti:2013uwa} for the dark atoms.

We now turn to the case when aDM is ionized. This is most motivated when $m_{p_D} \gtrsim m_{p_D}^{ion}$ or when $m_{p_D} \lesssim m_{p_D}^{coll}$ and $E_b < T_{vir}$. In this scenario, the answers to the questions of whether the distribution is more halo-like or disk-like, the local degree of ionization, and the parameters of any resulting disk, depend sensitively on the aDM cooling rates~\cite{Fan:2013bea,Ghalsasi:2017jna,Ryan:2021dis, Gurian:2021qhk,Ryan:2021tgw} and galactic dynamics in a complicated way~\cite{Gemmell:2023trd,Roy:2024bcu,Roy:2023zar}.
Broadly speaking, previous studies indicate that cooling rates similar to or faster than for SM hydrogen  %
indicate the aDM has enough time to collapse in our Milky Way, while slower cooling rates favour an uncollapsed distribution.
We can bracket the range of physical outcomes by analyzing two limiting cases.

The first is that of a fully \emph{ionized halo}, where aDM is essentially entirely uncooled and closely follows the dominant CDM-like distribution~\cite{Chacko:2021vin} (locally $v_0 = 220 \mathrm{km/s}$, with the Earth velocity relative to the halo being $v_E = 233 \mathrm{km/s}$ and galactic escape speed set to $v_\mathrm{esc,gal} = \infty$ under the assumption of short aDM mean free path). The second is that of a fully \emph{ionized disk}, where the aDM comoves with our Sun and the local velocity dispersion is set only by the local stellar distribution~\cite{Dehnen:1997cq,Lopez-Santiago:2006kjq} ($v_0 = 20 \mathrm{km/s}$, with $v_E = 30 \mathrm{km/s}$ being set by Earth's orbit around the Sun, and $v_\mathrm{esc,gal} = \infty$) under the assumption that the dark electron and dark proton are in thermal equilibrium. 
If the assumption of thermal equilibrium is satisfied, the velocity dispersion of particle species $a$ is $v_{0,a} = v_0 \sqrt{(m_{p_D}+m_{e_D})/2{m_a}}$, so that the velocity dispersions of the dark protons and dark electrons are given by $v_{0,p_D} = v_0/\sqrt{2}$ and $v_{0,e_D} = v_0 \sqrt{m_{p_D}/2{m_{e_D}}}$, respectively, meaning dark electrons move much faster than dark protons.
Our ionized disk benchmark  represents the lowest-velocity scenario for aDM DD that is physically plausible, giving a lower bound on DD sensitivity.

In the cases of the ionized halo or disk, it is important to check whether the dark electron and dark proton are in thermal equilibrium. The mean free path for same-species ($p_D -p_D$ and $e_D - e_D$) scattering through the Coulomb interaction is given by 
\begin{equation}
    l_{a-a} \approx (10 \text{ AU}) \left ( \frac{m_{p_D}}{\text{GeV}}\right )^3 \left ( \frac{v_0}{20 \text{ km/s}}\right)^4 \left ( \frac{1 \%}{f_D}\right ) \left ( \frac{\alpha_{em}}{\alpha_{D}}\right)^2 \;.
\end{equation}
(Note that for fixed $f_D$, the dependence on the number density is implicitly set by $m_{p_D}$, for both $a = p_D, e_D$.)
We find that the dark electron and dark proton are in equilibrium amongst themselves separately whenever dark atoms collide frequently enough to become ionized. The more stringent criterion comes from collisions between dark electrons and dark protons, which have a mean free path $l_{e_D-p_D} = \sqrt{m_{p_D}/m_{e_D}} l_{a-a}$~\cite{Hinton1983,Cyr-Racine:2012tfp}. 
Over the lifetime of the galaxy, the number of thermalizing collisions per particle is therefore 
\begin{eqnarray}
    N_{coll,e_D-p_D} & \sim &
    \left (\frac{m_{e_D}/m_{p_D}}{10^{-4}}\right )^{1/2} \left ( \frac{25 \rm \ GeV}{m_{p_D}}\right )^{3} \left(\frac{f_D}{1 \%} \right )
    \nonumber
    \\ 
    && \times \left (\frac{220 \rm \ km/s}{v_0} \right )^{3} 
    \left ( \frac{\alpha_D}{\alpha_{em}}\right )^{2} \;.
    \label{e.NcolleDpD}
\end{eqnarray}
For $\alpha_D \sim \alpha_{em}$ and $m_{e_D}/m_{p_D} = 10^{-4} - 10^{-2}$, the dark electron and dark proton in the ionized halo are in thermal equilibrium with each other for $m_{p_D} \lesssim 30 - 50~\mathrm{GeV}$, while each species is in separate equilibrium with itself for $m_{p_D}\lesssim 100~\mathrm{GeV}$. (The self-equilibrium criterion is always satisfied as long as the dark atoms collide frequently enough to dissociate). Due to the velocity dependence of $N_{coll, e_D-p_D}$, equilibrium in the ionized halo implies equilibrium in whatever ionized disk forms from that halo by cooling.

Our results for the distribution of aDM in the Milky Way galaxy are summarized in Fig.~\ref{f.galactic_paramspace}. The top panel shows the distribution as a function of $m_{p_D}$ and $m_{e_D}/m_{p_D}$ for $\alpha_D = \alpha_{em}$, $\epsilon = 10^{-10}$ and $f_D = 1\%$. Above the diagonal purple line, dark recombination in the early universe is inefficient (``No Recombination''). Below the curved light blue line and to the left of the vertical gray line, dark atoms are ionized during the process of galaxy formation (``Atoms Ionize''). Therefore, the atomic halo distribution is 
only favored in the disconnected gray shaded regions. 
Within these regions, dark atoms are trapped below the red dashed line (``Atoms trapped''), giving $v_{esc,gal} \to \infty$. Above the red dashed line, dark atoms have the same escape velocity as CDM.

Above the diagonal orange line, the ionized dark protons and dark electrons are not in thermal equilibrium with each other before the onset of cooling (``$e_D, p_D$ cool separately''), giving rise to a more complicated two-component plasma. Below this line, the aDM distribution is expected to be in the form of either an ionized halo or an ionized disk, depending on the efficiency of cooling.

The middle and bottom panels of  Fig.~\ref{f.galactic_paramspace} show how this phase diagram of aDM in our Milky Way is affected by changing  $f_D$ and $\alpha_D$, respectively. Note that the atomic halo becomes favored in most of parameter space only for large dark couplings, $\alpha_D > \alpha_{em}$. However, we caution against overconfidence in interpreting these estimates for the aDM distributions -- they should be systematically checked in detailed galactic aDM simulation studies, since local overdensities may lead to a local ionized population near the Sun even if the bulk of aDM remains atomic.
For this reason, in the DD estimates we present in this paper, we consider the cases of the atomic halo, ionized halo and ionized disk separately. For simplicity, we assume the ionized distributions are in thermal equilibrium, ignoring the  possibility of a non-equilibrium ionized halo, since in that case capture effects are (almost always\footnote{It is possible to consider a maximally complicated intermediate regime in which the aDM is in an ionized two-temperature halo such that $e_D$ and $p_D$ are out of equilibrium, while the photon kinetic mixing is large enough for the Earth to be in the sticky swamp regime that we discuss in the next section. In this scenario, the peculiarities of the two-temperature ionized halo may affect Earth capture dynamics in the only regime where capture can matter for a halo distribution. We leave this special case for future study.}) unimportant and previous estimates for DD through the light dark photon portal \cite{Foot:2010hu,Cline:2012is} will apply verbatim.

\textbf{Ionized aDM Capture Regimes ---}
The flux of aDM in the neighborhood of the Earth is affected by the gravitational attraction of the Earth and Sun. 
Even for small kinetic mixing, this can significantly affect the dark proton and electron velocity distributions relevant for DD experiments, for reasons that are simple to understand. 
If we neglect dark electrostatics, gravitational focusing and capture via occasional hard scattering will lead to a significant overdensity of dark protons relative to dark electrons in the neighborhood of the Earth.
However, this overdensity will set up a dark electric field that focuses dark electrons towards the Earth and prevents runaway dark proton capture. 
The Earth is therefore rendered quasi-neutral, with the charge of the accumulated local $p_D$ population canceled by the increased $e_D$ flux.

As we will show, in most of the allowed parameter space,
capture effects in the ionized case grow with increasing $v_{esc}/v_{0}$, i.e. the celestial body's escape velocity relative to the plasma's velocity dispersion. Therefore, most capture effects near the Earth's surface are only significant in the case of the ionized disk, though large kinetic mixings may introduce significant effects for the ionized halo as well. 

To understand these effects, it is helpful to first study aDM capture for a generic celestial body, which for now we take to be the Earth, considered in isolation (i.e. ignoring the Sun). The body is taken to be comoving relative to the ambient aDM plasma (i.e. setting $v_E = 0$), which is appropriate for our eventual application to the Sun in the ionized disk, and which dramatically simplifies  our derivations.

Our analysis hinges on the result that over a wide range of parameters, the aDM plasma is approximately neutral over the length scales relevant for DD. As we argue in Appendices B and C, this ``quasi-neutrality'' condition greatly simplifies the analysis of the dark electrostatic potential and allows us to obtain robust conclusions about the density and velocity distribution of the aDM plasma near Earth's surface. However, for very large kinetic mixings, the assumption of quasi-neutrality breaks down. Analyzing this complicated regime is left for future work.

We define two Knudsen numbers~\cite{chapman1990mathematical}: $K_{SM,\oplus}$, which characterizes the length scale of SM-aDM interactions within the Earth relative to the size of the Earth, and $K_{A,\oplus}$, which characterizes the length scale of aDM-aDM interactions relative to the size of the Earth,
\begin{equation}
\label{e.knudsen}
    K_{SM,\oplus} \equiv \frac{l_{SM,\oplus}}{R_\oplus} \ , \ \ 
    K_{A,\oplus} \equiv \frac{l_{A}}{R_\oplus}  \ . 
\end{equation}
Here $R_\oplus$ is the radius of the Earth, $l_{SM,\oplus}$ is the stopping distance of a dark proton in the Earth, and $l_A$ is the stopping length of a dark electron or proton within the dark plasma. 
The stopping distance for the dark proton can be estimated as a simple coulombic stopping length (the kinetic energy of the dark proton divided by the expected recoil energy loss $E_R$ per unit length) modified by a form factor appropriate to the SM atomic target~\cite{Chacko:2021vin},
\begin{equation}
    \label{e.lSME}
    l^{-1}_{SM,\oplus} \simeq  \kappa^2 \ \frac{\pi}{10} n_T  \frac{m_{p_D}}{m_T} \left (Z_{eff}(q_\star) \alpha_{em} \beta_D/ 2\right)^2 \ln \left ( \frac{E_{R,max}}{E_{R,min}}\right ) \;.
\end{equation}
In this expression, $\beta_D^{-1} \equiv T_D = \frac{1}{4} (m_{p_D} + m_{e_D}) v_0^2$ is the aDM plasma temperature, $m_T$ and $n_T$ are the mass and number density of the target, $Z_{eff}$ is the effective charge of the SM nucleus, while $q_\star$ represents a characteristic momentum scale. It is approximately given by
$q_\star \simeq v_0 \mu_T$, where $\mu_T$ is the reduced mass of the target and dark proton.
The maximum recoil energy is given by  $E_{R,max} = 2 {\mu_T^2 v_0^2}/{m_T} $, while $E_{R,min} \sim (m_e\alpha)^2/m_T$ serves as an infrared cutoff arising from the finite atomic size \cite{Chacko:2021vin}. A more detailed treatment of the interaction is given in Appendix A.
Ambient self-interactions in the aDM plasma are well treated by a statically screened Coulomb interaction~\cite{swanson2008plasma}. The self thermalization length is dominated by same species interactions ($e_D-e_D$ and $p_D-p_D$ scattering) and is parametrically similar for both species \cite{Hinton1983}:
\begin{align}
    l_A^{-1} \simeq \frac{8 \pi }{9} n_F \alpha_D^2 \beta_D^2\ln \left ( \frac{3\lambda_D}{\alpha_D \beta_D}\right ) \;.
    \label{e.lA}
\end{align}
Here $n_F$ is the number density of each aDM species far from the body and $\lambda_D \equiv 1/\sqrt{2 \beta_D g_D^2 n_F}$ represents the Debye screening length of the aDM plasma. 
Note that the Debye screening length is much smaller than the characteristic length scale for aDM-aDM scattering, $\lambda_D/l_A \sim 10^{-9} g_D^3 f_D^{1/2} (m_{p_D}/\mathrm{GeV})^{-2} (v_0/20\mathrm{kms^{-1}})^{-3} \ll 1$
for $m_{p_D} > \mathrm{keV}$.

\begin{figure}
    \centering \includegraphics[width=0.4\textwidth]{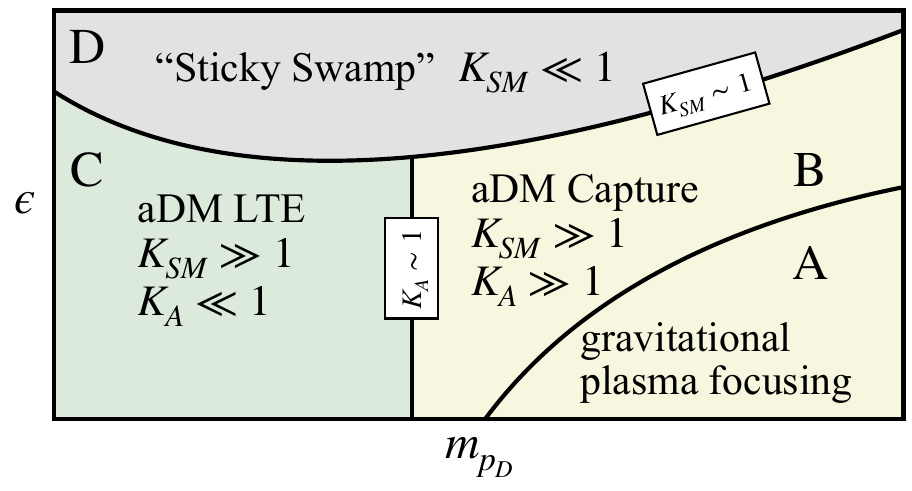}
    \caption{
    Different regimes of aDM capture and dark plasma effects for a single isolated celestial body immersed in an ionized aDM distribution with $v_0 \lesssim$ or $\ll v_{esc}$, 
    for fixed $g_D$, $m_{e_D}/m_{p_D} \ll 1$ and local aDM fraction $f_D < 1$. 
    \label{f.paramspacecartoon} %
    }
\end{figure}

The nature and size of the effects arising from gravitational focusing and collisional capture depend on the values of the Knudsen numbers
$K_{SM,\oplus}$ and $K_{A,\oplus}$.
In Fig.~\ref{f.paramspacecartoon}, we show the parameter space of the theory in the dark proton mass - kinetic mixing plane, keeping $g_D$, $m_{e_D}/m_{p_D}$, and aDM fraction $f_D$ fixed.
$K_{SM,\oplus}$ and $K_{A,\oplus}$ vary in that plane, and the lines where each of them is $\sim 1$ define boundaries between 
parametric regimes A, B, C, and D that are characterized by different capture effects. 
We now discuss regions A through D in turn.
Note that from here on, we shall use $f_D$ to refer to the \emph{local} aDM fraction, which for the ionized disk case may be much higher or lower than the \emph{cosmological} fraction, depending on the dimensions of the dark disk. Accordingly, $n_F=f_D \rho_{DM}/m_{p_D}$ then refers to the local number density of dark charges.

\emph{Region A - Gravitational Plasma Focusing:} 
For very large dark proton mass and/or very small kinetic mixing, the aDM number density (and hence rate of self-interactions) and SM interactions are so small that the only relevant interactions are gravity and long-range dark electromagnetic effects. 
As we now show, this results in slow dark protons being gravitationally focused towards the Earth, and the fast dark electron population responding to this overdensity electrostatically, effectively leading to dark electrons experiencing an amplified version of gravitational focusing.

The coupled Boltzmann equation for each species takes the form \cite{leane2023floatingdarkmattercelestial,chapman1990mathematical,hirschfelder1954molecular,swanson2008plasma},
\begin{align}
    (\partial_t + v_i \partial_i+ a_{a,i} \partial_{v_{i}} ) f_a(t,\vec x,\vec v) = & \sum_b \mathcal{I}_{ab}[f_a,f_b] \;.
\end{align}
Here $\mathcal{I}_{ab}$ is the non-relativistic Boltzmann collision integral, indexed by the species of aDM particles, and $a_{a,i} = - \partial_iU_{tot,a}/m_a$ is the acceleration due to the external potential (sum of gravitational and dark electrostatic). We expect local thermal equilibrium (LTE) far from the body, and look only for time independent equilibrium solutions of the form $f_a(r,v_r,v)$ where $v_r$ is the radial component of velocity and $r$ is the distance from the center of the body. 
In this regime the collision term can be neglected during each particle's passage through the Earth's sphere of influence, with the well-known solution \cite{Jeans1915,Chacko:2021vin} given in terms of the effective escape velocity for each species, $v_{esc,a}(r) \equiv \sqrt{-2U_{tot,a}(r)/ m_a}$,
\begin{align}
    f_a(v) = \begin{cases}
         n_F \left(\frac{1}{\pi v_{0,a}^2}\right)^{3/2} e^{-\frac{1}{v_{0,a}^2}\left(v^2-v_{ esc,a}^2(r)\right)} &  \ v \geq v_{esc,a} \\
         0 &  \ v < v_{esc,a}
     \end{cases} \;.
    \label{v_dist_sol}
\end{align}
Here $v_{0,a}$ is the velocity dispersion of species $a$. With this in hand, the dark electric potential $\phi_D(r)$ (and hence $v_{esc,a}$) can be determined in terms of the gravitational potential $\phi_g(r)$ by self-consistently solving the Poisson equation, 
\begin{equation}
\label{Poisson}
-\nabla^2\phi_D = g_D \left [n_{p_D}(r) - n_{e_D}(r)\right ] \;.
\end{equation}
Here $n_{p_D}$ and $n_{e_D}$ represent the number densities of dark protons and dark electrons, respectively. As shown in Appendix B, this can be solved perturbatively in $\phi_D$ under the assumption of quasi-neutrality to yield
\begin{align}
    \phi_D(r) = - \frac{m_{p_D} - m_{e_D}}{2 g_D} \phi_g(r) \left [ 1 + \mathcal{O}\left ( \frac{\lambda_D(r)}{\max(r,R_\oplus)}\right )^2 \right ]
    \label{thermalised_phi_D} \;,
\end{align}
where the correction term is capturing the assumption that potential gradients are shallower than the local Debye length $\lambda_D(r)$ defined in Eqn.~\eqref{local_debeye}. This satisfies $\lambda_D(r) \lesssim \lambda_D$ and, in general, depends on the distribution of the plasma in the neighborhood of the Earth.
Physically, this dark electrostatic potential is set up because the slow dark protons are purely gravitationally focused onto the Earth, and  the much faster dark electrons are, by overall charge neutrality, forced to electrostatically respond to this dark proton overdensity. We emphasize that there is no significant separate captured aDM population in this regime.

For each species, the resulting effective escape velocity at the Earth's surface $r = R_\oplus$ is given by $v_{esc, a}(R_\oplus) = \sqrt{-2 U_{tot,a}(R_\oplus)/m_{a}}$, where $U_{{\rm tot},p_D}=m_{p_D}\phi_g+g_D\phi_D$ and $U_{{\rm tot},e_D}=m_{e_D}\phi_g-g_D\phi_D$. As a result, the dark electron and dark proton escape velocities at the surface are given by:
\begin{equation}
    \label{e.vescgrav}
    v_{esc, e_D} = \sqrt{\frac{m_{p_D}}{2 m_{e_D}}} \  v_{esc,\oplus}  \ , \ \ v_{esc, p_D} = \frac{1}{\sqrt{2}}  \ v_{esc,\oplus} \ ,
\end{equation}
where we have assumed $m_{e_D}/m_{p_D} \ll 1$ and $v_{esc,\oplus}$ = 11 km/s is the escape velocity at the Earth's surface.
Inserting these values into Eqn.~\eqref{v_dist_sol} yields the corresponding velocity distributions at the Earth surface. 
We can define the following illustrative heuristic to understand the effect on the incoming velocity distributions.
If $v_{esc, \oplus} \ll v_0$, the effect is negligible. On the other hand, if $v_{esc, \oplus} > v_0$, the resulting velocity distributions closely resemble the original isothermal distribution with the replacement
\begin{equation}
    \label{e.approxv0shiftgravonly}
    v_{0,a} \to v_{0,a} \sqrt{\frac{2}{3}} \left(1 + \frac{v_{esc,a}^2}{v_{0,a}^2}\right)^{\frac{1}{2}} = v_{0,a} \sqrt{\frac{2}{3}} \left(1 + \frac{v_{esc,\oplus}^2}{v_{0}^2}\right)^{\frac{1}{2}} \ ,
\end{equation}
so both populations get the same relative boost.

\emph{Region B - aDM Capture:} 
At larger kinetic mixing and/or smaller dark proton mass, the dark plasma - Earth system overall is still largely collisionless, but infrequent hard scatters with the Earth (via the kinetic mixing) or self-interactions between aDM particles will slow down the occasional passing dark proton, which will then remain gravitationally bound to the Earth. (Dark electron capture is highly subdominant due to their higher speed.)
Importantly, as long as $K_A \gg 1$, we can then define a separate captured aDM population.

The captured dark proton population moves around unimpeded (even if it continues occasionally scattering with the Earth), until it establishes a flat overall potential for all $r$ up to some maximum value $r = r_{max}$, where the value of $r_{max}$ depends on the total number of captured dark protons, $N_{p_D}^C$. We then have
$U_{tot,p_D} = g_D \phi_D(r) + m_{p_D} \phi_g(r) \equiv -U_0 < 0$  (constant) for $r < r_{max}$. This is to be combined with the solutions of the Boltzmann equation for the ambient dark proton and dark electron populations, Eqn.~(\ref{v_dist_sol}), and the Poisson equation, Eqn.~(\ref{Poisson}), which now includes the number density of captured dark protons $n_{p_D}^C(r)$,
\begin{align}
     -\nabla^2\phi_D = & g_D \left [n_{p_D}(r) - n_{e_D}(r)\right ] + g_D n^C_{p_D}(r) \;.
\end{align}
Requiring that $n_{p_D}^C \to 0$ at $r = r_{max}$, we can self-consistently solve for $U_0$, $n_{p_D}^C(r)$, and $r_{max}$ under the assumption of quasi-neutrality, as shown in Appendix B.
The solution is a one-parameter family of potentials~\cite{Chacko:2021vin}, with larger values of $r_{max}$ (possibly $> R_\oplus$) corresponding to larger captured dark proton populations and smaller values of $U_{0}$. For $r > r_{max}$ (neglecting a small interpolation region of size $\lambda_D (r)$), the potential is again given by Eqn.~\eqref{thermalised_phi_D}.

By computing capture and evaporation rates, we can determine the net captured charge at any instant of time
and therefore predict $n_{p_D}^C(r)$. Equilibrium is reached when the capture and evaporation rates balance. We found in our extensive numerical studies that, outside of some narrow transition region in parameter space, the behavior quickly asymptotes to a regime in which
$r_{max} / R_\oplus \gg 1$ and the number density of captured dark protons,
$n_{p_D}^C$, falls as $1/r$ for $R_\oplus \ll r \ll r_{max}$.
While the total captured charge in this regime grows as $r_{max}^2$ and can be very large, it is very efficiently screened by the ambient dark plasma, so that the net effect of the resulting electric field is to almost exactly cancel the gravitational attraction of the Earth for dark protons.
In this limit, $U_{tot, p_D} \to 0$, so that $g_D \phi_D = - m_{p_D} \phi_g$ for $r \leq r_{max}$. We then have $U_{tot, e_D}(r) \to m_{p_D}\phi_g(r)$, see Appendix B for details. Then the effect of the gravitational potential on dark protons is entirely negated, and the ambient dark proton population at the Earth's surface has the identical velocity distribution as far away from the Earth. 
Dark electrons, on the other hand, are accelerated towards the Earth by the net positive charge of the captured dark protons and the ambient plasma. 

Having obtained the total potential for each species, the corresponding escape velocities are given by
\begin{equation}
    \label{e.veschardscatter}
    v_{esc, e_D} = \sqrt{\frac{m_{p_D}}{m_{e_D}}} \  v_{esc,\oplus}  \ , \ \  v_{esc, p_D} = 0 \ .
\end{equation}
The velocity distribution at the Earth surface is given by substituting the expressions above into Eqn.~\eqref{v_dist_sol}.
The speedup of dark electrons is larger than in Eqn.~\eqref{e.approxv0shiftgravonly}.
For $v_{esc, \oplus}>v_0$, the relative boost is roughly given by the replacement,
\begin{equation}
\label{e.veDscaleupB}
    v_{0,e_D} \to v_{0,e_D} \sqrt{\frac{2}{3}} \left(1 +  2 \frac{v_{esc,\oplus}^2}{v_{0}^2}\right)^{\frac{1}{2}} 
     \ .
\end{equation}
Since the ambient dark proton velocity (and hence number density) distribution is not affected, this indicates that there are more ambient $e_D$ than $p_D$ near the Earth. From quasi-neutrality, we can then see that $n_{p_D}^C/n_{p_D} = (n_{e_D}-n_{p_D})/n_{p_D} + \mathcal{O}(\lambda_D^2(r)/R_\oplus^2)$. Using the explicit distributions in Eqns.~\eqref{v_dist_sol} and~\eqref{e.veschardscatter}, we then find that $n_{p_D}^C/n_{p_D} \ll 1$ for $v_{esc,\oplus}^2/v_0^2 \ll 1$ and $n_{p_D}^C/n_{p_D} \approx  \frac{2}{\sqrt{\pi}} (v_{esc,\oplus}/v_0) - 1$ for  $v_{esc,\oplus}^2/v_0^2 \gg 1$.  
 For the case of the Earth or the Sun, this would imply that the captured density at any location is at most O(1) times the ambient dark proton density. Since the captured dark protons must have speeds less than $v_{esc,p_D} \ll v_{esc,\oplus}$, we expect that any DD signal from this population is extremely subdominant to that from the ambient plasma and, therefore, unlikely to be detectable in current experiments.

\emph{Region C - aDM LTE:}
Now we imagine decreasing the dark proton mass until the aDM plasma thermalization length $l_A < R_\oplus$, i.e. $K_{A,\oplus} \ll 1$. In this regime, 
each aDM particle has significant interactions with its neighbours during each passage through the Earth's sphere of influence. In other words, the plasma maintains collisional equilibrium with itself as it moves through the Earth, meaning there is no longer any meaningful way to distinguish a captured population of aDM particles. Instead, the dark plasma as a whole responds to the presence of the gravitational well.

The late time equilibrium distributions of each species are then determined by entropy maximization \cite{swanson2008plasma,hirschfelder1954molecular} to be Maxwell-Boltzmann at a common temperature $\beta_D^{-1}$ (set by the boundary condition far from the body) moving under the influence of the electric and gravitational potentials. This leads to the same solution as in Eqns.~\eqref{v_dist_sol} and \eqref{e.vescgrav}, but without the restriction $v\geq v_{esc,a}$, since LTE regenerates the low-velocity tail of the distribution.

\emph{Region D - Sticky Swamp: }  
In this regime, $K_{SM,\oplus} \ll 1$, so that the Earth is opaque to dark protons. Then, to a good approximation, any dark protons incident upon the Earth get captured. This captured population thermalizes with the Earth, and its abundance is set by the rate of capture and the rate of evaporation from the surface of the Earth.  The rate at which dark protons evaporate is set by their thermal speed and their mean free path inside the Earth. The ambient dark electron population will adjust to at least partially screen this large captured dark proton population, unless the mixing parameter is so large that the Earth is opaque to dark electrons as well. 

In general, this is a very complicated region to analyze in detail. However, as we discuss in Appendix C, for most of the parameter space in this regime, the surface of Earth (including the location of DD experiments) acquires a net positive dark electric potential.
This means that, in this region of parameter space, sensitivity projections for the DD of dark electrons made by \textit{completely ignoring} Earth capture effects will be \textit{conservative but accurate}, since the true sensitivity is likely greater due to the acceleration of dark electrons towards the Earth. 
On the other hand, we cannot at present make any predictions about the DD of dark protons, since these are repelled from the Earth. 
We also show that, in this region of parameter space, the captured aDM number density is never large enough for collisional self-shielding, updating the results and assumptions of earlier analyses~\cite{Foot:2018jpo, LUX:2019gwa}.

There are two scenarios where the net potential at the Earth's surface \emph{might} be negative (see Appendix C for more details).
(1) When the kinetic mixing is very large, the quasi-neutrality assumption may be violated since the dark proton scattering length is shorter than the Debye length, possibly introducing large potential gradients.\footnote{For very large kinetic mixings, the overburden will also start to shield DD experiments from incoming dark protons or electrons, but this occurs at much larger $\epsilon$ than the potential breakdown of the quasi-neutrality assumption.} We indicate this large mixing region in our DD plots.
(2) For $m_{p_D} \lesssim m_{p_D}^\mathrm{expell} \sim 0.1~\mathrm{GeV}$, the dark proton thermal speed in the Earth becomes larger than their incoming $v_{0,p_D}$. This means that a dark proton which enters Earth is quickly expelled by efficient evaporation,
as we describe in Appendix C. The neutral plasma then responds by equilibrating to a negative potential that partially repels the dark electrons just below Earth's surface, impacting DD. However, since no DD experiment we study has significant sensitivity below $m_{p_D} \lesssim 0.1~\mathrm{GeV}$ for $m_{e_D}/m_{p_D} \sim 10^{-4} - 10^{-2}$, this has little impact on our conclusions.

A careful analysis of this sticky swamp regime will be the subject of a future study, since for very small $f_D$, dark electron DD sensitivity boundaries may well lie in this region. It is also possible for the captured population to provide a separate DD signal when it evaporates, as we briefly discuss below.

\textbf{aDM Velocity Distribution at the Earth's Surface --- }
Our analysis above shows that capture effects depend on the ratio $v_{esc}/v_0$. 
In the ionized halo case, since $v_0 \gg v_{esc}$, the effects of capture are negligible, except when the Earth is in the sticky swamp regime. In the case of the ionized disk,
since the escape velocity from Earth orbit to escape the solar system, $v_{esc, \odot} \approx 43~\mathrm{km/s}$, is much larger than the escape velocity from  the Earth's surface, $v_{esc,\oplus} \approx 11~\mathrm{km/s}$, it is actually capture effects from the Sun which entirely dominate DD on Earth. 
This justifies our assumption of neglecting the motion of the celestial body relative to the plasma in the previous section, since the Sun is at rest with respect to the plasma in the ionized disk scenario. 

The parameter space of aDM DD in the ionized disk case is therefore as shown in Fig.~\ref{f.paramspacecartoon}, but with regions A, B, and C determined by the effects of solar capture at the location of the Earth. The Knudsen number that determines the boundary between regimes B and C is now given by,
\begin{equation}
    K_{A,\odot} \equiv \frac{l_{A}}{R_{\odot-\oplus}}   \ ,
\end{equation}
with $R_{\odot-\oplus}\approx 1 \rm AU$ being the distance of the Earth from the Sun. The expressions for $v_{esc,p_D}$ and $v_{esc,e_D}$ in these regimes, Eqn.~\eqref{e.vescgrav} for regions A and C and Eqn.~\eqref{e.veschardscatter} for region B, still apply with the modification $v_{esc,\oplus} \to v_{esc, \odot}$.
$K_{SM,\oplus}$ still determines the boundary of the Earth sticky swamp regime.

If the Sun is in the sticky swamp regime, the dynamics of the captured dark proton population may be complicated inside the Sun and within $\mathcal{O}(R_{\odot}) \ll \rm 1 AU$
of the solar surface, but near Earth, the net effect is bracketed by the predictions of regime A (gravitational effects of the Sun on aDM plasma only) and regime B  (dark proton population trapped in the Sun's gravity well between Sun and Earth), unless $K_{A,\odot} \ll 1$, in which case regime C applies. 
The impact of the captured population on solar heat transfer~\cite{Beram:2025dly, Banks:2024eag} is left for future work.

Outside of the Earth sticky swamp regime, our approach makes it straightforward, in principle, to compute the expected aDM velocity distributions at the location of the Earth as a function of aDM parameters, using detailed calculations of aDM-SM and aDM-aDM scattering rates for capture and evaporation in the Sun. However, this only reveals the precise location of the A-B boundary in Fig.~\ref{f.paramspacecartoon}, and the behavior in the narrow interpolating regime.
Since these region boundaries move depending on the parameters $\epsilon, g_D, f_D$, and $m_{e_D}/m_{p_D}$, and since a DD measurement will not uniquely determine all aDM parameters, a general understanding of DD in the aDM scenario can be obtained by simply considering the (A,C) and B limiting cases for the aDM velocity distributions.
The difference between these cases represents a genuine range of different possible outcomes for DD experiments.
If the Earth is in the sticky swamp regime, then, as discussed above, we can still make conservative DD predictions for dark electrons under the assumptions of regimes A-C. However, we currently cannot predict a minimum DD signal from dark protons.

In the discussion above, we have only considered DD of the incoming ambient aDM, with its velocity distribution modified by capture effects. Our analysis strongly suggests that the captured population in regimes B and D is too slow-moving and diffuse to be directly detectable. However, one source of DD signal that we have not discussed is that of dark protons which leave the Sun or the Earth due to scattering with SM nuclei, either from evaporation (regimes B, D, with speeds given by the interior temperature of the host body, $v_{p_D} \sim (500~\mathrm{km/s})(m_{p_D}/\mathrm{GeV})^{-1/2} $ for the Sun and $\sim 1/50\times$ that for the Earth), or due to the reflection~\cite{Emken:2024nox, An:2017ojc, Emken:2017hnp, Emken:2019hgy, Chen:2020gcl, Emken:2021lgc, An:2021qdl, CDEX:2023wfz, Liang:2023ira} of incoming dark protons via a single hard scattering (all regimes).
This is most relevant for interactions with the Sun, and while the actual flux in DD experiments may be much smaller than that from the ambient dark protons, it may supply a detectable high-velocity dark proton signal for low dark proton masses. This will be the subject of a future investigation.

\begin{figure}
\centering
\begin{tabular}{c}
 \includegraphics[width=0.9\linewidth]{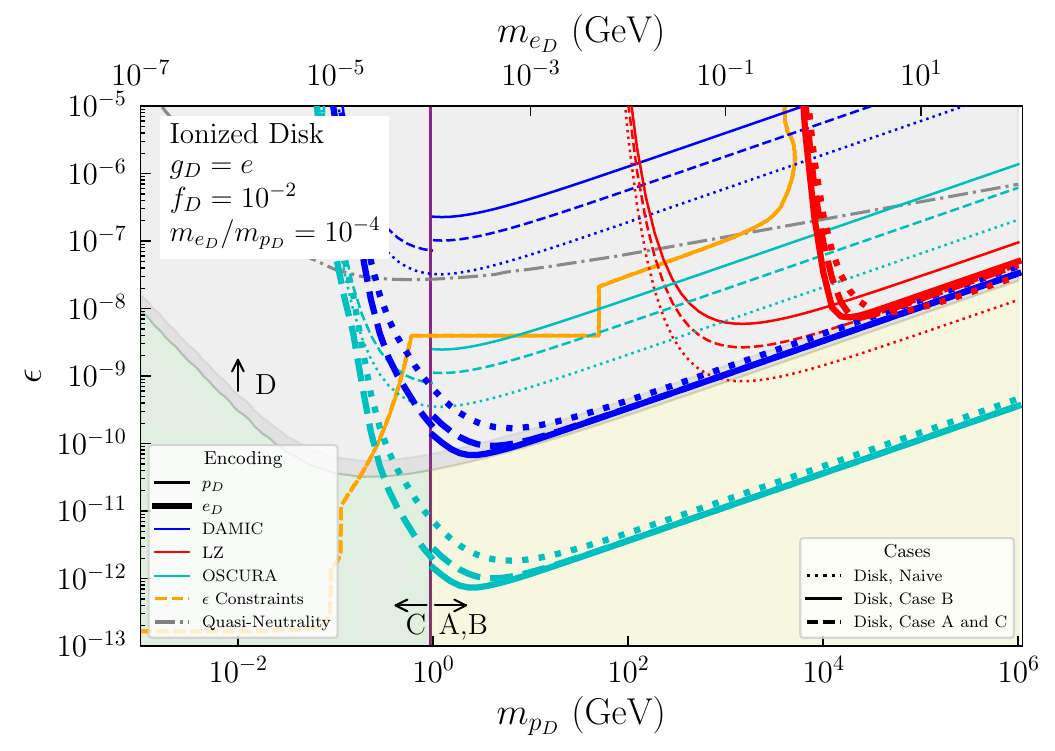}
 \\
\includegraphics[width=0.9\linewidth]{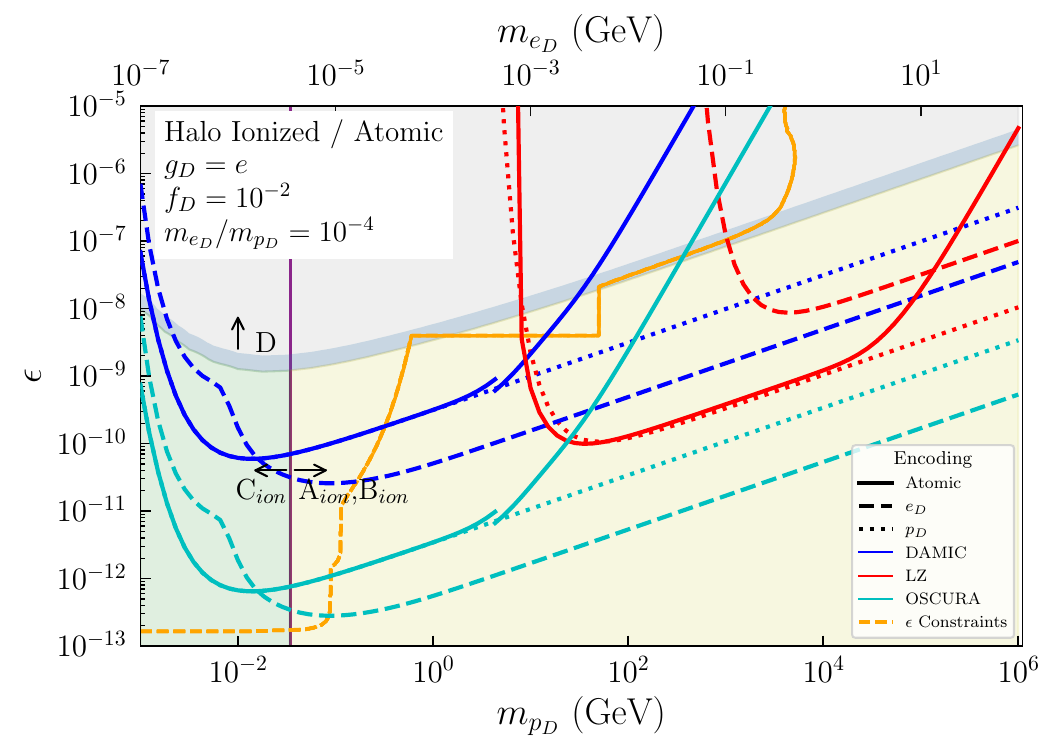}
  \\
  \includegraphics[width=0.90\linewidth]{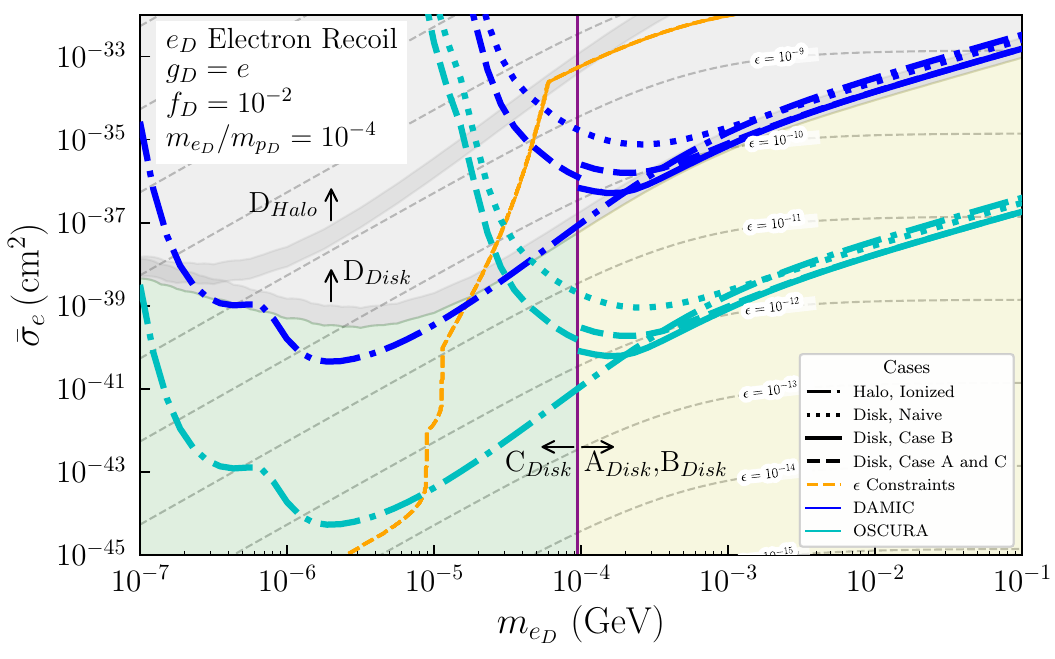}
  \end{tabular}
\caption[]{
\label{fig:DD}
Current bounds and projected limits on aDM from DD for the ionized disk (top panel) and the ionized/atomic halo (middle panel). The bottom panel shows both the ionized disk and halo cases, but only for dark electrons. We take the local DM fraction $f_{D} = 0.01$, $\alpha_D = \alpha_{em}$ and $m_{e_D}/m_{p_D} = 10^{-4}$. 
We used exposures of $1.3 \rm \ kg \ days$ for DAMIC-M \cite{DAMIC-M:2025luv}, $3.3 \rm \ ton \ years$  for LUX-ZEPLIN (LZ) \cite{LZ:2024zvo}, and $30 \rm \ kg \ years$ for OSCURA \cite{Oscura:2022vmi}.
Indicated regions (A, B, C, D) match those of Fig.~\ref{f.paramspacecartoon}. In the ionized disk case, the quasi-neutrality condition is valid below the gray dot-dashed line.
Astrophysical and cosmological mixing bounds~\cite{Vogel:2013raa} are indicated as the orange dashed curve.
In all the cosmologically and astrophysically allowed parts of region D below the quasi-neutrality line that satisfy $m_{p_D} > m^{expel}$ (see Appendix C for details), the dark electron DD bounds are conservative but valid, while the dark proton bounds are overly optimistic. 
}
\end{figure}

\textbf{Direct Detection --- } We are now in a position to place limits from DD on this class of models. The bounds on nuclear recoils from LZ \cite{LZ:2024zvo} are estimated by assuming that signal events above an experiment-specific recoil energy threshold have zero background~\cite{cirelli2025darkmatter,cirelli2025darkmatter,yu20252024tasilecturesdark}, which closely reproduces published limits for standard WIMPs. For the atomic halo, rescaled Helm form factors for the dark atom were included~\cite{helm_FF,dm_recoil_helm_FF}.
Nuclear recoil cross sections about $10^3$ times lower than the LZ limit (for $m_{p_D} \gtrsim 10 \rm \ GeV$) are likely to be impacted by the neutrino fog \cite{OHare:2021utq}.
The bounds on electron recoils from  DAMIC-M \cite{DAMIC-M:2025luv} limits and OSCURA \cite{Oscura:2022vmi} projections are computed assuming zero background for the $2 e^-$ signal, using the DarkELF code \cite{Knapen_2022}. 
The neutrino fog may reduce the cross-section sensitivity of OSCURA by a factor of 2-3~\cite{Essig:2018tss}, but we can neglect this effect for simplicity in demonstrating the effects of capture on DD. 

The results are shown in Fig.~\ref{fig:DD}. 
The top panel shows the current and projected bounds on the mixing parameter $\epsilon$ from both nuclear and electron recoil experiments as a function of the dark proton mass  $m_{p_D}$ in the ionized disk scenario for the following benchmark parameters: local aDM fraction $f_D = 0.01$, $m_{e_D}/m_{p_D} = 10^{-4}$, $\alpha_D = \alpha_{em}$. (For a discussion of the dependence on other aDM parameters beyond this benchmark, see Appendix D.) We see that, across the parameter space, the current limits from electron recoils are stronger than those from nuclear recoils. For the purposes of comparison, we also include a ``Disk, Naive" scenario which incorporates \textit{purely} gravitational focusing (negligible for $e_D$) but no dark electrostatic plasma effects. We see that the peak sensitivity of the DD signal for dark electrons is increased by about one order of magnitude in $\epsilon$, corresponding to two orders of magnitude in the corresponding cross section, $\bar \sigma_e$, compared to the ``Disk, Naive" scenario. (For larger $m_{e_D}/m_{p_D}$, the sensitivity can be enhanced across the entire sensitive mass range, see Fig.~\ref{fig:DD2} in Appendix D.) This
demonstrates the importance of considering dark electrostatic plasma effects for DD even outside the strongly coupled sticky swamp regime. 
Note that astrophysical and cosmological constraints~\cite{Vogel:2013raa} (orange dashed curve) exclude those parts of the sticky swamp regime D with $m_{p_D} \lesssim m_{p_D}^\mathrm{expel} \sim 0.1~\mathrm{GeV}$. In the remaining regions where the quasi-neutrality assumption holds (below the gray dot-dashed line), we can regard our dark electron DD projections as conservative but valid (see the discussion in the previous two sections), while our dark proton constraints in the sticky swamp regime are overly optimistic.

The middle panel again shows the bounds on $\epsilon$ as a function of $m_{p_D}$ for the benchmark parameter values, but for the ionized and atomic halo cases. The constraints on the atomic halo are very close to the bounds on the dark proton event rate in the ionized halo, except in the region of parameter space where the dark electron is heavy, so that the dark Bohr radius is comparable to or smaller than the inverse momentum transfer, leading to the dark atomic form factor reducing sensitivity.
The small discontinuity in the DAMIC and OSCURA atomic halo bounds marks the value of $m_{p_D}$ below which we set $v_{esc, gal} \to \infty$ due to the short mean free path of dark atoms.
We see that for large values of the dark proton mass, the current
bounds from nuclear recoil experiments are stronger, while for smaller values, searches based on electron recoils are more sensitive.

The bottom panel shows the bounds on the cross section $\bar \sigma_e$ for dark electron recoils as a function of the dark electron mass $m_{e_D}$ for the benchmark parameter values. The results are shown for current and future electron recoil experiments for both the ionized halo and ionized disk cases. 
Compared to standard millicharged DM models with a light dark photon mediator ($F(q^2) \propto 1/q^2$), 
the mass reach for $m_{e_D}$ in our aDM benchmarks extends to lower values by a factor of the order of $10^2 (10^4$) for the ionized disk (halo), since the presence of the dark protons means that the dark electron velocity is higher by a factor of the order of $10^1 (10^2)$ than under the standard CDM halo assumption.
Note that the $1/q^4$ 
dependence of the cross section means that for very heavy DM, the reach in the disk case is actually higher than for the halo scenarios. 

It is instructive to compare these DD sensitivities to white dwarf cooling bounds~\cite{Curtin:2020tkm}, which also probe the local aDM distribution. There is significant complementarity, with DD being more sensitive for $m_{p_D} \gtrsim 0.1~\mathrm{GeV}$ and white dwarf cooling being more sensitive for lighter dark protons. However, capture of aDM in white dwarfs needs to be reconsidered taking the dark electrostatic plasma effects discussed in this paper into account, to ensure those bounds are robust.

\textbf{Conclusions --- } We have systematically examined, for the first time, the parameter space, the current bounds, and the projected reach of DD experiments for aDM models that interact with the SM via the dark photon portal.
By carefully examining the conditions which determine the aDM distribution in our Milky Way, we have found that the aDM in our galaxy is likely to be primarily in the ionic form, except in the regime where $\alpha_D > \alpha_{em}$. In this regime, the atomic halo is the most likely distribution in a broad window of aDM parameter space.

We have presented DD constraints for the atomic halo scenario that incorporate the effects of dark atomic form factors and the mean free path in the galaxy. 
In the case when the aDM is ionized, if the system cools slowly, the distribution is likely still in the form of an ionized halo today. 
This scenario predicts very fast dark electrons and hence offers excellent reach for DD.
The dissipative nature of the dark electromagnetic interactions means that for a large part of aDM parameter space, where cooling rates are similar to or faster than for SM hydrogen, 
efficient ionization and cooling in our galaxy leads aDM to form an ionized dark disk with small local velocity dispersion.
The DD signals arising from such a scenario differ greatly from those of aDM that has retained its halo distribution, in either the ionized or atomic state. 

Our analysis establishes that even in the weakly coupled small-mixing regime, dark electrostatic plasma effects arising from gravitational focusing and collisional capture of aDM by celestial bodies like the Earth and the Sun affect the incoming dark electron and proton velocity distributions, and that the size of these effects depends on the ratio $(v_{esc}/v_0)$. 
For the most pessimistic scenario of an ionized aDM disk, comoving with our Sun and a low velocity dispersion of $v_0 \sim 20$~km/s, these effects modify the DD event rates by orders of magnitude, dramatically increasing the expected reach for the most promising signal, DD of dark electrons in electron recoil experiments. 
Our results, in the form of simple analytical limits for various possible dark plasma scenarios, can be readily adopted by future experimental and phenomenological analyses of aDM. 

\textbf{Acknowledgements}
The authors would like to thank Pouya Asadi, Rebecca Leane, Micah Mellors, Norman Murray, Ethan Neil, and John Sipe for helpful conversations.
ZC and IF are supported in part by the National Science Foundation
under Grant Number PHY-2514660 and by the Maryland Center for Fundamental Physics.
The work of DC and KH was in part supported by Discovery Grants from the Natural Sciences and Engineering Research Council of Canada, the Canada Research Chair program, the Ontario Early Researcher Award, and the University of Toronto McLean Award. KH was in part supported by Canada Graduate Scholarship - Doctoral from the Natural Sciences and Engineering Research Council of Canada.
The work of MG was supported by the Israel Science Foundation under Grant No. 1424/23 and by the NSF-BSF grant 2023711. The work of YT was supported by the NSF Grant PHY-2412701. YT would also
like to thank the host of Fermilab URA Visiting Scholar
Program, supported by the URA-22-F-13 fund.

\textbf{AI Disclosure}
In our analysis and the preparation of this manuscript, Claude 
was used to assist with literature searches and fix stubborn LaTex errors.

\appendix

\section{Appendix A: Interaction Rates}
\label{app:scattering}

In this appendix, we describe how the interactions of aDM with the material in the Earth were computed. The calculation of $K_{SM,\oplus}$ within the Earth is complicated because the Earth is composed of solids of different materials. We work in the framework of a two-sphere model of the Earth. In this picture, the Earth is composed of an outer mantle primarily made up of $\text{SiO}_2$ and $\text{MgO}$, and an inner core composed predominantly of $\text{Fe}$. The mantle and the core are each taken to be at a (different) uniform temperature \cite{mantle_composition}. As has been argued in the condensed matter and light DM DD literature, spin-independent cross-sections in solids are conveniently described in terms of the dynamical structure function~\cite{Kahn_2022,pines1962many,noziere_pines,noziere_pines}. 
\begin{align}
     S(q,\omega) = \frac{2 \pi }{V_{sys}} \sum_{m,n} P_m | \langle n | \rho_{-q} | m \rangle |^2 \delta (E_n - E_m - \hbar \omega) \;.
\end{align}
Here $m,n$ label the initial and final states of the system, $\rho$ is the density operator of the target, $P_m$ is the probability for state $m$ in the initial state ensemble, and $V_{sys}$ 
is the volume of the system. The differential cross section for the recoil energy, ${d \sigma}/{d E_{R}}$ ($E_R=\hbar \omega$), for DM species $a$ moving at a speed $v$ can be expressed in terms of the structure function as
\begin{align}
    \frac{1}{\hbar^2 v^2 n_T} \int \frac{d q \ q }{(2 \pi)^2} V^2(q) S(q,\omega) \Theta (\omega_+ - \omega ) \Theta(\omega_- + \omega) \;.
\end{align}
Here $n_T$ is the number density of the target, $V(q)= 4 \pi \kappa \alpha_{em} / q^2$ is the interaction potential arising from the photon mixing, and $\omega_\pm = \pm q v - q^2 / 2 m_a$. For scattering off of SM nuclei, the structure function is well approximated by 
\begin{align}
    S_N (q,\omega) = 2 \pi n_N Z_{eff}^2(q) \delta \left ( \frac{\hbar^2 q^2 }{ 2 m_N} - \hbar \omega\right ) \;.
\end{align}
In this expression, $n_N$ is the number density of nuclei, $m_N$ their mass, and $Z_{eff}(q)$ is the effective charge of the nucleus. As we will be scanning over a wide range of masses and kinematics, it is necessary to include both the standard Helm form factor $F_H$ \cite{helm_FF,dm_recoil_helm_FF,cirelli2025darkmatter} as well as an atomic form factor $F_A$ \cite{Abe_2021} for each species. 
\begin{align}
    Z_{eff} (q) = F_H(q) |Z-F_A(q)|
    \label{Z_eff}
\end{align}
For the electronic contribution it is convenient to relate the structure function to the longitudinal complex dielectric function $\epsilon_T(q,\omega)$ via the fluctuation dissipation theorem \cite{Emken:2024nox,Kahn_2022,Hochberg_2021,pines1962many,noziere_pines,noziere_pines}, 
\begin{align}
     S_T(q,\omega) = & \frac{2}{1 - e^{-\beta_T \hbar \omega}} \frac{\kappa}{V(q)} \text{Im} \left [\frac{-1}{\epsilon_T(q,\omega)}\right ] \;.
\end{align}
Here $\beta_T$ is the inverse temperature of the target material $T$. 
This allows us to employ well-known phenomenological models of the complex dielectric to match to optical data. Specifically, for the electronic contribution, we use the Mermin dielectric \cite{Moldabekov_2015,mermin,Kahn_2022,bonitz2016quantum}, 
\begin{align}
    \epsilon^M (k, \omega,n,\nu) = & 1 + \frac{(\omega + i \nu)[\epsilon_{RPA}(k,\omega + i \nu,n) - 1]}{\omega + i \nu \frac{[\epsilon_{RPA}(k,\omega + i \nu,n) - 1]}{[\epsilon_{RPA}(k,0,n) - 1]}} \;.
\end{align}
Here $\epsilon_{RPA}$ is the random phase approximation (or Lindhard) dielectric described in the above citations, $n$ is the number density of electrons, and $\nu$ is a relaxation time taken to be a constant and determined phenomenologically. To account for the shell structure of each atom of a target $T$ we linearly combine multiple dielectrics (indexed by $i$) as in \cite{slpa_mermin_og_paper,og_linear_combo_mermin_elf_model,kk_and_slpa,mermin_levine_parameter_free_elf_model,Knapen_2021}, truncating each spectrum at some minimum threshold energy $\omega_{edge,i}$. 
\begin{align}
    \text{Im} \left [ \frac{-1}{\epsilon_T (q,\omega)}\right ] 
    = \sum_i A_i \text{Im} \left [ \frac{-\Theta(\omega - \omega_{\text{edge},i})}{\epsilon^M (q,\omega,n_i,\nu_i)}\right ] 
\end{align}
The coefficients $A_i= A_i (q,n_i,\nu_i,\omega_{edge,i})$ are fit to data at $q=0$, constrained as $\sum_iA_i$ =1, and their momentum dependence determined by enforcing charge conservation and analyticity \cite{og_linear_combo_mermin_elf_model,kk_and_slpa,mermin_levine_parameter_free_elf_model,Knapen_2021}. This is equivalent to treating each atomic shell in the target material as a free electron gas with some fixed relaxation rate ($\nu_i$) and a threshold energy for interaction $\omega_{\text{edge},i}$ (though this interpretation should not be taken too literally as the combination is matched to data rather than derived from first principles). Taking the optical limit ($q \to 0$), the Mermin dielectric becomes a Drude dielectric, for which there is an abundance of material-specific data, 
\begin{align}
    \text{Im} \left [ \frac{-1}{\epsilon_T (0,\omega)}\right ] 
    \to \sum_i  \frac{A_i \nu_i \omega \omega_i^2}{\nu_i^2 \omega ^2+\left(
   \omega_i^2 - \omega^2\right)^2} \Theta(\omega - \omega_{\text{edge},i}) \;,
\end{align}
where $\omega_i=\omega_i(n_i)$ is the plasma frequency of the $i^{th}$ shell. Our fits were performed using data from \cite{silicate_shell_data,palik_solids_1}. We also truncate $\rm MgO$ and $\rm SiO_2$ in the mantle at their respective band gaps. We have verified that extrapolating to temperatures and pressures inside the Earth does not significantly modify the resultant structure functions.

Combining both the electronic and nuclear contributions from the target material, we numerically compute the value of $K_{SM,\oplus}$ throughout the aDM parameter space. From this, we can then determine the boundaries of the collisionless Earth regime as shown in the various DD signal plots in the body of this paper. The expression in Eqn.~\eqref{e.lSME} gives an approximation to the full estimates computed with this procedure and used in our DD plots.

\section{Appendix B: The potential in Regions A-C}

The aDM velocity distributions in regions A and C are well described by either a truncated Maxwell-Boltzmann moving under the influence of a potential or a thermal distribution (identical up to the truncation from below), as shown in Eqn.~\eqref{v_dist_sol}. This determines the number density $n_a$ as a function of the potential for $U_a<0$,
\begin{align}
    & n_F (m_a \beta_D)^{3/2}\sqrt\frac{2}{\pi} \begin{cases}
        \int_{v_{esc,a}}^{\infty} d v \ v^2 e^{-\beta_D (\frac{1}{2} m_a v^2 + U_a(r))}  & , \ \rm{A} \\
        \int_{0}^{\infty} d v \ v^2 e^{-\beta_D (\frac{1}{2} m_a v^2 + U_a(r))}  & , \ \rm{C} 
    \end{cases}\\
     = & n_F \begin{cases}
        \left [ \sqrt \frac{4 x}{\pi} + e^x \left ( 1 - \text{Erf}(\sqrt{x})\right ) \right ]_{x = -\beta_D U_a(r)}  & , \ \rm{A} \\
        e^{-\beta_D U_a(r)} & , \ \rm{C} \;.
    \end{cases}
    \label{densities}
\end{align}
The equilibrium configuration is determined by self-consistently solving the Poisson equation for the dark electrostatic potential $\phi_D$,
\begin{align}
    -\nabla^2\phi_D = g_D \left [n_{p_D}(r) - n_{e_D}(r)\right ] \;.
\end{align}

We can solve the Poisson equation perturbatively by using the fact that in regimes A, B, and C, the Debye screening length is much shorter than the length scales associated with the gradients in the potential, and so the ionized plasma is screened very efficiently. The equilbrium configuration is then quasi-neutral, so that $n_{p_D} \approx n_{e_D}$. Writing 
$\phi_D \approx \phi_0 + \delta \phi$, we have $n_{p_D}(\phi_0) = n_{e_D}(\phi_0)$, with $\delta\phi \ll \phi_0$. Then we have,
\begin{align}
    m_p \phi_g + g_D \phi_0 = & m_e \phi_g - g_D \phi_0 \\
    \implies  \phi_0=& -\frac{m_p}{2 g_D} \phi_g
    \label{a_c_potential_0} \; ,
\end{align}
where we have also dropped terms suppressed by $m_{e_D} / m_{p_D}$.
Corrections to the leading order solution arise since $\nabla^2 \phi_0 \neq 0$. Perturbing around the leading solution as $\phi_D \approx \phi_0 + \delta \phi$, we find that
\begin{align}
    \delta \phi \approx \phi_0 \left ( \frac{\lambda_D(r)}{R_{\odot-\oplus}}\right )^2 \;.
\end{align}
Here $\lambda_D(r)$ is the \textit{local} Debye length, which determines the screening length of the plasma at location $r$ and is given by
\begin{align}
    \lambda_D^{-2}(r) \equiv & -g_D \frac{d}{d\phi_D}\left [n_{p_D}(r) - n_{e_D}(r)\right ]_{\phi_D=\phi_0} \;. \\
    = & \lambda_D^{-2} \rho( v_{esc,\odot}^2 / v_0^2 ) \;.
    \label{local_debeye}
\end{align}
In this expression, $\lambda_D = 1 / \sqrt{2 \beta_Dg_D^2 n_F}$ is the Debye length defined in the body of the text and $\rho$ is a regime-dependent function of the escape velocity which satisfies $\rho \approx 1$ for $r \gg R_{\odot-\oplus}$, so that $\lambda_D(r)$ coincides with the usual Debye length in the absence of gravitational potential. We also note that near the Earth, and in all regimes, $\rho \gtrsim 1$ so that $\lambda_D(r) \lesssim \lambda_D$. Then, since $\lambda_D \ll R_{\odot-\oplus}$ throughout our parameter space, the distinction between the two notions of Debye length is not relevant for our analysis of regions A, B, and C, and we can safely work in the limit $\phi_D \approx \phi_0$ throughout.
This explains Eqn.~\eqref{thermalised_phi_D} stated in the body of the text. 

The analysis of region B closely follows the discussion above. The expression for the ambient number density takes the same form as for region A in Eqn.~(\ref{densities}). However, for this case, we must also include a captured number density in the Poisson equation. For $r< r_{max}$ we then find 
\begin{align}
    -\nabla^2\phi_D = & g_D \left [n_{p_D}(r) - n_{e_D}(r)\right ] + g_D n^C_{p_D}(r) \\
    = & \frac{m_{p_D}}{g_D} 4 \pi G \rho_{\odot} \Theta(R_\odot - r) \;.
\end{align}
In the last line, we have used the ansatz described in the body of the text that for $r<r_{max}$ we have $g_D \phi_D = -U_0 - m_{p_D} \phi_g(r)$, with $U_0$ a positive constant.
In the large accumulation limit (where $\beta_D m_{p_D} |\phi_g(r_{max})| \ll 1$ \footnote{Note that in this limit $r_{max}$ may be much larger than $R_{\odot-\oplus}$. However, given that $U_0$ is a constant, fixing the potential at a large radius where the density can be linearized will determine the potential near the Earth.}), the number of captured dark protons in a thin shell of thickness $dr$ at a radius $r<r_{max}$ such that $\beta_D m_{p_D} |\phi_g(r)| \ll 1$ can be obtained by inserting Eqn.~\eqref{densities} into the Poisson equation above and expanding. Working at leading order in $m_{e_D} / m_{p_D}$, we find
\begin{align}
     d r \ 4 \pi r^2 n_{p_D}^C(r) \approx d r \ 4 \pi r^2 n_F \beta_D \left ( \frac{m_{p_D} G M_\odot}{r} - 2 U_0 \right ) \;.
\end{align}
From this, we see that the maximum radius out to which there is non-zero captured dark proton charge is given by
\begin{align}
    r_{max} \equiv \frac{m_{p_D} G M_\odot}{2 U_0} \;.
\end{align}
Further the number density of captured charges decreases as $1/r$ for large radii (with $r\ll r_{max}$). The condition $\beta_D m_{p_D} |\phi_g(r)| \ll 1$ is satisfied for $r \gg R_{\odot-\oplus}$, which then implies $U_0 \ll m_{p_D} |\phi_g(R_{\odot-\oplus})|$ and the dark electrostatic potential becomes
\begin{align}
    \phi_D(R_{\odot-\oplus}) \approx -\frac{m_{p_D}}{g_D} \phi_g(R_{\odot-\oplus}) \;.
\end{align}
In physical terms, the dark proton gravitational potential well is nearly filled in the large accumulation limit, so that (as we assumed above) $\beta_D m_{p_D} |\phi_g(r_{max})| \ll 1$ and $U_0 \ll m_{p_D} |\phi_g(R_{\odot-\oplus})|$. Increasing the amount of captured charge only serves to increase the radius out to which there is captured charge. Then, at leading order in $R_{\odot}/r_{max}$, the total captured charge is given by
\begin{align}
    N_{p_D}^C \approx \frac{\pi}{6} n_F \beta_D  \frac{(G m_{p_D} M_\odot)^3}{U_0^2} \;,
\end{align}
showing that this is a one-parameter family of solutions determined by the total captured charge. This can be used to solve self-consistently for the value of $U_0$ that balances the capture and evaporation rates of dark protons. However, as stated in the section on the aDM velocity distribution at the Earth's surface, this is not necessary given that for $r_{max} < R_{\odot-\oplus}$, we recover the solution in region A, and for $r_{max} \gg R_{\odot-\oplus}$, we are in the above large accumulation limit. So, apart from a narrow interpolating region where $ r_{max}\sim R_{\odot-\oplus}$, the limiting cases A, B, and C cover the entire aDM parameter space outside the sticky swamp regime.

\section{Appendix C: Sticky Swamp (Region D)}

\begin{figure}
    \centering
    \includegraphics[width=0.5\textwidth]{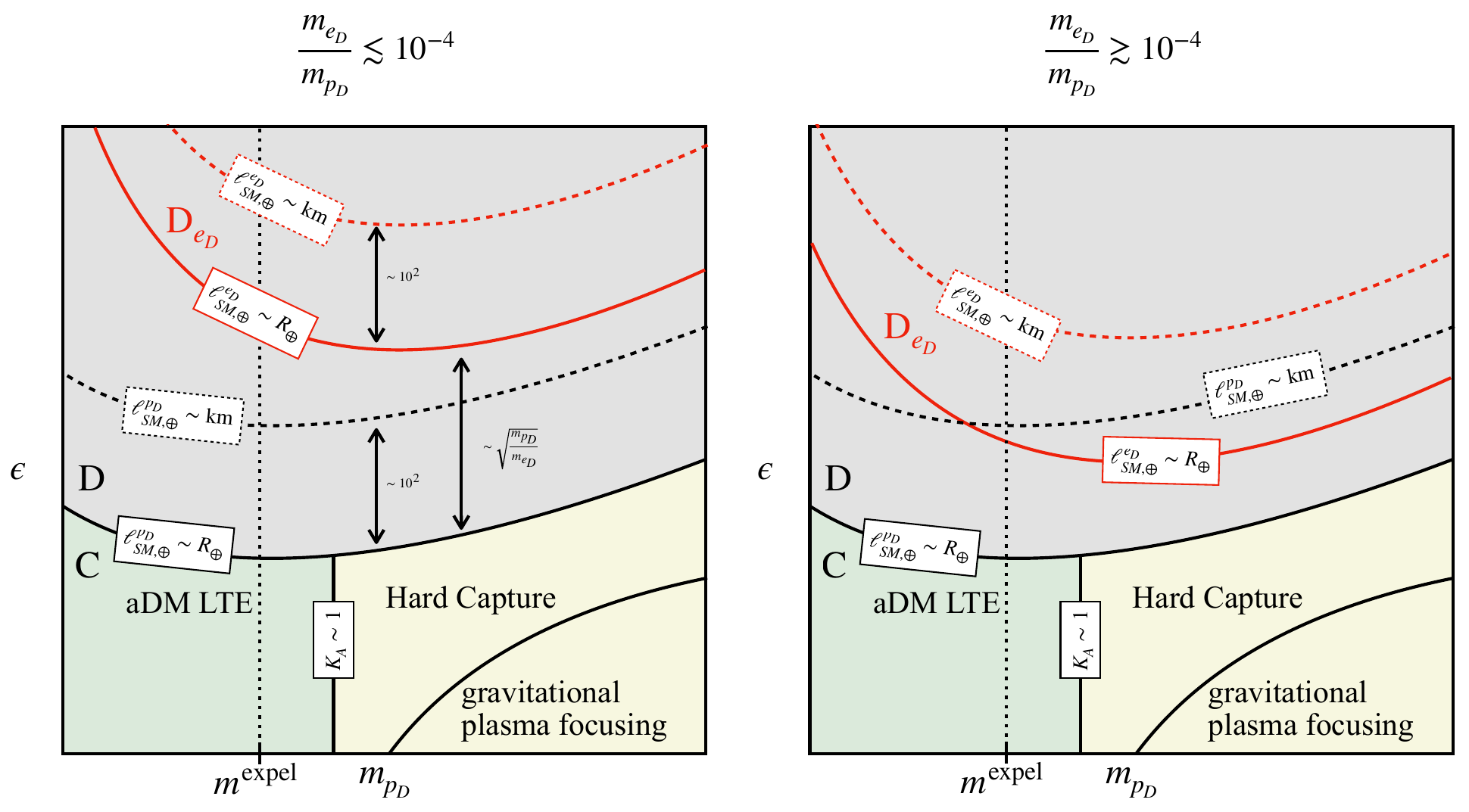}
    \caption{
    Distinct regions of parameter space in the sticky swamp regime, which are discussed in detail in Appendix C. In region D, $l_{SM,\oplus}^{p_D} \ll R_\oplus$, so dark protons that penetrate the Earth quickly thermalize with it, but $l_{SM,\oplus}^{e_D} \gg R_\oplus$, so that electrons can flow unimpeded through the Earth. In region D$_{e_D}$ (above the red solid line), the Earth thermalizes both species. Above the black dashed line, dark protons are thermalized by typical DD experiment overburdens before reaching the detector. In this case, the experiment is effectively shielded, and the event rate is expected to drop dramatically. Likewise, the same is true above the dashed red line for dark electrons. For $m_{p_D} \lesssim m^\mathrm{expel} \sim 0.1~\mathrm{GeV}$, the thermal speed of both $e_D$ and $p_D$ in the Earth is higher than their respective ambient velocity dispersions, necessitating separate treatment.}
    \label{f.stickyparamspace}
\end{figure}

A more detailed illustration of the aDM capture parameter space in the sticky swamp regime is shown in Fig.~\ref{f.stickyparamspace}, where we distinguish the region where the Earth is opaque to dark protons only (D) from the even more strongly coupled region where it is also opaque to dark electrons ($\mathrm{D}_{e_D}$).
In this appendix, we argue that while computing the detailed distribution at Earth's surface in these regimes is beyond our scope, we can still show that the DD sensitivity projections for dark electrons derived in this paper are valid and conservative estimates provided the quasi-neutrality condition holds and that $m_{p_D} \gtrsim m^{expel} \equiv 4 T_E / v_0^2 \sim 0.1 \rm \ GeV$, where $T_E$ is the temperature in the Earth and $v_0$ is the velocity dispersion of the ionized disk benchmark distribution.
We also show that, in the regions where our analysis is valid, self-shielding due to a large captured aDM number density is never a factor for DD, updating the results of earlier studies~\cite{Foot:2018jpo, LUX:2019gwa}.

Our analysis will rest on the validity of the quasi-neutrality condition near Earth's surface. As we described in deriving Eqn.~\eqref{a_c_potential_0}, a consistent quasi-neutral ansatz relies on the Debye screening length being much shorter than the length scales associated with gradients of the potential, so that $\lambda_D^2(r) \nabla^2 \phi_D \ll \phi_D$. If we have quasi-neutrality near the surface, determining the behavior of the plasma near the surface of Earth is straightforward, as we only need to solve for the value of the potential and number density near the surface. In scenarios where quasi-neutrality is not valid, the potential must be solved for globally, including the interior of the Earth, to determine the value at the surface \cite{etde_5770448,KRiemann_1991}. In the following discussion, we will proceed by assuming quasi-neutrality holds near the surface, then check for consistency once a solution is in hand. In Figs.~\ref{fig:DD} and~\ref{fig:DD2}, the quasi-neutrality line denotes the maximum value of $\epsilon$ for which this condition can be self-consistently assumed, and is computed using the results in the following sections.

\subsubsection{Dark Electron Sticky Swamp (D$_{e_D}$) for $m_{p_D} \gtrsim m^{expel} \sim 0.1 \rm \ GeV$}

We begin by considering the regime where the Earth is opaque to both dark protons and dark electrons.
In Fig.~\ref{f.stickyparamspace}, this is the region above the red solid line (ignore the dashed lines for now) denoted as $\mathrm{D}_{e_D}$. In this regime, any ambient species that enters the Earth is captured and comes into thermal equilibrium with the Earth with $\sim100\%$ efficiency. Within the boundaries of this region, both the potential $\phi_D$ and number density of captured charges near the surface of Earth ($n_E$) are independent of $\epsilon$ (save for a caveat that we will outline below). If we consider a simplified model of the Earth-ambient-aDM-plasma system with $v_E=0$ (the Earth is comoving with the ambient plasma) and neglecting the Earth's gravitational potential, then we can determine both $\phi_D$ and $n_E$ by assuming the Earth comes to a time-independent equilibrium configuration. This is enforced by imposing zero net flux at the surface of the Earth. We also assume quasi-neutrality of the plasma near the surface (which must be checked for consistency once a solution is in hand). If this condition is violated, global information (the full profile of the potential below the Earth's surface) is required in order to determine the potential at the surface. In principle, this can be determined, but it lies well beyond the scope of our analysis. Once we impose quasi-neutrality, the number 
density of charges in the Earth near the surface is common to both species, $n_E \equiv n_{E,p_D} = n_{E,e_D}$.

In this simplified model, in equilibrium\footnote{We have checked using ~\cite{Hinton1983} that a diffusive equilibrium is reached over the lifetime of Earth throughout our parameter space.}, the incoming flux ($\Phi^{in}$) and outgoing flux  ($\Phi^{out}$) for each species are balanced at $\phi_D=0$, with $\Phi^{in}_a = A_{\oplus} n_F v_{0,a}$ and $\Phi^{out}_a = A_\oplus n_{E} v_{th,a}$\footnote{
This picture is backed up by estimates of $e_D, p_D$ diffusion time- and length-scales~\cite{Hinton1983} between capture and evaporation, which are both small compared to the Earth day and size. Furthermore, using purely diffusive estimates for the captured population reproduces the results of the quasi-neutrality assumption \cite{S_Blanco_2003} (if a stronger assumption is made that the Earth is homogeneous).\label{foot.diffusive}}. Here $A_{\oplus}$ is the area of the Earth. Since both $v_0$ and the thermal speed $v_{th}$ for $e_D$ and $p_D$ are related by the same $\sqrt{m_{p_D}/m_{e_D}}$ factor, the ratio of the incoming and outgoing fluxes is identical for each species and gives the captured number density near the surface at equilibrium as $n_E = n_F \sqrt{T_D / T_E}\propto \sqrt{m_{p_D} / m^{expel}}$ (where $T_E$ is the temperature of the Earth). From this solution, using the ambient-thermalized stopping length for each species $l_{A-T}$ from \cite{Hinton1983} (valid for test particle scattering off both cold and hot plasmas), we find that $l_{A-T} > R_\oplus$ for all masses we consider, meaning that the density of dark charges in D$_{e_D}$ is never high enough to cause collisional shielding.

Restoring the realistic $v_E \sim 30 \rm \ kms^{-1}$ in $\mathrm{D}_{e_D}$ will introduce anisotropies in the potential at the surface due to the increased dark proton influx on the upwind side (facing into the aDM wind) and decreased (or entirely eliminated) flux on the downwind side (facing away from the aDM wind). Since $v_{0,p_D} < v_E \ll v_{0,e_D}$, the kinematic impact of $v_E$ on dark electrons is much smaller, and the upwind (downwind) side will acquire a positive (negative) compensating potential at equilibrium.\textsuperscript{\ref{foot.diffusive}}
However, since $v_{0,p_D} < v_E$, even if we assume that no protons reach the Earth's surface on the downwind side, the event rates computed in the body are still a valid conservative estimate. 
This can be understood as follows. 
Assume, pessimistically, that on the downwind side, the dark proton incoming flux vanishes, and as a result, quickly establishes a negative potential such that the incoming dark electron flux is also zero. 
Now consider the upwind side, and solve for the potential by approximating the upwind side as a flat plane moving into the plasma. 
We find that $\beta_D g_D \phi_D \sim 10$, compared to the vanishing potential we found for $v_E = 0$. This corresponds to an increase in the dark electron flux and velocity by more than a factor of 2.
Therefore, averaged over a single day, the dark electron DD signal will be greater than if we had ignored the effect of the Earth in the D$_{e_D}$ regime entirely.\footnote{Specifically, since both mean speed and ambient density of $e_D$ scale with $\sqrt{\phi_D}$, both would be enhanced by a factor of a few.}
We see from this discussion that the motion of the Earth through the aDM plasma in regime $\mathrm{D}_{e_D}$  leads to a daily modulation of the signal, which could, in principle, be detected. Quantitative statements would require more careful study, which we leave for future work. 

The assumption of quasi-neutrality can now be checked for consistency. The gradients in the potential are determined by the length scales over which the number densities of the plasma change.
Given that $n_E \neq n_F$, and that the dark electron and dark proton thermalize over length scales $l_{SM,\oplus}^{e_D},l_{SM,\oplus}^{p_D}$ with $l_{SM,\oplus}^{e_D} \gg l_{SM,\oplus}^{p_D}$, the net charge density will change over a length scale set by $l_{SM,\oplus}^{p_D}$.
Using the number density computed above for the comoving Earth, we can compute $\lambda_D(r)$ and estimate the maximum value of $\epsilon$ for which $\lambda_D(r) < l_{SM,\oplus}^{p_D}$. That resulting maximum value is indicated by the quasi-neutrality line in Fig.~\ref{fig:DD}. For mixings larger than this, our analysis does not apply, while below it, the assumption of quasi-neutrality is self-consistent.
Finally, including a non-zero gravitational potential does not change our conclusions since 
$v_{esc,\oplus}^2 \ll v_0^2 ,v_E^2$ so the potential itself introduces only a small correction to the flux balancing. 
In summary, our analysis of the electron sticky swamp regime implies that, in the region where the quasi-neutrality condition is valid and $m_{p_D} \gtrsim m^{expel}$, the DD constraints in the body of the text are conservative for dark electrons, but cannot be trusted for dark protons.

\subsubsection{Dark Proton Sticky Swamp (D) for $m_{p_D} \gtrsim m^{expel} \sim 0.1 \rm \ GeV$}

We now consider region D at smaller values of the kinetic mixing. In this region, dark protons that enter the Earth are captured and come into thermal equilibrium with the Earth. Dark electrons, however, are not captured but flow freely through the Earth, and so their net flux through the surface is automatically zero. Quasi-neutrality enforces $n_{E,p_D} = n_{e_D} - n_{p_D} \approx n_{e_D}$ (for $\beta_D g_D \phi_D \gtrsim 1$ which we will soon show to hold).
Then $\phi_D(R_\oplus)$ can be determined by enforcing no net flux of dark protons through the surface of the Earth at equilibrium \footnote{Since the plasma is collisionless over Earth length scales, the diffusive equilibrium condition checked in the D$_{e_D}$ regime applies here as well; a balanced flux is a valid assumption.}. The dark proton fluxes for this scenario (again for $v_E =0$ and ignoring the Earth's gravitational potential) are computed using Eqns.~\eqref{v_dist_sol} and \eqref{densities}. This yields $\Phi^{in}_{p_D} \propto A_\oplus n_F e^{-\beta_D g_D \phi_D} v_0$ 
and $\Phi^{out}_{p_D} \propto A_\oplus n_{E,p_D} v_{th,p_D}$. The solution for $\beta_D g_D \phi_D$ is positive for $m_{p_D} > m^{expel}$ and increases with the dark proton mass. For $m_{p_D} \gg m^{expel}$, the equilibrium solution is roughly given by $\beta_D g_D \phi_D \approx \frac{1}{2} \ln(\pi m_{p_D} / 2 m^{expel})$. This gives an approximate number density at the surface of $n_E \approx n_F\sqrt{2 / \pi \ln(\pi m_{p_D} / 2 m^{expel})}$ for large $m_{p_D}$. This scaling of the number density with the dark proton mass is much slower than in the D$_{e_D}$ regime, and so $n_E$ is generally much lower in D than in D$_{e_D}$ at high masses. There is a simple physical explanation for this. In D$_{e_D}$, both species can accumulate to a large common density while maintaining quasi-neutrality, whereas in D, to increase $n_E$, the free-flowing dark electrons must be focused with a large potential. This is inefficient given that $n_{e_D}/n_F = \mathcal{O}(\sqrt{\beta_D g_D \phi_D })$ for $\beta_D g_D \phi_D  \gg 1$. 

With $v_E \neq 0$, a similar analysis as in the D$_{e_D}$ regime shows that $\phi_D$ is also increased on the upwind side by more than it decreases on the downwind side. As such, averaged over a single day, the DD constraints computed for dark electrons by neglecting  Earth capture effects are conservative for $m_{p_D} > m^{expel}$ (where the potential is positive). 
Further, given the modest increase in the number density relative to the ambient population in the regime where our analysis is valid, collisional shielding is not an issue.
As in the D$_{e_D}$ regime, we can use the number density computed here to estimate $\lambda_D(r)$. The maximum mixing for which $\lambda_D(r) < l_{SM,\oplus}^{p_D}$ is indicated by the quasi-neutrality line in Fig.~\ref{fig:DD}.
Finally, including a non-zero gravitational potential does not change our conclusions since
$v_{esc,\oplus}^2 \ll v_0^2 ,v_E^2$, and so it only introduces a small correction to the flux balancing.
Therefore, neglecting the effects of the Earth underestimates DD sensitivity to dark electrons in regime D, provided the quasi-neutrality condition is satisfied and that $m_{p_D} > m^{expel}$.

\subsubsection{Overburden Shielding}

The black and red dashed lines in Fig.~\ref{f.stickyparamspace} indicate the region where the overburden of a typical DD experiment shields the detector from the ambient dark proton or dark electron flux. 
Since we have made the case that in regimes D and $\mathrm{D}_{e_D}$, ignoring Earth capture allows our dark electron DD limits to be used as a conservative sensitivity estimate while dark proton predictions are unreliable, the only relevant line for us is the red dashed line, above which the overburden shields the incoming dark electron flux. 
However, for our benchmark points, this is at such large values of the kinetic mixing that it is excluded by other measurements or far beyond our region of interest.

\subsubsection{Region D$_{e_D}$ for $m_{p_D} \lesssim m^{expel} \sim 0.1 \rm \ GeV$}

\begin{figure}
\centering
\begin{tabular}{c}
 \includegraphics[width=0.9\linewidth]{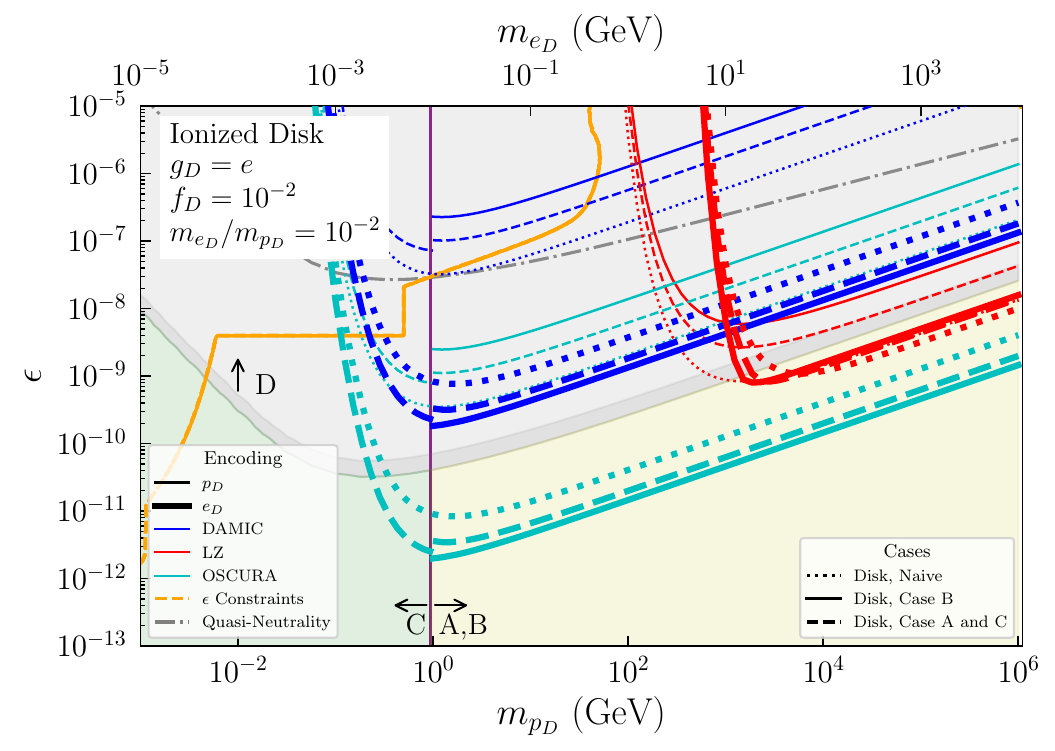}\\
 
\includegraphics[width=0.9\linewidth]{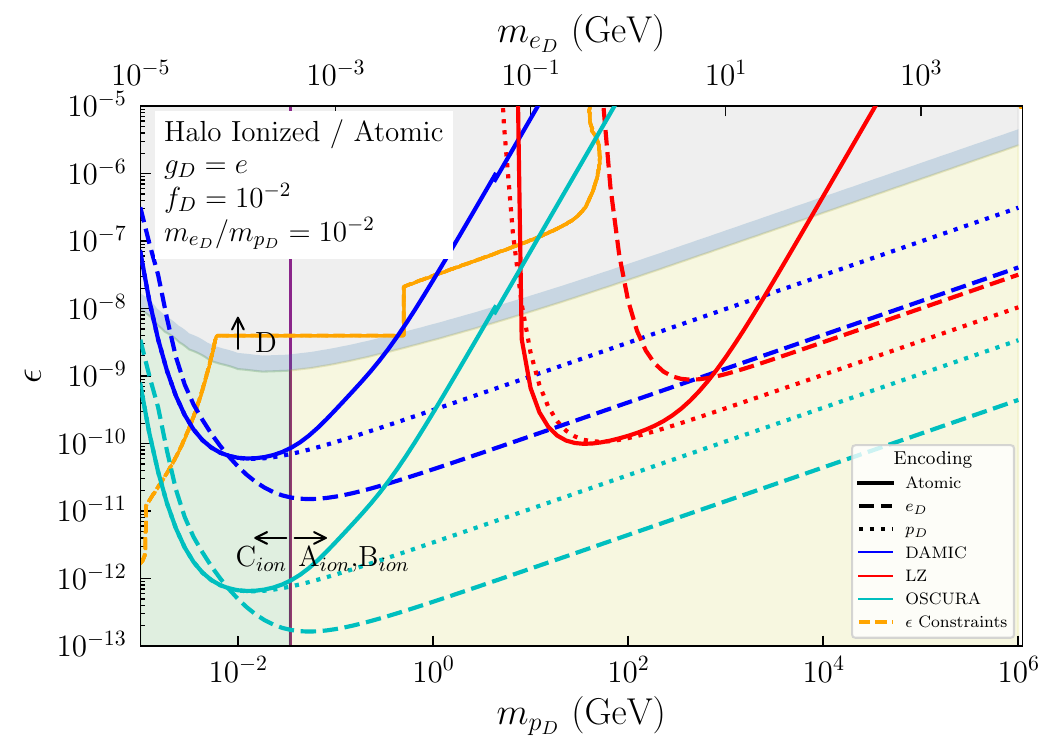}
  \\
  \includegraphics[width=0.9\linewidth]{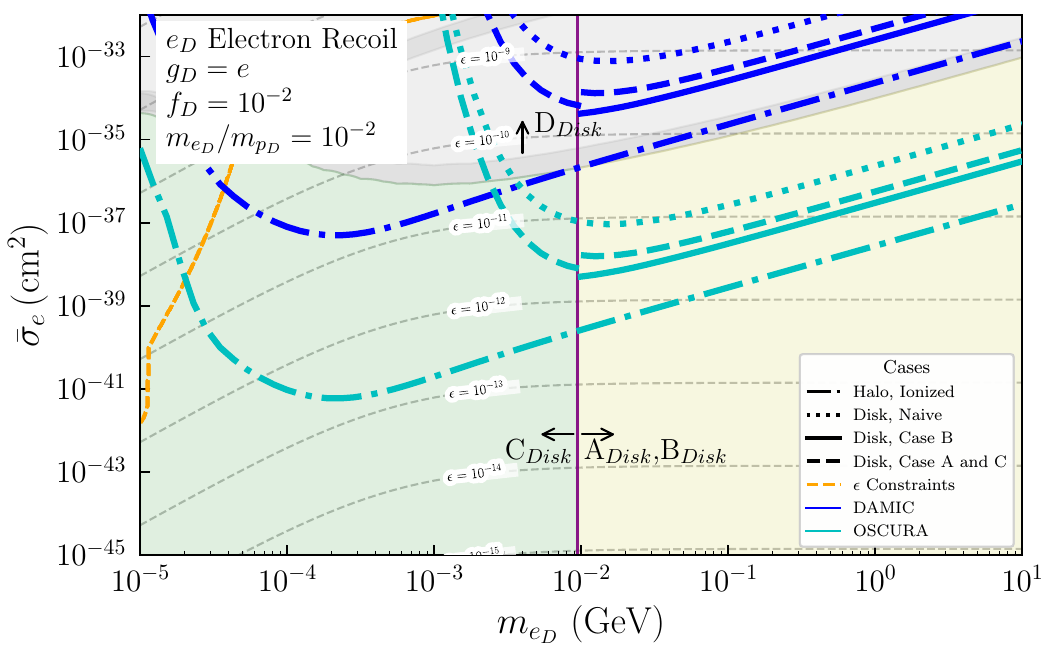}
  \end{tabular}
\caption[]{\label{fig:DD2}
Same as Fig.~\ref{fig:DD}, but for $m_{e_D}/m_{p_D} = 10^{-2}$.
}
\end{figure}

The arguments above need to be reconsidered if $m_{p_D} \lesssim m^{expel} \sim 0.1 \rm \ GeV$. In this regime, regardless of other aDM parameters, the thermal speeds of both species inside the Earth are larger than their incoming velocities in the dark disk distribution. 
In this scenario, the Earth is hot relative to the ambient plasma. Then, in the D$_{e_D}$ region, both incoming species are reflected with a high probability. \textsuperscript{\ref{foot.diffusive}} This can be seen from the flux balancing estimates above, which in the D$_{e_D}$ regime yield $n_E < n_F$.
This leads to a possible exception to the arguments made in the $m_{p_D} \gtrsim m^{expel}$ case. If the dark protons are thermalized over a distance $l_{SM,\oplus}^{p_D}$ much less than a kilometer below the surface, and $\lambda_D(r) \ll l_{SM,\oplus}^{p_D}$, then the plasma responds fast enough to the change in density $n_F \to n_E < n_F$ to maintain quasi-neutrality. This implies that even if the electrons do not scatter significantly over a $\sim \rm km$ (the overburden of a typical DD experiment), they will respond electrostatically to the dark protons to maintain quasi-neutrality. This implies that the dark electron flux at the detector will be reduced by roughly a factor of $\sim n_E / n_F$, thereby suppressing the expected signal. 
However, for our ionized disk benchmark cases shown in Figs.~\ref{fig:DD} and~\ref{fig:DD2}, the mass reach of current and near future DD experiments already lies above $m^{expel}$ (and for $m_{e_D}/m_{p_D} = 10^{-4}$ is further excluded by cosmological and astrophysical constraints).

\subsubsection{Region D for $m_{p_D} \lesssim m^{expel} \sim 0.1 \rm \ GeV$}

In regime D, for $m_{p_D} \lesssim m^{expel}$, the dark protons are reflected from the Earth with high probability, while the dark electrons pass through it. 
Here again, we find that $n_E < n_F$, with the gradients appearing over a length $l_{SM,\oplus}^{p_D}$. Then, for $\lambda_D(r) \ll l_{SM,\oplus}^{p_D}$, the ambient dark electron distribution will adjust to maintain quasi-neutrality so that $n_{e_D} = n_E$ within a few dark proton stopping lengths of the surface.
A negative potential near the surface is now required to repel dark electrons and balance the flux of dark protons.
Then, because of the suppression of the dark electron number density just below the surface, our calculation of the DD signal from dark electrons in the main text is not valid for $m_{p_D} \lesssim m^{expel}$ in the D regime.

\section{Appendix D: Dependence on other aDM parameters}

It is straightforward to understand how the results in Fig.~\ref{fig:DD}  generalize to other aDM parameters. The boundary between regimes C and A/B shifts slightly when $g_D$ or the local aDM fraction $f_D$ is changed. 
Changing the dark gauge coupling $g_D$ shifts all curves in the vertical direction by the same amount, since the effective interaction with the SM is given by $\epsilon g_D$. Similarly, changing $f_D$ again shifts the DD sensitivity curves in the vertical direction, since event rates scale as $ f_D \epsilon^2$. The boundaries between regions A-C will also shift as $g_D$ and $f_D$ are changed.

The dependence on the dark proton and dark electron masses is more complicated.
In Fig.~\ref{fig:DD2}, we show a version of Fig.~\ref{fig:DD} with a higher dark electron to dark proton mass ratio, $m_{e_D}/m_{p_D} = 10^{-2}$. The most important difference is that the orange contour of cosmological/astrophysical constraints moves to the left in proportion to the change in $m_{e_D}$, while the DD reach for dark electrons improves significantly, as shown by sensitivity curves moving to the left and down. We also note that since the experimental DD reach for the dark disk distribution is restricted to values of $m_{p_D}$ above 0.1 GeV, our sensitivity estimates for the sticky swamp regime are not affected by the restriction $m_{p_D} \gtrsim m^{expel}$.

\bibliographystyle{apsrev4-2}
\bibliography{Refs}

\begin{thebibliography}{108}%
\makeatletter
\providecommand \@ifxundefined [1]{%
 \@ifx{#1\undefined}
}%
\providecommand \@ifnum [1]{%
 \ifnum #1\expandafter \@firstoftwo
 \else \expandafter \@secondoftwo
 \fi
}%
\providecommand \@ifx [1]{%
 \ifx #1\expandafter \@firstoftwo
 \else \expandafter \@secondoftwo
 \fi
}%
\providecommand \natexlab [1]{#1}%
\providecommand \enquote  [1]{``#1''}%
\providecommand \bibnamefont  [1]{#1}%
\providecommand \bibfnamefont [1]{#1}%
\providecommand \citenamefont [1]{#1}%
\providecommand \href@noop [0]{\@secondoftwo}%
\providecommand \href [0]{\begingroup \@sanitize@url \@href}%
\providecommand \@href[1]{\@@startlink{#1}\@@href}%
\providecommand \@@href[1]{\endgroup#1\@@endlink}%
\providecommand \@sanitize@url [0]{\catcode `\\12\catcode `\$12\catcode
  `\&12\catcode `\#12\catcode `\^12\catcode `\_12\catcode `\%12\relax}%
\providecommand \@@startlink[1]{}%
\providecommand \@@endlink[0]{}%
\providecommand \url  [0]{\begingroup\@sanitize@url \@url }%
\providecommand \@url [1]{\endgroup\@href {#1}{\urlprefix }}%
\providecommand \urlprefix  [0]{URL }%
\providecommand \Eprint [0]{\href }%
\providecommand \doibase [0]{https://doi.org/}%
\providecommand \selectlanguage [0]{\@gobble}%
\providecommand \bibinfo  [0]{\@secondoftwo}%
\providecommand \bibfield  [0]{\@secondoftwo}%
\providecommand \translation [1]{[#1]}%
\providecommand \BibitemOpen [0]{}%
\providecommand \bibitemStop [0]{}%
\providecommand \bibitemNoStop [0]{.\EOS\space}%
\providecommand \EOS [0]{\spacefactor3000\relax}%
\providecommand \BibitemShut  [1]{\csname bibitem#1\endcsname}%
\let\auto@bib@innerbib\@empty
\bibitem [{\citenamefont {Cirelli}\ \emph {et~al.}(2025)\citenamefont
  {Cirelli}, \citenamefont {Strumia},\ and\ \citenamefont
  {Zupan}}]{cirelli2025darkmatter}%
  \BibitemOpen
  \bibfield  {author} {\bibinfo {author} {\bibfnamefont {M.}~\bibnamefont
  {Cirelli}}, \bibinfo {author} {\bibfnamefont {A.}~\bibnamefont {Strumia}},\
  and\ \bibinfo {author} {\bibfnamefont {J.}~\bibnamefont {Zupan}},\ }\href
  {https://arxiv.org/abs/2406.01705} {\bibinfo {title} {Dark matter}} (\bibinfo
  {year} {2025}),\ \Eprint {https://arxiv.org/abs/2406.01705} {arXiv:2406.01705
  [hep-ph]} \BibitemShut {NoStop}%
\bibitem [{\citenamefont {Yu}(2025)}]{yu20252024tasilecturesdark}%
  \BibitemOpen
  \bibfield  {author} {\bibinfo {author} {\bibfnamefont {T.-T.}\ \bibnamefont
  {Yu}},\ }\href {https://arxiv.org/abs/2506.05234} {\bibinfo {title} {2024
  tasi lectures: A dark matter primer}} (\bibinfo {year} {2025}),\ \Eprint
  {https://arxiv.org/abs/2506.05234} {arXiv:2506.05234 [hep-ph]} \BibitemShut
  {NoStop}%
\bibitem [{\citenamefont {Kaplan}\ \emph {et~al.}(2010)\citenamefont {Kaplan},
  \citenamefont {Krnjaic}, \citenamefont {Rehermann},\ and\ \citenamefont
  {Wells}}]{kaplan2010atomic}%
  \BibitemOpen
  \bibfield  {author} {\bibinfo {author} {\bibfnamefont {D.~E.}\ \bibnamefont
  {Kaplan}}, \bibinfo {author} {\bibfnamefont {G.~Z.}\ \bibnamefont {Krnjaic}},
  \bibinfo {author} {\bibfnamefont {K.~R.}\ \bibnamefont {Rehermann}},\ and\
  \bibinfo {author} {\bibfnamefont {C.~M.}\ \bibnamefont {Wells}},\ }\href@noop
  {} {\bibfield  {journal} {\bibinfo  {journal} {Journal of Cosmology and
  Astroparticle Physics}\ }\textbf {\bibinfo {volume} {2010}}\bibinfo  {number}
  { (05)},\ \bibinfo {pages} {021}}\BibitemShut {NoStop}%
\bibitem [{\citenamefont {Chacko}\ \emph {et~al.}(2006)\citenamefont {Chacko},
  \citenamefont {Goh},\ and\ \citenamefont {Harnik}}]{Chacko:2005pe}%
  \BibitemOpen
\bibfield  {number} {  }\bibfield  {author} {\bibinfo {author} {\bibfnamefont
  {Z.}~\bibnamefont {Chacko}}, \bibinfo {author} {\bibfnamefont {H.-S.}\
  \bibnamefont {Goh}},\ and\ \bibinfo {author} {\bibfnamefont {R.}~\bibnamefont
  {Harnik}},\ }\href {https://doi.org/10.1103/PhysRevLett.96.231802} {\bibfield
   {journal} {\bibinfo  {journal} {Phys. Rev. Lett.}\ }\textbf {\bibinfo
  {volume} {96}},\ \bibinfo {pages} {231802} (\bibinfo {year} {2006})},\
  \Eprint {https://arxiv.org/abs/hep-ph/0506256} {arXiv:hep-ph/0506256}
  \BibitemShut {NoStop}%
\bibitem [{\citenamefont {Chacko}\ \emph {et~al.}(2017)\citenamefont {Chacko},
  \citenamefont {Craig}, \citenamefont {Fox},\ and\ \citenamefont
  {Harnik}}]{Chacko:2016hvu}%
  \BibitemOpen
  \bibfield  {author} {\bibinfo {author} {\bibfnamefont {Z.}~\bibnamefont
  {Chacko}}, \bibinfo {author} {\bibfnamefont {N.}~\bibnamefont {Craig}},
  \bibinfo {author} {\bibfnamefont {P.~J.}\ \bibnamefont {Fox}},\ and\ \bibinfo
  {author} {\bibfnamefont {R.}~\bibnamefont {Harnik}},\ }\href
  {https://doi.org/10.1007/JHEP07(2017)023} {\bibfield  {journal} {\bibinfo
  {journal} {JHEP}\ }\textbf {\bibinfo {volume} {07}},\ \bibinfo {pages}
  {023}},\ \Eprint {https://arxiv.org/abs/1611.07975} {arXiv:1611.07975
  [hep-ph]} \BibitemShut {NoStop}%
\bibitem [{\citenamefont {Craig}\ \emph {et~al.}(2017)\citenamefont {Craig},
  \citenamefont {Koren},\ and\ \citenamefont {Trott}}]{Craig:2016lyx}%
  \BibitemOpen
  \bibfield  {author} {\bibinfo {author} {\bibfnamefont {N.}~\bibnamefont
  {Craig}}, \bibinfo {author} {\bibfnamefont {S.}~\bibnamefont {Koren}},\ and\
  \bibinfo {author} {\bibfnamefont {T.}~\bibnamefont {Trott}},\ }\href
  {https://doi.org/10.1007/JHEP05(2017)038} {\bibfield  {journal} {\bibinfo
  {journal} {JHEP}\ }\textbf {\bibinfo {volume} {05}},\ \bibinfo {pages}
  {038}},\ \Eprint {https://arxiv.org/abs/1611.07977} {arXiv:1611.07977
  [hep-ph]} \BibitemShut {NoStop}%
\bibitem [{\citenamefont {Barbieri}\ \emph {et~al.}(2016)\citenamefont
  {Barbieri}, \citenamefont {Hall},\ and\ \citenamefont
  {Harigaya}}]{Barbieri:2016zxn}%
  \BibitemOpen
  \bibfield  {author} {\bibinfo {author} {\bibfnamefont {R.}~\bibnamefont
  {Barbieri}}, \bibinfo {author} {\bibfnamefont {L.~J.}\ \bibnamefont {Hall}},\
  and\ \bibinfo {author} {\bibfnamefont {K.}~\bibnamefont {Harigaya}},\ }\href
  {https://doi.org/10.1007/JHEP11(2016)172} {\bibfield  {journal} {\bibinfo
  {journal} {JHEP}\ }\textbf {\bibinfo {volume} {11}},\ \bibinfo {pages}
  {172}},\ \Eprint {https://arxiv.org/abs/1609.05589} {arXiv:1609.05589
  [hep-ph]} \BibitemShut {NoStop}%
\bibitem [{\citenamefont {Farina}(2015)}]{Farina:2015uea}%
  \BibitemOpen
  \bibfield  {author} {\bibinfo {author} {\bibfnamefont {M.}~\bibnamefont
  {Farina}},\ }\href {https://doi.org/10.1088/1475-7516/2015/11/017} {\bibfield
   {journal} {\bibinfo  {journal} {JCAP}\ }\textbf {\bibinfo {volume} {11}},\
  \bibinfo {pages} {017}},\ \Eprint {https://arxiv.org/abs/1506.03520}
  {arXiv:1506.03520 [hep-ph]} \BibitemShut {NoStop}%
\bibitem [{\citenamefont {Alonso-{\'A}lvarez}\ \emph
  {et~al.}(2024)\citenamefont {Alonso-{\'A}lvarez}, \citenamefont {Curtin},
  \citenamefont {Rasovic},\ and\ \citenamefont
  {Yuan}}]{Alonso-Alvarez:2023bat}%
  \BibitemOpen
  \bibfield  {author} {\bibinfo {author} {\bibfnamefont {G.}~\bibnamefont
  {Alonso-{\'A}lvarez}}, \bibinfo {author} {\bibfnamefont {D.}~\bibnamefont
  {Curtin}}, \bibinfo {author} {\bibfnamefont {A.}~\bibnamefont {Rasovic}},\
  and\ \bibinfo {author} {\bibfnamefont {Z.}~\bibnamefont {Yuan}},\ }\href
  {https://doi.org/10.1007/JHEP05(2024)069} {\bibfield  {journal} {\bibinfo
  {journal} {JHEP}\ }\textbf {\bibinfo {volume} {05}},\ \bibinfo {pages}
  {069}},\ \Eprint {https://arxiv.org/abs/2311.06341} {arXiv:2311.06341
  [hep-ph]} \BibitemShut {NoStop}%
\bibitem [{\citenamefont {Arkani-Hamed}\ \emph {et~al.}(2016)\citenamefont
  {Arkani-Hamed}, \citenamefont {Cohen}, \citenamefont {D'Agnolo},
  \citenamefont {Hook}, \citenamefont {Kim},\ and\ \citenamefont
  {Pinner}}]{Arkani-Hamed:2016rle}%
  \BibitemOpen
  \bibfield  {author} {\bibinfo {author} {\bibfnamefont {N.}~\bibnamefont
  {Arkani-Hamed}}, \bibinfo {author} {\bibfnamefont {T.}~\bibnamefont {Cohen}},
  \bibinfo {author} {\bibfnamefont {R.~T.}\ \bibnamefont {D'Agnolo}}, \bibinfo
  {author} {\bibfnamefont {A.}~\bibnamefont {Hook}}, \bibinfo {author}
  {\bibfnamefont {H.~D.}\ \bibnamefont {Kim}},\ and\ \bibinfo {author}
  {\bibfnamefont {D.}~\bibnamefont {Pinner}},\ }\href
  {https://doi.org/10.1103/PhysRevLett.117.251801} {\bibfield  {journal}
  {\bibinfo  {journal} {Phys. Rev. Lett.}\ }\textbf {\bibinfo {volume} {117}},\
  \bibinfo {pages} {251801} (\bibinfo {year} {2016})},\ \Eprint
  {https://arxiv.org/abs/1607.06821} {arXiv:1607.06821 [hep-ph]} \BibitemShut
  {NoStop}%
\bibitem [{\citenamefont {Blinnikov}\ and\ \citenamefont
  {Khlopov}(1982)}]{Blinnikov:1982eh}%
  \BibitemOpen
  \bibfield  {author} {\bibinfo {author} {\bibfnamefont {S.~I.}\ \bibnamefont
  {Blinnikov}}\ and\ \bibinfo {author} {\bibfnamefont {M.~Y.}\ \bibnamefont
  {Khlopov}},\ }\href@noop {} {\bibfield  {journal} {\bibinfo  {journal} {Sov.
  J. Nucl. Phys.}\ }\textbf {\bibinfo {volume} {36}},\ \bibinfo {pages} {472}
  (\bibinfo {year} {1982})}\BibitemShut {NoStop}%
\bibitem [{\citenamefont {Bullock}\ and\ \citenamefont
  {Boylan-Kolchin}(2017)}]{Bullock:2017xww}%
  \BibitemOpen
  \bibfield  {author} {\bibinfo {author} {\bibfnamefont {J.~S.}\ \bibnamefont
  {Bullock}}\ and\ \bibinfo {author} {\bibfnamefont {M.}~\bibnamefont
  {Boylan-Kolchin}},\ }\href
  {https://doi.org/10.1146/annurev-astro-091916-055313} {\bibfield  {journal}
  {\bibinfo  {journal} {Ann. Rev. Astron. Astrophys.}\ }\textbf {\bibinfo
  {volume} {55}},\ \bibinfo {pages} {343} (\bibinfo {year} {2017})},\ \Eprint
  {https://arxiv.org/abs/1707.04256} {arXiv:1707.04256 [astro-ph.CO]}
  \BibitemShut {NoStop}%
\bibitem [{\citenamefont {Governato}\ \emph {et~al.}(2010)\citenamefont
  {Governato} \emph {et~al.}}]{Governato:2009bg}%
  \BibitemOpen
  \bibfield  {author} {\bibinfo {author} {\bibfnamefont {F.}~\bibnamefont
  {Governato}} \emph {et~al.},\ }\href {https://doi.org/10.1038/nature08640}
  {\bibfield  {journal} {\bibinfo  {journal} {Nature}\ }\textbf {\bibinfo
  {volume} {463}},\ \bibinfo {pages} {203} (\bibinfo {year} {2010})},\ \Eprint
  {https://arxiv.org/abs/0911.2237} {arXiv:0911.2237 [astro-ph.CO]}
  \BibitemShut {NoStop}%
\bibitem [{\citenamefont {Garrison-Kimmel}\ \emph {et~al.}(2019)\citenamefont
  {Garrison-Kimmel}, \citenamefont {Hopkins}, \citenamefont {Wetzel},
  \citenamefont {Bullock}, \citenamefont {Boylan-Kolchin}, \citenamefont
  {Kere{\v{s}}}, \citenamefont {Faucher-Gigu{\`{e}}re}, \citenamefont
  {El-Badry}, \citenamefont {Lamberts}, \citenamefont {Quataert},\ and\
  \citenamefont {Sanderson}}]{Garrison_Kimmel_2019}%
  \BibitemOpen
  \bibfield  {author} {\bibinfo {author} {\bibfnamefont {S.}~\bibnamefont
  {Garrison-Kimmel}}, \bibinfo {author} {\bibfnamefont {P.~F.}\ \bibnamefont
  {Hopkins}}, \bibinfo {author} {\bibfnamefont {A.}~\bibnamefont {Wetzel}},
  \bibinfo {author} {\bibfnamefont {J.~S.}\ \bibnamefont {Bullock}}, \bibinfo
  {author} {\bibfnamefont {M.}~\bibnamefont {Boylan-Kolchin}}, \bibinfo
  {author} {\bibfnamefont {D.}~\bibnamefont {Kere{\v{s}}}}, \bibinfo {author}
  {\bibfnamefont {C.-A.}\ \bibnamefont {Faucher-Gigu{\`{e}}re}}, \bibinfo
  {author} {\bibfnamefont {K.}~\bibnamefont {El-Badry}}, \bibinfo {author}
  {\bibfnamefont {A.}~\bibnamefont {Lamberts}}, \bibinfo {author}
  {\bibfnamefont {E.}~\bibnamefont {Quataert}},\ and\ \bibinfo {author}
  {\bibfnamefont {R.}~\bibnamefont {Sanderson}},\ }\href
  {https://doi.org/10.1093/mnras/stz1317} {\bibfield  {journal} {\bibinfo
  {journal} {Monthly Notices of the Royal Astronomical Society}\ }\textbf
  {\bibinfo {volume} {487}},\ \bibinfo {pages} {1380} (\bibinfo {year}
  {2019})}\BibitemShut {NoStop}%
\bibitem [{\citenamefont {Relatores}\ \emph {et~al.}(2019)\citenamefont
  {Relatores}, \citenamefont {Newman}, \citenamefont {Simon}, \citenamefont
  {Ellis}, \citenamefont {Truong}, \citenamefont {Blitz}, \citenamefont
  {Bolatto}, \citenamefont {Martin}, \citenamefont {Matuszewski}, \citenamefont
  {Morrissey},\ and\ \citenamefont {Neill}}]{Relatores_2019}%
  \BibitemOpen
  \bibfield  {author} {\bibinfo {author} {\bibfnamefont {N.~C.}\ \bibnamefont
  {Relatores}}, \bibinfo {author} {\bibfnamefont {A.~B.}\ \bibnamefont
  {Newman}}, \bibinfo {author} {\bibfnamefont {J.~D.}\ \bibnamefont {Simon}},
  \bibinfo {author} {\bibfnamefont {R.~S.}\ \bibnamefont {Ellis}}, \bibinfo
  {author} {\bibfnamefont {P.}~\bibnamefont {Truong}}, \bibinfo {author}
  {\bibfnamefont {L.}~\bibnamefont {Blitz}}, \bibinfo {author} {\bibfnamefont
  {A.}~\bibnamefont {Bolatto}}, \bibinfo {author} {\bibfnamefont
  {C.}~\bibnamefont {Martin}}, \bibinfo {author} {\bibfnamefont
  {M.}~\bibnamefont {Matuszewski}}, \bibinfo {author} {\bibfnamefont
  {P.}~\bibnamefont {Morrissey}},\ and\ \bibinfo {author} {\bibfnamefont
  {J.~D.}\ \bibnamefont {Neill}},\ }\href
  {https://doi.org/10.3847/1538-4357/ab5305} {\bibfield  {journal} {\bibinfo
  {journal} {The Astrophysical Journal}\ }\textbf {\bibinfo {volume} {887}},\
  \bibinfo {pages} {94} (\bibinfo {year} {2019})}\BibitemShut {NoStop}%
\bibitem [{\citenamefont {Chacko}\ \emph {et~al.}(2018)\citenamefont {Chacko},
  \citenamefont {Curtin}, \citenamefont {Geller},\ and\ \citenamefont
  {Tsai}}]{Chacko:2018vss}%
  \BibitemOpen
  \bibfield  {author} {\bibinfo {author} {\bibfnamefont {Z.}~\bibnamefont
  {Chacko}}, \bibinfo {author} {\bibfnamefont {D.}~\bibnamefont {Curtin}},
  \bibinfo {author} {\bibfnamefont {M.}~\bibnamefont {Geller}},\ and\ \bibinfo
  {author} {\bibfnamefont {Y.}~\bibnamefont {Tsai}},\ }\href
  {https://doi.org/10.1007/JHEP09(2018)163} {\bibfield  {journal} {\bibinfo
  {journal} {JHEP}\ }\textbf {\bibinfo {volume} {09}},\ \bibinfo {pages}
  {163}},\ \Eprint {https://arxiv.org/abs/1803.03263} {arXiv:1803.03263
  [hep-ph]} \BibitemShut {NoStop}%
\bibitem [{\citenamefont {Bansal}\ \emph {et~al.}(2022)\citenamefont {Bansal},
  \citenamefont {Kim}, \citenamefont {Kolda}, \citenamefont {Low},\ and\
  \citenamefont {Tsai}}]{Bansal:2021dfh}%
  \BibitemOpen
  \bibfield  {author} {\bibinfo {author} {\bibfnamefont {S.}~\bibnamefont
  {Bansal}}, \bibinfo {author} {\bibfnamefont {J.~H.}\ \bibnamefont {Kim}},
  \bibinfo {author} {\bibfnamefont {C.}~\bibnamefont {Kolda}}, \bibinfo
  {author} {\bibfnamefont {M.}~\bibnamefont {Low}},\ and\ \bibinfo {author}
  {\bibfnamefont {Y.}~\bibnamefont {Tsai}},\ }\href
  {https://doi.org/10.1007/JHEP05(2022)050} {\bibfield  {journal} {\bibinfo
  {journal} {JHEP}\ }\textbf {\bibinfo {volume} {05}},\ \bibinfo {pages}
  {050}},\ \Eprint {https://arxiv.org/abs/2110.04317} {arXiv:2110.04317
  [hep-ph]} \BibitemShut {NoStop}%
\bibitem [{\citenamefont {Bansal}\ \emph {et~al.}(2023)\citenamefont {Bansal},
  \citenamefont {Barron}, \citenamefont {Curtin},\ and\ \citenamefont
  {Tsai}}]{Bansal:2022qbi}%
  \BibitemOpen
  \bibfield  {author} {\bibinfo {author} {\bibfnamefont {S.}~\bibnamefont
  {Bansal}}, \bibinfo {author} {\bibfnamefont {J.}~\bibnamefont {Barron}},
  \bibinfo {author} {\bibfnamefont {D.}~\bibnamefont {Curtin}},\ and\ \bibinfo
  {author} {\bibfnamefont {Y.}~\bibnamefont {Tsai}},\ }\href
  {https://doi.org/10.1007/JHEP10(2023)095} {\bibfield  {journal} {\bibinfo
  {journal} {JHEP}\ }\textbf {\bibinfo {volume} {10}},\ \bibinfo {pages}
  {095}},\ \Eprint {https://arxiv.org/abs/2212.02487} {arXiv:2212.02487
  [hep-ph]} \BibitemShut {NoStop}%
\bibitem [{\citenamefont {Barron}\ \emph {et~al.}(2025)\citenamefont {Barron},
  \citenamefont {Curtin}, \citenamefont {Liu}, \citenamefont {Munoz},\ and\
  \citenamefont {Roy}}]{Barron:2025dys}%
  \BibitemOpen
  \bibfield  {author} {\bibinfo {author} {\bibfnamefont {J.}~\bibnamefont
  {Barron}}, \bibinfo {author} {\bibfnamefont {D.}~\bibnamefont {Curtin}},
  \bibinfo {author} {\bibfnamefont {H.}~\bibnamefont {Liu}}, \bibinfo {author}
  {\bibfnamefont {J.}~\bibnamefont {Munoz}},\ and\ \bibinfo {author}
  {\bibfnamefont {S.}~\bibnamefont {Roy}},\ }\href@noop {} {\bibinfo {title}
  {{Constraining Dark Acoustic Oscillations with the High-Redshift UV
  Luminosity Function}}} (\bibinfo {year} {2025}),\ \Eprint
  {https://arxiv.org/abs/2512.01998} {arXiv:2512.01998 [astro-ph.CO]}
  \BibitemShut {NoStop}%
\bibitem [{\citenamefont {Barron}\ \emph {et~al.}(2026)\citenamefont {Barron},
  \citenamefont {Essig}, \citenamefont {McDuffie}, \citenamefont
  {P{\'e}rez-R{\'\i}os},\ and\ \citenamefont {Suczewski}}]{Barron:2026nks}%
  \BibitemOpen
  \bibfield  {author} {\bibinfo {author} {\bibfnamefont {J.}~\bibnamefont
  {Barron}}, \bibinfo {author} {\bibfnamefont {R.}~\bibnamefont {Essig}},
  \bibinfo {author} {\bibfnamefont {M.~H.}\ \bibnamefont {McDuffie}}, \bibinfo
  {author} {\bibfnamefont {J.}~\bibnamefont {P{\'e}rez-R{\'\i}os}},\ and\
  \bibinfo {author} {\bibfnamefont {G.}~\bibnamefont {Suczewski}},\ }\href@noop
  {} {\bibinfo {title} {{Pushing the Limits of Atomic Dark Matter:
  First-Principles Recombination Rates and Cosmological Constraints}}}
  (\bibinfo {year} {2026}),\ \Eprint {https://arxiv.org/abs/2602.10197}
  {arXiv:2602.10197 [hep-ph]} \BibitemShut {NoStop}%
\bibitem [{\citenamefont {Curtin}\ and\ \citenamefont
  {Setford}(2020{\natexlab{a}})}]{Curtin:2019lhm}%
  \BibitemOpen
  \bibfield  {author} {\bibinfo {author} {\bibfnamefont {D.}~\bibnamefont
  {Curtin}}\ and\ \bibinfo {author} {\bibfnamefont {J.}~\bibnamefont
  {Setford}},\ }\href {https://doi.org/10.1016/j.physletb.2020.135391}
  {\bibfield  {journal} {\bibinfo  {journal} {Phys. Lett. B}\ }\textbf
  {\bibinfo {volume} {804}},\ \bibinfo {pages} {135391} (\bibinfo {year}
  {2020}{\natexlab{a}})},\ \Eprint {https://arxiv.org/abs/1909.04071}
  {arXiv:1909.04071 [hep-ph]} \BibitemShut {NoStop}%
\bibitem [{\citenamefont {Curtin}\ and\ \citenamefont
  {Setford}(2020{\natexlab{b}})}]{Curtin:2019ngc}%
  \BibitemOpen
  \bibfield  {author} {\bibinfo {author} {\bibfnamefont {D.}~\bibnamefont
  {Curtin}}\ and\ \bibinfo {author} {\bibfnamefont {J.}~\bibnamefont
  {Setford}},\ }\href {https://doi.org/10.1007/JHEP03(2020)041} {\bibfield
  {journal} {\bibinfo  {journal} {JHEP}\ }\textbf {\bibinfo {volume} {03}},\
  \bibinfo {pages} {041}},\ \Eprint {https://arxiv.org/abs/1909.04072}
  {arXiv:1909.04072 [hep-ph]} \BibitemShut {NoStop}%
\bibitem [{\citenamefont {Curtin}\ and\ \citenamefont
  {Setford}(2021)}]{Curtin:2020tkm}%
  \BibitemOpen
  \bibfield  {author} {\bibinfo {author} {\bibfnamefont {D.}~\bibnamefont
  {Curtin}}\ and\ \bibinfo {author} {\bibfnamefont {J.}~\bibnamefont
  {Setford}},\ }\href {https://doi.org/10.1007/JHEP03(2021)166} {\bibfield
  {journal} {\bibinfo  {journal} {JHEP}\ }\textbf {\bibinfo {volume} {03}},\
  \bibinfo {pages} {166}},\ \Eprint {https://arxiv.org/abs/2010.00601}
  {arXiv:2010.00601 [hep-ph]} \BibitemShut {NoStop}%
\bibitem [{\citenamefont {Hippert}\ \emph {et~al.}(2022)\citenamefont
  {Hippert}, \citenamefont {Setford}, \citenamefont {Tan}, \citenamefont
  {Curtin}, \citenamefont {Noronha-Hostler},\ and\ \citenamefont
  {Yunes}}]{Hippert:2021fch}%
  \BibitemOpen
  \bibfield  {author} {\bibinfo {author} {\bibfnamefont {M.}~\bibnamefont
  {Hippert}}, \bibinfo {author} {\bibfnamefont {J.}~\bibnamefont {Setford}},
  \bibinfo {author} {\bibfnamefont {H.}~\bibnamefont {Tan}}, \bibinfo {author}
  {\bibfnamefont {D.}~\bibnamefont {Curtin}}, \bibinfo {author} {\bibfnamefont
  {J.}~\bibnamefont {Noronha-Hostler}},\ and\ \bibinfo {author} {\bibfnamefont
  {N.}~\bibnamefont {Yunes}},\ }\href
  {https://doi.org/10.1103/PhysRevD.106.035025} {\bibfield  {journal} {\bibinfo
   {journal} {Phys. Rev. D}\ }\textbf {\bibinfo {volume} {106}},\ \bibinfo
  {pages} {035025} (\bibinfo {year} {2022})},\ \Eprint
  {https://arxiv.org/abs/2103.01965} {arXiv:2103.01965 [astro-ph.HE]}
  \BibitemShut {NoStop}%
\bibitem [{\citenamefont {Armstrong}\ \emph {et~al.}(2024)\citenamefont
  {Armstrong}, \citenamefont {Gurbuz}, \citenamefont {Curtin},\ and\
  \citenamefont {Matzner}}]{Armstrong:2023cis}%
  \BibitemOpen
  \bibfield  {author} {\bibinfo {author} {\bibfnamefont {I.}~\bibnamefont
  {Armstrong}}, \bibinfo {author} {\bibfnamefont {B.}~\bibnamefont {Gurbuz}},
  \bibinfo {author} {\bibfnamefont {D.}~\bibnamefont {Curtin}},\ and\ \bibinfo
  {author} {\bibfnamefont {C.~D.}\ \bibnamefont {Matzner}},\ }\href
  {https://doi.org/10.3847/1538-4357/ad283c} {\bibfield  {journal} {\bibinfo
  {journal} {Astrophys. J.}\ }\textbf {\bibinfo {volume} {965}},\ \bibinfo
  {pages} {42} (\bibinfo {year} {2024})},\ \Eprint
  {https://arxiv.org/abs/2311.18086} {arXiv:2311.18086 [astro-ph.HE]}
  \BibitemShut {NoStop}%
\bibitem [{\citenamefont {Zu}\ \emph {et~al.}(2023)\citenamefont {Zu},
  \citenamefont {Zhang}, \citenamefont {Chen}, \citenamefont {Wang},
  \citenamefont {Tsai}, \citenamefont {Tsai}, \citenamefont {Luo},\ and\
  \citenamefont {Fan}}]{Zu:2023rmc}%
  \BibitemOpen
  \bibfield  {author} {\bibinfo {author} {\bibfnamefont {L.}~\bibnamefont
  {Zu}}, \bibinfo {author} {\bibfnamefont {C.}~\bibnamefont {Zhang}}, \bibinfo
  {author} {\bibfnamefont {H.-Z.}\ \bibnamefont {Chen}}, \bibinfo {author}
  {\bibfnamefont {W.}~\bibnamefont {Wang}}, \bibinfo {author} {\bibfnamefont
  {Y.-L.~S.}\ \bibnamefont {Tsai}}, \bibinfo {author} {\bibfnamefont
  {Y.}~\bibnamefont {Tsai}}, \bibinfo {author} {\bibfnamefont {W.}~\bibnamefont
  {Luo}},\ and\ \bibinfo {author} {\bibfnamefont {Y.-Z.}\ \bibnamefont {Fan}},\
  }\href {https://doi.org/10.1088/1475-7516/2023/08/023} {\bibfield  {journal}
  {\bibinfo  {journal} {JCAP}\ }\textbf {\bibinfo {volume} {08}},\ \bibinfo
  {pages} {023}},\ \Eprint {https://arxiv.org/abs/2304.06308} {arXiv:2304.06308
  [astro-ph.CO]} \BibitemShut {NoStop}%
\bibitem [{\citenamefont {Cabral}\ \emph {et~al.}(2026)\citenamefont {Cabral},
  \citenamefont {Williamson}, \citenamefont {Curtin},\ and\ \citenamefont
  {Matzner}}]{Cabral:2026tjb}%
  \BibitemOpen
  \bibfield  {author} {\bibinfo {author} {\bibfnamefont {F.}~\bibnamefont
  {Cabral}}, \bibinfo {author} {\bibfnamefont {S.}~\bibnamefont {Williamson}},
  \bibinfo {author} {\bibfnamefont {D.}~\bibnamefont {Curtin}},\ and\ \bibinfo
  {author} {\bibfnamefont {C.~D.}\ \bibnamefont {Matzner}},\ }\href@noop {}
  {\bibinfo {title} {{Generalized Predictions for the Electromagnetic
  Signatures of Mirror Stars}}} (\bibinfo {year} {2026}),\ \Eprint
  {https://arxiv.org/abs/2604.00106} {arXiv:2604.00106 [astro-ph.HE]}
  \BibitemShut {NoStop}%
\bibitem [{\citenamefont {Roy}\ \emph {et~al.}(2023)\citenamefont {Roy},
  \citenamefont {Shen}, \citenamefont {Lisanti}, \citenamefont {Curtin},
  \citenamefont {Murray},\ and\ \citenamefont {Hopkins}}]{Roy:2023zar}%
  \BibitemOpen
  \bibfield  {author} {\bibinfo {author} {\bibfnamefont {S.}~\bibnamefont
  {Roy}}, \bibinfo {author} {\bibfnamefont {X.}~\bibnamefont {Shen}}, \bibinfo
  {author} {\bibfnamefont {M.}~\bibnamefont {Lisanti}}, \bibinfo {author}
  {\bibfnamefont {D.}~\bibnamefont {Curtin}}, \bibinfo {author} {\bibfnamefont
  {N.}~\bibnamefont {Murray}},\ and\ \bibinfo {author} {\bibfnamefont {P.~F.}\
  \bibnamefont {Hopkins}},\ }\href {https://doi.org/10.3847/2041-8213/ace2c8}
  {\bibfield  {journal} {\bibinfo  {journal} {Astrophys. J. Lett.}\ }\textbf
  {\bibinfo {volume} {954}},\ \bibinfo {pages} {L40} (\bibinfo {year}
  {2023})},\ \Eprint {https://arxiv.org/abs/2304.09878} {arXiv:2304.09878
  [astro-ph.GA]} \BibitemShut {NoStop}%
\bibitem [{\citenamefont {Gemmell}\ \emph {et~al.}(2024)\citenamefont
  {Gemmell}, \citenamefont {Roy}, \citenamefont {Shen}, \citenamefont {Curtin},
  \citenamefont {Lisanti}, \citenamefont {Murray},\ and\ \citenamefont
  {Hopkins}}]{Gemmell:2023trd}%
  \BibitemOpen
  \bibfield  {author} {\bibinfo {author} {\bibfnamefont {C.}~\bibnamefont
  {Gemmell}}, \bibinfo {author} {\bibfnamefont {S.}~\bibnamefont {Roy}},
  \bibinfo {author} {\bibfnamefont {X.}~\bibnamefont {Shen}}, \bibinfo {author}
  {\bibfnamefont {D.}~\bibnamefont {Curtin}}, \bibinfo {author} {\bibfnamefont
  {M.}~\bibnamefont {Lisanti}}, \bibinfo {author} {\bibfnamefont
  {N.}~\bibnamefont {Murray}},\ and\ \bibinfo {author} {\bibfnamefont {P.~F.}\
  \bibnamefont {Hopkins}},\ }\href {https://doi.org/10.3847/1538-4357/ad3823}
  {\bibfield  {journal} {\bibinfo  {journal} {Astrophys. J.}\ }\textbf
  {\bibinfo {volume} {967}},\ \bibinfo {pages} {21} (\bibinfo {year} {2024})},\
  \Eprint {https://arxiv.org/abs/2311.02148} {arXiv:2311.02148 [astro-ph.GA]}
  \BibitemShut {NoStop}%
\bibitem [{\citenamefont {Roy}\ \emph {et~al.}(2025)\citenamefont {Roy},
  \citenamefont {Shen}, \citenamefont {Barron}, \citenamefont {Lisanti},
  \citenamefont {Curtin}, \citenamefont {Murray},\ and\ \citenamefont
  {Hopkins}}]{Roy:2024bcu}%
  \BibitemOpen
  \bibfield  {author} {\bibinfo {author} {\bibfnamefont {S.}~\bibnamefont
  {Roy}}, \bibinfo {author} {\bibfnamefont {X.}~\bibnamefont {Shen}}, \bibinfo
  {author} {\bibfnamefont {J.}~\bibnamefont {Barron}}, \bibinfo {author}
  {\bibfnamefont {M.}~\bibnamefont {Lisanti}}, \bibinfo {author} {\bibfnamefont
  {D.}~\bibnamefont {Curtin}}, \bibinfo {author} {\bibfnamefont
  {N.}~\bibnamefont {Murray}},\ and\ \bibinfo {author} {\bibfnamefont {P.~F.}\
  \bibnamefont {Hopkins}},\ }\href {https://doi.org/10.3847/1538-4357/adb02b}
  {\bibfield  {journal} {\bibinfo  {journal} {Astrophys. J.}\ }\textbf
  {\bibinfo {volume} {982}},\ \bibinfo {pages} {175} (\bibinfo {year}
  {2025})},\ \Eprint {https://arxiv.org/abs/2408.15317} {arXiv:2408.15317
  [astro-ph.GA]} \BibitemShut {NoStop}%
\bibitem [{\citenamefont {Vogel}\ and\ \citenamefont
  {Redondo}(2014)}]{Vogel:2013raa}%
  \BibitemOpen
  \bibfield  {author} {\bibinfo {author} {\bibfnamefont {H.}~\bibnamefont
  {Vogel}}\ and\ \bibinfo {author} {\bibfnamefont {J.}~\bibnamefont
  {Redondo}},\ }\href {https://doi.org/10.1088/1475-7516/2014/02/029}
  {\bibfield  {journal} {\bibinfo  {journal} {JCAP}\ }\textbf {\bibinfo
  {volume} {02}},\ \bibinfo {pages} {029}},\ \Eprint
  {https://arxiv.org/abs/1311.2600} {arXiv:1311.2600 [hep-ph]} \BibitemShut
  {NoStop}%
\bibitem [{\citenamefont {Shandera}\ \emph {et~al.}(2018)\citenamefont
  {Shandera}, \citenamefont {Jeong},\ and\ \citenamefont
  {Gebhardt}}]{Shandera:2018xkn}%
  \BibitemOpen
  \bibfield  {author} {\bibinfo {author} {\bibfnamefont {S.}~\bibnamefont
  {Shandera}}, \bibinfo {author} {\bibfnamefont {D.}~\bibnamefont {Jeong}},\
  and\ \bibinfo {author} {\bibfnamefont {H.~S.~G.}\ \bibnamefont {Gebhardt}},\
  }\href {https://doi.org/10.1103/PhysRevLett.120.241102} {\bibfield  {journal}
  {\bibinfo  {journal} {Phys. Rev. Lett.}\ }\textbf {\bibinfo {volume} {120}},\
  \bibinfo {pages} {241102} (\bibinfo {year} {2018})},\ \Eprint
  {https://arxiv.org/abs/1802.08206} {arXiv:1802.08206 [astro-ph.CO]}
  \BibitemShut {NoStop}%
\bibitem [{\citenamefont {Ryan}\ \emph
  {et~al.}(2022{\natexlab{a}})\citenamefont {Ryan}, \citenamefont {Gurian},
  \citenamefont {Shandera},\ and\ \citenamefont {Jeong}}]{Ryan:2021dis}%
  \BibitemOpen
  \bibfield  {author} {\bibinfo {author} {\bibfnamefont {M.}~\bibnamefont
  {Ryan}}, \bibinfo {author} {\bibfnamefont {J.}~\bibnamefont {Gurian}},
  \bibinfo {author} {\bibfnamefont {S.}~\bibnamefont {Shandera}},\ and\
  \bibinfo {author} {\bibfnamefont {D.}~\bibnamefont {Jeong}},\ }\href
  {https://doi.org/10.3847/1538-4357/ac75ef} {\bibfield  {journal} {\bibinfo
  {journal} {Astrophys. J.}\ }\textbf {\bibinfo {volume} {934}},\ \bibinfo
  {pages} {120} (\bibinfo {year} {2022}{\natexlab{a}})},\ \Eprint
  {https://arxiv.org/abs/2106.13245} {arXiv:2106.13245 [astro-ph.CO]}
  \BibitemShut {NoStop}%
\bibitem [{\citenamefont {Gurian}\ \emph
  {et~al.}(2022{\natexlab{a}})\citenamefont {Gurian}, \citenamefont {Jeong},
  \citenamefont {Ryan},\ and\ \citenamefont {Shandera}}]{Gurian:2021qhk}%
  \BibitemOpen
  \bibfield  {author} {\bibinfo {author} {\bibfnamefont {J.}~\bibnamefont
  {Gurian}}, \bibinfo {author} {\bibfnamefont {D.}~\bibnamefont {Jeong}},
  \bibinfo {author} {\bibfnamefont {M.}~\bibnamefont {Ryan}},\ and\ \bibinfo
  {author} {\bibfnamefont {S.}~\bibnamefont {Shandera}},\ }\href
  {https://doi.org/10.3847/1538-4357/ac75e4} {\bibfield  {journal} {\bibinfo
  {journal} {Astrophys. J.}\ }\textbf {\bibinfo {volume} {934}},\ \bibinfo
  {pages} {121} (\bibinfo {year} {2022}{\natexlab{a}})},\ \Eprint
  {https://arxiv.org/abs/2110.11964} {arXiv:2110.11964 [astro-ph.CO]}
  \BibitemShut {NoStop}%
\bibitem [{\citenamefont {Ryan}\ \emph
  {et~al.}(2022{\natexlab{b}})\citenamefont {Ryan}, \citenamefont {Shandera},
  \citenamefont {Gurian},\ and\ \citenamefont {Jeong}}]{Ryan:2021tgw}%
  \BibitemOpen
  \bibfield  {author} {\bibinfo {author} {\bibfnamefont {M.}~\bibnamefont
  {Ryan}}, \bibinfo {author} {\bibfnamefont {S.}~\bibnamefont {Shandera}},
  \bibinfo {author} {\bibfnamefont {J.}~\bibnamefont {Gurian}},\ and\ \bibinfo
  {author} {\bibfnamefont {D.}~\bibnamefont {Jeong}},\ }\href
  {https://doi.org/10.3847/1538-4357/ac75e5} {\bibfield  {journal} {\bibinfo
  {journal} {Astrophys. J.}\ }\textbf {\bibinfo {volume} {934}},\ \bibinfo
  {pages} {122} (\bibinfo {year} {2022}{\natexlab{b}})},\ \Eprint
  {https://arxiv.org/abs/2110.11971} {arXiv:2110.11971 [astro-ph.CO]}
  \BibitemShut {NoStop}%
\bibitem [{\citenamefont {Gurian}\ \emph
  {et~al.}(2022{\natexlab{b}})\citenamefont {Gurian}, \citenamefont {Ryan},
  \citenamefont {Schon}, \citenamefont {Jeong},\ and\ \citenamefont
  {Shandera}}]{Gurian:2022nbx}%
  \BibitemOpen
  \bibfield  {author} {\bibinfo {author} {\bibfnamefont {J.}~\bibnamefont
  {Gurian}}, \bibinfo {author} {\bibfnamefont {M.}~\bibnamefont {Ryan}},
  \bibinfo {author} {\bibfnamefont {S.}~\bibnamefont {Schon}}, \bibinfo
  {author} {\bibfnamefont {D.}~\bibnamefont {Jeong}},\ and\ \bibinfo {author}
  {\bibfnamefont {S.}~\bibnamefont {Shandera}},\ }\href
  {https://doi.org/10.3847/2041-8213/ac997c} {\bibfield  {journal} {\bibinfo
  {journal} {Astrophys. J. Lett.}\ }\textbf {\bibinfo {volume} {939}},\
  \bibinfo {pages} {L12} (\bibinfo {year} {2022}{\natexlab{b}})},\ \bibinfo
  {note} {[Erratum: Astrophys.J.Lett. 949, L44 (2023), Erratum: Astrophys.J.
  949, L44 (2023)]},\ \Eprint {https://arxiv.org/abs/2209.00064}
  {arXiv:2209.00064 [astro-ph.CO]} \BibitemShut {NoStop}%
\bibitem [{\citenamefont {Singh}\ \emph {et~al.}(2021)\citenamefont {Singh},
  \citenamefont {Ryan}, \citenamefont {Magee}, \citenamefont {Akhter},
  \citenamefont {Shandera}, \citenamefont {Jeong},\ and\ \citenamefont
  {Hanna}}]{Singh:2020wiq}%
  \BibitemOpen
  \bibfield  {author} {\bibinfo {author} {\bibfnamefont {D.}~\bibnamefont
  {Singh}}, \bibinfo {author} {\bibfnamefont {M.}~\bibnamefont {Ryan}},
  \bibinfo {author} {\bibfnamefont {R.}~\bibnamefont {Magee}}, \bibinfo
  {author} {\bibfnamefont {T.}~\bibnamefont {Akhter}}, \bibinfo {author}
  {\bibfnamefont {S.}~\bibnamefont {Shandera}}, \bibinfo {author}
  {\bibfnamefont {D.}~\bibnamefont {Jeong}},\ and\ \bibinfo {author}
  {\bibfnamefont {C.}~\bibnamefont {Hanna}},\ }\href
  {https://doi.org/10.1103/PhysRevD.104.044015} {\bibfield  {journal} {\bibinfo
   {journal} {Phys. Rev. D}\ }\textbf {\bibinfo {volume} {104}},\ \bibinfo
  {pages} {044015} (\bibinfo {year} {2021})},\ \Eprint
  {https://arxiv.org/abs/2009.05209} {arXiv:2009.05209 [astro-ph.CO]}
  \BibitemShut {NoStop}%
\bibitem [{\citenamefont {Mandacar{\'u}~Guerra}\ \emph
  {et~al.}(2026)\citenamefont {Mandacar{\'u}~Guerra}, \citenamefont {O'Neil},
  \citenamefont {Lisanti}, \citenamefont {Roy}, \citenamefont {Sanderson},
  \citenamefont {Kundu}, \citenamefont {Arora}, \citenamefont {Necib},
  \citenamefont {Shipp},\ and\ \citenamefont {Shen}}]{MandacaruGuerra:2026zqk}%
  \BibitemOpen
  \bibfield  {author} {\bibinfo {author} {\bibfnamefont {L.~S.}\ \bibnamefont
  {Mandacar{\'u}~Guerra}}, \bibinfo {author} {\bibfnamefont {S.}~\bibnamefont
  {O'Neil}}, \bibinfo {author} {\bibfnamefont {M.}~\bibnamefont {Lisanti}},
  \bibinfo {author} {\bibfnamefont {S.}~\bibnamefont {Roy}}, \bibinfo {author}
  {\bibfnamefont {R.}~\bibnamefont {Sanderson}}, \bibinfo {author}
  {\bibfnamefont {A.}~\bibnamefont {Kundu}}, \bibinfo {author} {\bibfnamefont
  {A.}~\bibnamefont {Arora}}, \bibinfo {author} {\bibfnamefont
  {L.}~\bibnamefont {Necib}}, \bibinfo {author} {\bibfnamefont
  {N.}~\bibnamefont {Shipp}},\ and\ \bibinfo {author} {\bibfnamefont
  {X.}~\bibnamefont {Shen}},\ }\href@noop {} {\bibinfo {title} {{Probing Atomic
  Dark Matter with Stellar Streams in Milky Way-Mass Galaxies}}} (\bibinfo
  {year} {2026}),\ \Eprint {https://arxiv.org/abs/2603.20367} {arXiv:2603.20367
  [astro-ph.GA]} \BibitemShut {NoStop}%
\bibitem [{\citenamefont {Cline}(2022)}]{Cline:2021itd}%
  \BibitemOpen
  \bibfield  {author} {\bibinfo {author} {\bibfnamefont {J.~M.}\ \bibnamefont
  {Cline}},\ }\href {https://doi.org/10.21468/SciPostPhysLectNotes.52}
  {\bibfield  {journal} {\bibinfo  {journal} {SciPost Phys. Lect. Notes}\
  }\textbf {\bibinfo {volume} {52}},\ \bibinfo {pages} {1} (\bibinfo {year}
  {2022})},\ \Eprint {https://arxiv.org/abs/2108.10314} {arXiv:2108.10314
  [hep-ph]} \BibitemShut {NoStop}%
\bibitem [{\citenamefont {Holdom}(1986)}]{Holdom:1985ag}%
  \BibitemOpen
  \bibfield  {author} {\bibinfo {author} {\bibfnamefont {B.}~\bibnamefont
  {Holdom}},\ }\href {https://doi.org/10.1016/0370-2693(86)91377-8} {\bibfield
  {journal} {\bibinfo  {journal} {Phys. Lett. B}\ }\textbf {\bibinfo {volume}
  {166}},\ \bibinfo {pages} {196} (\bibinfo {year} {1986})}\BibitemShut
  {NoStop}%
\bibitem [{\citenamefont {Gherghetta}\ \emph {et~al.}(2019)\citenamefont
  {Gherghetta}, \citenamefont {Kersten}, \citenamefont {Olive},\ and\
  \citenamefont {Pospelov}}]{Gherghetta:2019coi}%
  \BibitemOpen
  \bibfield  {author} {\bibinfo {author} {\bibfnamefont {T.}~\bibnamefont
  {Gherghetta}}, \bibinfo {author} {\bibfnamefont {J.}~\bibnamefont {Kersten}},
  \bibinfo {author} {\bibfnamefont {K.}~\bibnamefont {Olive}},\ and\ \bibinfo
  {author} {\bibfnamefont {M.}~\bibnamefont {Pospelov}},\ }\href
  {https://doi.org/10.1103/PhysRevD.100.095001} {\bibfield  {journal} {\bibinfo
   {journal} {Phys. Rev. D}\ }\textbf {\bibinfo {volume} {100}},\ \bibinfo
  {pages} {095001} (\bibinfo {year} {2019})},\ \Eprint
  {https://arxiv.org/abs/1909.00696} {arXiv:1909.00696 [hep-ph]} \BibitemShut
  {NoStop}%
\bibitem [{\citenamefont {Foot}(2010)}]{Foot:2010hu}%
  \BibitemOpen
  \bibfield  {author} {\bibinfo {author} {\bibfnamefont {R.}~\bibnamefont
  {Foot}},\ }\href {https://doi.org/10.1103/PhysRevD.82.095001} {\bibfield
  {journal} {\bibinfo  {journal} {Phys. Rev. D}\ }\textbf {\bibinfo {volume}
  {82}},\ \bibinfo {pages} {095001} (\bibinfo {year} {2010})},\ \Eprint
  {https://arxiv.org/abs/1008.0685} {arXiv:1008.0685 [hep-ph]} \BibitemShut
  {NoStop}%
\bibitem [{\citenamefont {Cline}\ \emph {et~al.}(2012)\citenamefont {Cline},
  \citenamefont {Liu},\ and\ \citenamefont {Xue}}]{Cline:2012is}%
  \BibitemOpen
  \bibfield  {author} {\bibinfo {author} {\bibfnamefont {J.~M.}\ \bibnamefont
  {Cline}}, \bibinfo {author} {\bibfnamefont {Z.}~\bibnamefont {Liu}},\ and\
  \bibinfo {author} {\bibfnamefont {W.}~\bibnamefont {Xue}},\ }\href
  {https://doi.org/10.1103/PhysRevD.85.101302} {\bibfield  {journal} {\bibinfo
  {journal} {Phys. Rev. D}\ }\textbf {\bibinfo {volume} {85}},\ \bibinfo
  {pages} {101302} (\bibinfo {year} {2012})},\ \Eprint
  {https://arxiv.org/abs/1201.4858} {arXiv:1201.4858 [hep-ph]} \BibitemShut
  {NoStop}%
\bibitem [{\citenamefont {Chacko}\ \emph {et~al.}(2021)\citenamefont {Chacko},
  \citenamefont {Curtin}, \citenamefont {Geller},\ and\ \citenamefont
  {Tsai}}]{Chacko:2021vin}%
  \BibitemOpen
  \bibfield  {author} {\bibinfo {author} {\bibfnamefont {Z.}~\bibnamefont
  {Chacko}}, \bibinfo {author} {\bibfnamefont {D.}~\bibnamefont {Curtin}},
  \bibinfo {author} {\bibfnamefont {M.}~\bibnamefont {Geller}},\ and\ \bibinfo
  {author} {\bibfnamefont {Y.}~\bibnamefont {Tsai}},\ }\href
  {https://doi.org/10.1007/JHEP11(2021)198} {\bibfield  {journal} {\bibinfo
  {journal} {JHEP}\ }\textbf {\bibinfo {volume} {11}},\ \bibinfo {pages}
  {198}},\ \Eprint {https://arxiv.org/abs/2104.02074} {arXiv:2104.02074
  [hep-ph]} \BibitemShut {NoStop}%
\bibitem [{\citenamefont {Iles}\ \emph {et~al.}(2025)\citenamefont {Iles},
  \citenamefont {Heeba},\ and\ \citenamefont {Schutz}}]{Iles:2024zka}%
  \BibitemOpen
  \bibfield  {author} {\bibinfo {author} {\bibfnamefont {E.}~\bibnamefont
  {Iles}}, \bibinfo {author} {\bibfnamefont {S.}~\bibnamefont {Heeba}},\ and\
  \bibinfo {author} {\bibfnamefont {K.}~\bibnamefont {Schutz}},\ }\href
  {https://doi.org/10.1103/PhysRevLett.134.121002} {\bibfield  {journal}
  {\bibinfo  {journal} {Phys. Rev. Lett.}\ }\textbf {\bibinfo {volume} {134}},\
  \bibinfo {pages} {121002} (\bibinfo {year} {2025})},\ \Eprint
  {https://arxiv.org/abs/2407.21096} {arXiv:2407.21096 [hep-ph]} \BibitemShut
  {NoStop}%
\bibitem [{\citenamefont {Braat}\ \emph {et~al.}(2025)\citenamefont {Braat},
  \citenamefont {Phan}, \citenamefont {Postma},\ and\ \citenamefont
  {Westhoff}}]{Braat:2025jvg}%
  \BibitemOpen
  \bibfield  {author} {\bibinfo {author} {\bibfnamefont {P.}~\bibnamefont
  {Braat}}, \bibinfo {author} {\bibfnamefont {A.~V.}\ \bibnamefont {Phan}},
  \bibinfo {author} {\bibfnamefont {M.}~\bibnamefont {Postma}},\ and\ \bibinfo
  {author} {\bibfnamefont {S.}~\bibnamefont {Westhoff}},\ }\href
  {https://doi.org/10.1007/JHEP07(2025)143} {\bibfield  {journal} {\bibinfo
  {journal} {JHEP}\ }\textbf {\bibinfo {volume} {07}},\ \bibinfo {pages}
  {143}},\ \Eprint {https://arxiv.org/abs/2501.09642} {arXiv:2501.09642
  [hep-ph]} \BibitemShut {NoStop}%
\bibitem [{\citenamefont {Kaplan}\ \emph {et~al.}(2011)\citenamefont {Kaplan},
  \citenamefont {Krnjaic}, \citenamefont {Rehermann},\ and\ \citenamefont
  {Wells}}]{Kaplan:2011yj}%
  \BibitemOpen
  \bibfield  {author} {\bibinfo {author} {\bibfnamefont {D.~E.}\ \bibnamefont
  {Kaplan}}, \bibinfo {author} {\bibfnamefont {G.~Z.}\ \bibnamefont {Krnjaic}},
  \bibinfo {author} {\bibfnamefont {K.~R.}\ \bibnamefont {Rehermann}},\ and\
  \bibinfo {author} {\bibfnamefont {C.~M.}\ \bibnamefont {Wells}},\ }\href
  {https://doi.org/10.1088/1475-7516/2011/10/011} {\bibfield  {journal}
  {\bibinfo  {journal} {JCAP}\ }\textbf {\bibinfo {volume} {10}},\ \bibinfo
  {pages} {011}},\ \Eprint {https://arxiv.org/abs/1105.2073} {arXiv:1105.2073
  [hep-ph]} \BibitemShut {NoStop}%
\bibitem [{\citenamefont {Fan}\ \emph {et~al.}(2014)\citenamefont {Fan},
  \citenamefont {Katz},\ and\ \citenamefont {Shelton}}]{Fan:2013bea}%
  \BibitemOpen
  \bibfield  {author} {\bibinfo {author} {\bibfnamefont {J.}~\bibnamefont
  {Fan}}, \bibinfo {author} {\bibfnamefont {A.}~\bibnamefont {Katz}},\ and\
  \bibinfo {author} {\bibfnamefont {J.}~\bibnamefont {Shelton}},\ }\href
  {https://doi.org/10.1088/1475-7516/2014/06/059} {\bibfield  {journal}
  {\bibinfo  {journal} {JCAP}\ }\textbf {\bibinfo {volume} {06}},\ \bibinfo
  {pages} {059}},\ \Eprint {https://arxiv.org/abs/1312.1336} {arXiv:1312.1336
  [hep-ph]} \BibitemShut {NoStop}%
\bibitem [{\citenamefont {Fan}\ \emph {et~al.}(2013{\natexlab{a}})\citenamefont
  {Fan}, \citenamefont {Katz}, \citenamefont {Randall},\ and\ \citenamefont
  {Reece}}]{Fan:2013yva}%
  \BibitemOpen
  \bibfield  {author} {\bibinfo {author} {\bibfnamefont {J.}~\bibnamefont
  {Fan}}, \bibinfo {author} {\bibfnamefont {A.}~\bibnamefont {Katz}}, \bibinfo
  {author} {\bibfnamefont {L.}~\bibnamefont {Randall}},\ and\ \bibinfo {author}
  {\bibfnamefont {M.}~\bibnamefont {Reece}},\ }\href
  {https://doi.org/10.1016/j.dark.2013.07.001} {\bibfield  {journal} {\bibinfo
  {journal} {Phys. Dark Univ.}\ }\textbf {\bibinfo {volume} {2}},\ \bibinfo
  {pages} {139} (\bibinfo {year} {2013}{\natexlab{a}})},\ \Eprint
  {https://arxiv.org/abs/1303.1521} {arXiv:1303.1521 [astro-ph.CO]}
  \BibitemShut {NoStop}%
\bibitem [{\citenamefont {Fan}\ \emph {et~al.}(2013{\natexlab{b}})\citenamefont
  {Fan}, \citenamefont {Katz}, \citenamefont {Randall},\ and\ \citenamefont
  {Reece}}]{Fan:2013tia}%
  \BibitemOpen
  \bibfield  {author} {\bibinfo {author} {\bibfnamefont {J.}~\bibnamefont
  {Fan}}, \bibinfo {author} {\bibfnamefont {A.}~\bibnamefont {Katz}}, \bibinfo
  {author} {\bibfnamefont {L.}~\bibnamefont {Randall}},\ and\ \bibinfo {author}
  {\bibfnamefont {M.}~\bibnamefont {Reece}},\ }\href
  {https://doi.org/10.1103/PhysRevLett.110.211302} {\bibfield  {journal}
  {\bibinfo  {journal} {Phys. Rev. Lett.}\ }\textbf {\bibinfo {volume} {110}},\
  \bibinfo {pages} {211302} (\bibinfo {year} {2013}{\natexlab{b}})},\ \Eprint
  {https://arxiv.org/abs/1303.3271} {arXiv:1303.3271 [hep-ph]} \BibitemShut
  {NoStop}%
\bibitem [{\citenamefont {Ghalsasi}\ and\ \citenamefont
  {McQuinn}(2018)}]{Ghalsasi:2017jna}%
  \BibitemOpen
  \bibfield  {author} {\bibinfo {author} {\bibfnamefont {A.}~\bibnamefont
  {Ghalsasi}}\ and\ \bibinfo {author} {\bibfnamefont {M.}~\bibnamefont
  {McQuinn}},\ }\href {https://doi.org/10.1103/PhysRevD.97.123018} {\bibfield
  {journal} {\bibinfo  {journal} {Phys. Rev. D}\ }\textbf {\bibinfo {volume}
  {97}},\ \bibinfo {pages} {123018} (\bibinfo {year} {2018})},\ \Eprint
  {https://arxiv.org/abs/1712.04779} {arXiv:1712.04779 [astro-ph.GA]}
  \BibitemShut {NoStop}%
\bibitem [{\citenamefont {Dehnen}\ and\ \citenamefont
  {Binney}(1998)}]{Dehnen:1997cq}%
  \BibitemOpen
  \bibfield  {author} {\bibinfo {author} {\bibfnamefont {W.}~\bibnamefont
  {Dehnen}}\ and\ \bibinfo {author} {\bibfnamefont {J.}~\bibnamefont
  {Binney}},\ }\href {https://doi.org/10.1046/j.1365-8711.1998.01600.x}
  {\bibfield  {journal} {\bibinfo  {journal} {Mon. Not. Roy. Astron. Soc.}\
  }\textbf {\bibinfo {volume} {298}},\ \bibinfo {pages} {387} (\bibinfo {year}
  {1998})},\ \Eprint {https://arxiv.org/abs/astro-ph/9710077}
  {arXiv:astro-ph/9710077} \BibitemShut {NoStop}%
\bibitem [{\citenamefont {Lopez-Santiago}\ \emph {et~al.}(2006)\citenamefont
  {Lopez-Santiago}, \citenamefont {Montes}, \citenamefont {Crespo-Chacon},\
  and\ \citenamefont {Fernandez-Figueroa}}]{Lopez-Santiago:2006kjq}%
  \BibitemOpen
  \bibfield  {author} {\bibinfo {author} {\bibfnamefont {J.}~\bibnamefont
  {Lopez-Santiago}}, \bibinfo {author} {\bibfnamefont {D.}~\bibnamefont
  {Montes}}, \bibinfo {author} {\bibfnamefont {I.}~\bibnamefont
  {Crespo-Chacon}},\ and\ \bibinfo {author} {\bibfnamefont {M.~J.}\
  \bibnamefont {Fernandez-Figueroa}},\ }\href {https://doi.org/10.1086/503183}
  {\bibfield  {journal} {\bibinfo  {journal} {Astrophys. J.}\ }\textbf
  {\bibinfo {volume} {643}},\ \bibinfo {pages} {1160} (\bibinfo {year}
  {2006})},\ \Eprint {https://arxiv.org/abs/astro-ph/0601573}
  {arXiv:astro-ph/0601573} \BibitemShut {NoStop}%
\bibitem [{\citenamefont {Fung}\ \emph {et~al.}(2024)\citenamefont {Fung},
  \citenamefont {Heeba}, \citenamefont {Liu}, \citenamefont {Muralidharan},
  \citenamefont {Schutz},\ and\ \citenamefont {Vincent}}]{Fung:2023euv}%
  \BibitemOpen
  \bibfield  {author} {\bibinfo {author} {\bibfnamefont {A.}~\bibnamefont
  {Fung}}, \bibinfo {author} {\bibfnamefont {S.}~\bibnamefont {Heeba}},
  \bibinfo {author} {\bibfnamefont {Q.}~\bibnamefont {Liu}}, \bibinfo {author}
  {\bibfnamefont {V.}~\bibnamefont {Muralidharan}}, \bibinfo {author}
  {\bibfnamefont {K.}~\bibnamefont {Schutz}},\ and\ \bibinfo {author}
  {\bibfnamefont {A.~C.}\ \bibnamefont {Vincent}},\ }\href
  {https://doi.org/10.1103/PhysRevD.109.083011} {\bibfield  {journal} {\bibinfo
   {journal} {Phys. Rev. D}\ }\textbf {\bibinfo {volume} {109}},\ \bibinfo
  {pages} {083011} (\bibinfo {year} {2024})},\ \Eprint
  {https://arxiv.org/abs/2309.06465} {arXiv:2309.06465 [hep-ph]} \BibitemShut
  {NoStop}%
\bibitem [{\citenamefont {Clowe}\ \emph {et~al.}(2006)\citenamefont {Clowe},
  \citenamefont {Bradac}, \citenamefont {Gonzalez}, \citenamefont {Markevitch},
  \citenamefont {Randall}, \citenamefont {Jones},\ and\ \citenamefont
  {Zaritsky}}]{Clowe:2006eq}%
  \BibitemOpen
  \bibfield  {author} {\bibinfo {author} {\bibfnamefont {D.}~\bibnamefont
  {Clowe}}, \bibinfo {author} {\bibfnamefont {M.}~\bibnamefont {Bradac}},
  \bibinfo {author} {\bibfnamefont {A.~H.}\ \bibnamefont {Gonzalez}}, \bibinfo
  {author} {\bibfnamefont {M.}~\bibnamefont {Markevitch}}, \bibinfo {author}
  {\bibfnamefont {S.~W.}\ \bibnamefont {Randall}}, \bibinfo {author}
  {\bibfnamefont {C.}~\bibnamefont {Jones}},\ and\ \bibinfo {author}
  {\bibfnamefont {D.}~\bibnamefont {Zaritsky}},\ }\href
  {https://doi.org/10.1086/508162} {\bibfield  {journal} {\bibinfo  {journal}
  {Astrophys. J. Lett.}\ }\textbf {\bibinfo {volume} {648}},\ \bibinfo {pages}
  {L109} (\bibinfo {year} {2006})},\ \Eprint
  {https://arxiv.org/abs/astro-ph/0608407} {arXiv:astro-ph/0608407}
  \BibitemShut {NoStop}%
\bibitem [{\citenamefont {Smith}\ \emph {et~al.}(2007)\citenamefont {Smith}
  \emph {et~al.}}]{Smith:2006ym}%
  \BibitemOpen
  \bibfield  {author} {\bibinfo {author} {\bibfnamefont {M.~C.}\ \bibnamefont
  {Smith}} \emph {et~al.},\ }\href
  {https://doi.org/10.1111/j.1365-2966.2007.11964.x} {\bibfield  {journal}
  {\bibinfo  {journal} {Mon. Not. Roy. Astron. Soc.}\ }\textbf {\bibinfo
  {volume} {379}},\ \bibinfo {pages} {755} (\bibinfo {year} {2007})},\ \Eprint
  {https://arxiv.org/abs/astro-ph/0611671} {arXiv:astro-ph/0611671}
  \BibitemShut {NoStop}%
\bibitem [{\citenamefont {Nesti}\ and\ \citenamefont
  {Salucci}(2013)}]{Nesti:2013uwa}%
  \BibitemOpen
  \bibfield  {author} {\bibinfo {author} {\bibfnamefont {F.}~\bibnamefont
  {Nesti}}\ and\ \bibinfo {author} {\bibfnamefont {P.}~\bibnamefont
  {Salucci}},\ }\href {https://doi.org/10.1088/1475-7516/2013/07/016}
  {\bibfield  {journal} {\bibinfo  {journal} {JCAP}\ }\textbf {\bibinfo
  {volume} {07}},\ \bibinfo {pages} {016}},\ \Eprint
  {https://arxiv.org/abs/1304.5127} {arXiv:1304.5127 [astro-ph.GA]}
  \BibitemShut {NoStop}%
\bibitem [{\citenamefont {Cyr-Racine}\ and\ \citenamefont
  {Sigurdson}(2013)}]{Cyr-Racine:2012tfp}%
  \BibitemOpen
  \bibfield  {author} {\bibinfo {author} {\bibfnamefont {F.-Y.}\ \bibnamefont
  {Cyr-Racine}}\ and\ \bibinfo {author} {\bibfnamefont {K.}~\bibnamefont
  {Sigurdson}},\ }\href {https://doi.org/10.1103/PhysRevD.87.103515} {\bibfield
   {journal} {\bibinfo  {journal} {Phys. Rev. D}\ }\textbf {\bibinfo {volume}
  {87}},\ \bibinfo {pages} {103515} (\bibinfo {year} {2013})},\ \Eprint
  {https://arxiv.org/abs/1209.5752} {arXiv:1209.5752 [astro-ph.CO]}
  \BibitemShut {NoStop}%
\bibitem [{\citenamefont {Yuan}\ \emph {et~al.}(2026)\citenamefont {Yuan},
  \citenamefont {Gemmell}, \citenamefont {Rogers}, \citenamefont {Barron},
  \citenamefont {Roy}, \citenamefont {Curtin},\ and\ \citenamefont
  {Murray}}]{Yuan:2026zlr}%
  \BibitemOpen
  \bibfield  {author} {\bibinfo {author} {\bibfnamefont {Z.}~\bibnamefont
  {Yuan}}, \bibinfo {author} {\bibfnamefont {C.}~\bibnamefont {Gemmell}},
  \bibinfo {author} {\bibfnamefont {K.~K.}\ \bibnamefont {Rogers}}, \bibinfo
  {author} {\bibfnamefont {J.}~\bibnamefont {Barron}}, \bibinfo {author}
  {\bibfnamefont {S.}~\bibnamefont {Roy}}, \bibinfo {author} {\bibfnamefont
  {D.}~\bibnamefont {Curtin}},\ and\ \bibinfo {author} {\bibfnamefont
  {N.}~\bibnamefont {Murray}},\ }\href@noop {} {\bibinfo {title} {{Strongest
  constraints on dark acoustic oscillations from the Lyman-alpha forest}}}
  (\bibinfo {year} {2026}),\ \Eprint {https://arxiv.org/abs/2606.28482}
  {arXiv:2606.28482 [astro-ph.CO]} \BibitemShut {NoStop}%
\bibitem [{\citenamefont {Rosenberg}\ and\ \citenamefont
  {Fan}(2017)}]{Rosenberg:2017qia}%
  \BibitemOpen
  \bibfield  {author} {\bibinfo {author} {\bibfnamefont {E.}~\bibnamefont
  {Rosenberg}}\ and\ \bibinfo {author} {\bibfnamefont {J.}~\bibnamefont
  {Fan}},\ }\href {https://doi.org/10.1103/PhysRevD.96.123001} {\bibfield
  {journal} {\bibinfo  {journal} {Phys. Rev. D}\ }\textbf {\bibinfo {volume}
  {96}},\ \bibinfo {pages} {123001} (\bibinfo {year} {2017})},\ \Eprint
  {https://arxiv.org/abs/1705.10341} {arXiv:1705.10341 [astro-ph.GA]}
  \BibitemShut {NoStop}%
\bibitem [{\citenamefont {Smirnov}\ and\ \citenamefont
  {Reiss}(2001)}]{smirnov2001physics}%
  \BibitemOpen
  \bibfield  {author} {\bibinfo {author} {\bibfnamefont {B.}~\bibnamefont
  {Smirnov}}\ and\ \bibinfo {author} {\bibfnamefont {H.}~\bibnamefont
  {Reiss}},\ }\href {https://books.google.mw/books?id=Gx0TVuJbrBsC} {\emph
  {\bibinfo {title} {Physics of Ionized Gases}}},\ Wiley-Interscience
  publication\ (\bibinfo  {publisher} {Wiley},\ \bibinfo {year}
  {2001})\BibitemShut {NoStop}%
\bibitem [{\citenamefont {Swanson}(2008)}]{swanson2008plasma}%
  \BibitemOpen
  \bibfield  {author} {\bibinfo {author} {\bibfnamefont {D.~G.}\ \bibnamefont
  {Swanson}},\ }\href {https://doi.org/10.1201/b15901} {\emph {\bibinfo {title}
  {Plasma Kinetic Theory}}}\ (\bibinfo  {publisher} {CRC Press},\ \bibinfo
  {year} {2008})\BibitemShut {NoStop}%
\bibitem [{\citenamefont {Cline}\ \emph {et~al.}(2014)\citenamefont {Cline},
  \citenamefont {Liu}, \citenamefont {Moore},\ and\ \citenamefont
  {Xue}}]{Cline:2013pca}%
  \BibitemOpen
  \bibfield  {author} {\bibinfo {author} {\bibfnamefont {J.~M.}\ \bibnamefont
  {Cline}}, \bibinfo {author} {\bibfnamefont {Z.}~\bibnamefont {Liu}}, \bibinfo
  {author} {\bibfnamefont {G.}~\bibnamefont {Moore}},\ and\ \bibinfo {author}
  {\bibfnamefont {W.}~\bibnamefont {Xue}},\ }\href
  {https://doi.org/10.1103/PhysRevD.89.043514} {\bibfield  {journal} {\bibinfo
  {journal} {Phys. Rev. D}\ }\textbf {\bibinfo {volume} {89}},\ \bibinfo
  {pages} {043514} (\bibinfo {year} {2014})},\ \Eprint
  {https://arxiv.org/abs/1311.6468} {arXiv:1311.6468 [hep-ph]} \BibitemShut
  {NoStop}%
\bibitem [{\citenamefont {Hinton}(1983)}]{Hinton1983}%
  \BibitemOpen
  \bibfield  {author} {\bibinfo {author} {\bibfnamefont {F.~L.}\ \bibnamefont
  {Hinton}},\ }in\ \href@noop {} {\emph {\bibinfo {booktitle} {Handbook of
  Plasma Physics, Vol.1: Basic Plasma Physics I}}},\ \bibinfo {editor} {edited
  by\ \bibinfo {editor} {\bibfnamefont {A.~A.}\ \bibnamefont {Galeev}}\ and\
  \bibinfo {editor} {\bibfnamefont {R.~N.}\ \bibnamefont {Sudan}}}\ (\bibinfo
  {publisher} {North-Holland},\ \bibinfo {address} {Amsterdam},\ \bibinfo
  {year} {1983})\ pp.\ \bibinfo {pages} {147--197},\ \bibinfo {note} {series
  eds. M.~N. Rosenbluth and R.~Z. Sagdeev}\BibitemShut {NoStop}%
\bibitem [{\citenamefont {Chapman}\ and\ \citenamefont
  {Cowling}(1990)}]{chapman1990mathematical}%
  \BibitemOpen
  \bibfield  {author} {\bibinfo {author} {\bibfnamefont {S.}~\bibnamefont
  {Chapman}}\ and\ \bibinfo {author} {\bibfnamefont {T.}~\bibnamefont
  {Cowling}},\ }\href {https://books.google.ca/books?id=Cbp5JP2OTrwC} {\emph
  {\bibinfo {title} {The Mathematical Theory of Non-uniform Gases}}},\
  Cambridge Mathematical Library\ (\bibinfo  {publisher} {Cambridge University
  Press},\ \bibinfo {year} {1990})\BibitemShut {NoStop}%
\bibitem [{\citenamefont {Leane}\ and\ \citenamefont
  {Smirnov}(2023)}]{leane2023floatingdarkmattercelestial}%
  \BibitemOpen
  \bibfield  {author} {\bibinfo {author} {\bibfnamefont {R.~K.}\ \bibnamefont
  {Leane}}\ and\ \bibinfo {author} {\bibfnamefont {J.}~\bibnamefont
  {Smirnov}},\ }\href {https://arxiv.org/abs/2209.09834} {\bibinfo {title}
  {Floating dark matter in celestial bodies}} (\bibinfo {year} {2023}),\
  \Eprint {https://arxiv.org/abs/2209.09834} {arXiv:2209.09834 [hep-ph]}
  \BibitemShut {NoStop}%
\bibitem [{\citenamefont {Hirschfelder}\ \emph {et~al.}(1954)\citenamefont
  {Hirschfelder}, \citenamefont {Curtiss},\ and\ \citenamefont
  {Bird}}]{hirschfelder1954molecular}%
  \BibitemOpen
  \bibfield  {author} {\bibinfo {author} {\bibfnamefont {J.}~\bibnamefont
  {Hirschfelder}}, \bibinfo {author} {\bibfnamefont {C.}~\bibnamefont
  {Curtiss}},\ and\ \bibinfo {author} {\bibfnamefont {R.}~\bibnamefont
  {Bird}},\ }\href {https://books.google.ca/books?id=MKnQAAAAMAAJ} {\emph
  {\bibinfo {title} {The Molecular Theory of Gases and Liquids}}},\ Raymond F.
  Boyer Library Collection\ (\bibinfo  {publisher} {Wiley},\ \bibinfo {year}
  {1954})\BibitemShut {NoStop}%
\bibitem [{\citenamefont {Jeans}(1915)}]{Jeans1915}%
  \BibitemOpen
  \bibfield  {author} {\bibinfo {author} {\bibfnamefont {J.~H.}\ \bibnamefont
  {Jeans}},\ }\href {https://doi.org/10.1093/mnras/76.2.70} {\bibfield
  {journal} {\bibinfo  {journal} {Monthly Notices of the Royal Astronomical
  Society}\ }\textbf {\bibinfo {volume} {76}},\ \bibinfo {pages} {70} (\bibinfo
  {year} {1915})}\BibitemShut {NoStop}%
\bibitem [{\citenamefont {Foot}(2019)}]{Foot:2018jpo}%
  \BibitemOpen
  \bibfield  {author} {\bibinfo {author} {\bibfnamefont {R.}~\bibnamefont
  {Foot}},\ }\href {https://doi.org/10.1016/j.physletb.2018.12.063} {\bibfield
  {journal} {\bibinfo  {journal} {Phys. Lett. B}\ }\textbf {\bibinfo {volume}
  {789}},\ \bibinfo {pages} {592} (\bibinfo {year} {2019})},\ \Eprint
  {https://arxiv.org/abs/1806.04293} {arXiv:1806.04293 [hep-ph]} \BibitemShut
  {NoStop}%
\bibitem [{\citenamefont {Akerib}\ \emph {et~al.}(2020)\citenamefont {Akerib}
  \emph {et~al.}}]{LUX:2019gwa}%
  \BibitemOpen
  \bibfield  {author} {\bibinfo {author} {\bibfnamefont {D.~S.}\ \bibnamefont
  {Akerib}} \emph {et~al.} (\bibinfo {collaboration} {LUX}),\ }\href
  {https://doi.org/10.1103/PhysRevD.101.012003} {\bibfield  {journal} {\bibinfo
   {journal} {Phys. Rev. D}\ }\textbf {\bibinfo {volume} {101}},\ \bibinfo
  {pages} {012003} (\bibinfo {year} {2020})},\ \Eprint
  {https://arxiv.org/abs/1908.03479} {arXiv:1908.03479 [hep-ex]} \BibitemShut
  {NoStop}%
\bibitem [{\citenamefont {Beram}\ and\ \citenamefont
  {Vincent}(2025)}]{Beram:2025dly}%
  \BibitemOpen
  \bibfield  {author} {\bibinfo {author} {\bibfnamefont {S.}~\bibnamefont
  {Beram}}\ and\ \bibinfo {author} {\bibfnamefont {A.~C.}\ \bibnamefont
  {Vincent}},\ }\href@noop {} {\bibinfo {title} {{Asteroseismological
  constraints on--and hints of--dark matter interactions}}} (\bibinfo {year}
  {2025}),\ \Eprint {https://arxiv.org/abs/2505.07948} {arXiv:2505.07948
  [hep-ph]} \BibitemShut {NoStop}%
\bibitem [{\citenamefont {Banks}\ \emph {et~al.}(2025)\citenamefont {Banks},
  \citenamefont {Beram}, \citenamefont {Reid},\ and\ \citenamefont
  {Vincent}}]{Banks:2024eag}%
  \BibitemOpen
  \bibfield  {author} {\bibinfo {author} {\bibfnamefont {H.}~\bibnamefont
  {Banks}}, \bibinfo {author} {\bibfnamefont {S.}~\bibnamefont {Beram}},
  \bibinfo {author} {\bibfnamefont {R.}~\bibnamefont {Reid}},\ and\ \bibinfo
  {author} {\bibfnamefont {A.~C.}\ \bibnamefont {Vincent}},\ }\href
  {https://doi.org/10.1088/1475-7516/2025/06/047} {\bibfield  {journal}
  {\bibinfo  {journal} {JCAP}\ }\textbf {\bibinfo {volume} {06}},\ \bibinfo
  {pages} {047}},\ \Eprint {https://arxiv.org/abs/2412.14342} {arXiv:2412.14342
  [hep-ph]} \BibitemShut {NoStop}%
\bibitem [{\citenamefont {Emken}\ \emph {et~al.}(2024)\citenamefont {Emken},
  \citenamefont {Essig},\ and\ \citenamefont {Xu}}]{Emken:2024nox}%
  \BibitemOpen
  \bibfield  {author} {\bibinfo {author} {\bibfnamefont {T.}~\bibnamefont
  {Emken}}, \bibinfo {author} {\bibfnamefont {R.}~\bibnamefont {Essig}},\ and\
  \bibinfo {author} {\bibfnamefont {H.}~\bibnamefont {Xu}},\ }\href
  {https://doi.org/10.1088/1475-7516/2024/07/023} {\bibfield  {journal}
  {\bibinfo  {journal} {JCAP}\ }\textbf {\bibinfo {volume} {07}},\ \bibinfo
  {pages} {023}},\ \Eprint {https://arxiv.org/abs/2404.10066} {arXiv:2404.10066
  [hep-ph]} \BibitemShut {NoStop}%
\bibitem [{\citenamefont {An}\ \emph {et~al.}(2018)\citenamefont {An},
  \citenamefont {Pospelov}, \citenamefont {Pradler},\ and\ \citenamefont
  {Ritz}}]{An:2017ojc}%
  \BibitemOpen
  \bibfield  {author} {\bibinfo {author} {\bibfnamefont {H.}~\bibnamefont
  {An}}, \bibinfo {author} {\bibfnamefont {M.}~\bibnamefont {Pospelov}},
  \bibinfo {author} {\bibfnamefont {J.}~\bibnamefont {Pradler}},\ and\ \bibinfo
  {author} {\bibfnamefont {A.}~\bibnamefont {Ritz}},\ }\href
  {https://doi.org/10.1103/PhysRevLett.120.141801} {\bibfield  {journal}
  {\bibinfo  {journal} {Phys. Rev. Lett.}\ }\textbf {\bibinfo {volume} {120}},\
  \bibinfo {pages} {141801} (\bibinfo {year} {2018})},\ \bibinfo {note}
  {[Erratum: Phys.Rev.Lett. 121, 259903 (2018)]},\ \Eprint
  {https://arxiv.org/abs/1708.03642} {arXiv:1708.03642 [hep-ph]} \BibitemShut
  {NoStop}%
\bibitem [{\citenamefont {Emken}\ \emph {et~al.}(2018)\citenamefont {Emken},
  \citenamefont {Kouvaris},\ and\ \citenamefont {Nielsen}}]{Emken:2017hnp}%
  \BibitemOpen
  \bibfield  {author} {\bibinfo {author} {\bibfnamefont {T.}~\bibnamefont
  {Emken}}, \bibinfo {author} {\bibfnamefont {C.}~\bibnamefont {Kouvaris}},\
  and\ \bibinfo {author} {\bibfnamefont {N.~G.}\ \bibnamefont {Nielsen}},\
  }\href {https://doi.org/10.1103/PhysRevD.97.063007} {\bibfield  {journal}
  {\bibinfo  {journal} {Phys. Rev. D}\ }\textbf {\bibinfo {volume} {97}},\
  \bibinfo {pages} {063007} (\bibinfo {year} {2018})},\ \Eprint
  {https://arxiv.org/abs/1709.06573} {arXiv:1709.06573 [hep-ph]} \BibitemShut
  {NoStop}%
\bibitem [{\citenamefont {Emken}(2019)}]{Emken:2019hgy}%
  \BibitemOpen
  \bibfield  {author} {\bibinfo {author} {\bibfnamefont {T.}~\bibnamefont
  {Emken}},\ }\emph {\bibinfo {title} {{Dark Matter in the Earth and the Sun:
  Simulating Underground Scatterings for the Direct Detection of Low-Mass Dark
  Matter}}},\ \href@noop {} {Ph.D. thesis},\ \bibinfo  {school} {Odense U.,
  Southern Denmark U., CP3-Origins} (\bibinfo {year} {2019}),\ \Eprint
  {https://arxiv.org/abs/1906.07541} {arXiv:1906.07541 [hep-ph]} \BibitemShut
  {NoStop}%
\bibitem [{\citenamefont {Chen}\ \emph {et~al.}(2021)\citenamefont {Chen},
  \citenamefont {Cui}, \citenamefont {Shu}, \citenamefont {Xue}, \citenamefont
  {Yuan},\ and\ \citenamefont {Yuan}}]{Chen:2020gcl}%
  \BibitemOpen
  \bibfield  {author} {\bibinfo {author} {\bibfnamefont {Y.}~\bibnamefont
  {Chen}}, \bibinfo {author} {\bibfnamefont {M.-Y.}\ \bibnamefont {Cui}},
  \bibinfo {author} {\bibfnamefont {J.}~\bibnamefont {Shu}}, \bibinfo {author}
  {\bibfnamefont {X.}~\bibnamefont {Xue}}, \bibinfo {author} {\bibfnamefont
  {G.-W.}\ \bibnamefont {Yuan}},\ and\ \bibinfo {author} {\bibfnamefont
  {Q.}~\bibnamefont {Yuan}},\ }\href {https://doi.org/10.1007/JHEP04(2021)282}
  {\bibfield  {journal} {\bibinfo  {journal} {JHEP}\ }\textbf {\bibinfo
  {volume} {04}},\ \bibinfo {pages} {282}},\ \Eprint
  {https://arxiv.org/abs/2006.12447} {arXiv:2006.12447 [hep-ph]} \BibitemShut
  {NoStop}%
\bibitem [{\citenamefont {Emken}(2022)}]{Emken:2021lgc}%
  \BibitemOpen
  \bibfield  {author} {\bibinfo {author} {\bibfnamefont {T.}~\bibnamefont
  {Emken}},\ }\href {https://doi.org/10.1103/PhysRevD.105.063020} {\bibfield
  {journal} {\bibinfo  {journal} {Phys. Rev. D}\ }\textbf {\bibinfo {volume}
  {105}},\ \bibinfo {pages} {063020} (\bibinfo {year} {2022})},\ \Eprint
  {https://arxiv.org/abs/2102.12483} {arXiv:2102.12483 [hep-ph]} \BibitemShut
  {NoStop}%
\bibitem [{\citenamefont {An}\ \emph {et~al.}(2021)\citenamefont {An},
  \citenamefont {Nie}, \citenamefont {Pospelov}, \citenamefont {Pradler},\ and\
  \citenamefont {Ritz}}]{An:2021qdl}%
  \BibitemOpen
  \bibfield  {author} {\bibinfo {author} {\bibfnamefont {H.}~\bibnamefont
  {An}}, \bibinfo {author} {\bibfnamefont {H.}~\bibnamefont {Nie}}, \bibinfo
  {author} {\bibfnamefont {M.}~\bibnamefont {Pospelov}}, \bibinfo {author}
  {\bibfnamefont {J.}~\bibnamefont {Pradler}},\ and\ \bibinfo {author}
  {\bibfnamefont {A.}~\bibnamefont {Ritz}},\ }\href
  {https://doi.org/10.1103/PhysRevD.104.103026} {\bibfield  {journal} {\bibinfo
   {journal} {Phys. Rev. D}\ }\textbf {\bibinfo {volume} {104}},\ \bibinfo
  {pages} {103026} (\bibinfo {year} {2021})},\ \Eprint
  {https://arxiv.org/abs/2108.10332} {arXiv:2108.10332 [hep-ph]} \BibitemShut
  {NoStop}%
\bibitem [{\citenamefont {Zhang}\ \emph {et~al.}(2024)\citenamefont {Zhang}
  \emph {et~al.}}]{CDEX:2023wfz}%
  \BibitemOpen
  \bibfield  {author} {\bibinfo {author} {\bibfnamefont {Z.~Y.}\ \bibnamefont
  {Zhang}} \emph {et~al.} (\bibinfo {collaboration} {CDEX}),\ }\href
  {https://doi.org/10.1103/PhysRevLett.132.171001} {\bibfield  {journal}
  {\bibinfo  {journal} {Phys. Rev. Lett.}\ }\textbf {\bibinfo {volume} {132}},\
  \bibinfo {pages} {171001} (\bibinfo {year} {2024})},\ \Eprint
  {https://arxiv.org/abs/2309.14982} {arXiv:2309.14982 [hep-ex]} \BibitemShut
  {NoStop}%
\bibitem [{\citenamefont {Liang}\ and\ \citenamefont
  {Zhang}(2023)}]{Liang:2023ira}%
  \BibitemOpen
  \bibfield  {author} {\bibinfo {author} {\bibfnamefont {Z.-L.}\ \bibnamefont
  {Liang}}\ and\ \bibinfo {author} {\bibfnamefont {P.}~\bibnamefont {Zhang}},\
  }\href {https://doi.org/10.1088/1475-7516/2023/12/009} {\bibfield  {journal}
  {\bibinfo  {journal} {JCAP}\ }\textbf {\bibinfo {volume} {12}},\ \bibinfo
  {pages} {009}},\ \Eprint {https://arxiv.org/abs/2307.08546} {arXiv:2307.08546
  [hep-ph]} \BibitemShut {NoStop}%
\bibitem [{\citenamefont {Aggarwal}\ \emph {et~al.}(2025)\citenamefont
  {Aggarwal} \emph {et~al.}}]{DAMIC-M:2025luv}%
  \BibitemOpen
  \bibfield  {author} {\bibinfo {author} {\bibfnamefont {K.}~\bibnamefont
  {Aggarwal}} \emph {et~al.} (\bibinfo {collaboration} {DAMIC-M}),\ }\href
  {https://doi.org/10.1103/2tcc-bqck} {\bibfield  {journal} {\bibinfo
  {journal} {Phys. Rev. Lett.}\ }\textbf {\bibinfo {volume} {135}},\ \bibinfo
  {pages} {071002} (\bibinfo {year} {2025})},\ \Eprint
  {https://arxiv.org/abs/2503.14617} {arXiv:2503.14617 [hep-ex]} \BibitemShut
  {NoStop}%
\bibitem [{\citenamefont {Aalbers}\ \emph {et~al.}(2025)\citenamefont {Aalbers}
  \emph {et~al.}}]{LZ:2024zvo}%
  \BibitemOpen
  \bibfield  {author} {\bibinfo {author} {\bibfnamefont {J.}~\bibnamefont
  {Aalbers}} \emph {et~al.} (\bibinfo {collaboration} {LZ}),\ }\href
  {https://doi.org/10.1103/4dyc-z8zf} {\bibfield  {journal} {\bibinfo
  {journal} {Phys. Rev. Lett.}\ }\textbf {\bibinfo {volume} {135}},\ \bibinfo
  {pages} {011802} (\bibinfo {year} {2025})},\ \Eprint
  {https://arxiv.org/abs/2410.17036} {arXiv:2410.17036 [hep-ex]} \BibitemShut
  {NoStop}%
\bibitem [{\citenamefont {Aguilar-Arevalo}\ \emph {et~al.}(2022)\citenamefont
  {Aguilar-Arevalo} \emph {et~al.}}]{Oscura:2022vmi}%
  \BibitemOpen
  \bibfield  {author} {\bibinfo {author} {\bibfnamefont {A.}~\bibnamefont
  {Aguilar-Arevalo}} \emph {et~al.} (\bibinfo {collaboration} {Oscura}),\
  }\href@noop {} {\bibinfo {title} {{The Oscura Experiment}}} (\bibinfo {year}
  {2022}),\ \Eprint {https://arxiv.org/abs/2202.10518} {arXiv:2202.10518
  [astro-ph.IM]} \BibitemShut {NoStop}%
\bibitem [{\citenamefont {Helm}(1956)}]{helm_FF}%
  \BibitemOpen
  \bibfield  {author} {\bibinfo {author} {\bibfnamefont {R.~H.}\ \bibnamefont
  {Helm}},\ }\href {https://doi.org/10.1103/PhysRev.104.1466} {\bibfield
  {journal} {\bibinfo  {journal} {Phys. Rev.}\ }\textbf {\bibinfo {volume}
  {104}},\ \bibinfo {pages} {1466} (\bibinfo {year} {1956})}\BibitemShut
  {NoStop}%
\bibitem [{\citenamefont {Lewin}\ and\ \citenamefont
  {Smith}(1996)}]{dm_recoil_helm_FF}%
  \BibitemOpen
  \bibfield  {author} {\bibinfo {author} {\bibfnamefont {J.}~\bibnamefont
  {Lewin}}\ and\ \bibinfo {author} {\bibfnamefont {P.}~\bibnamefont {Smith}},\
  }\href {https://doi.org/https://doi.org/10.1016/S0927-6505(96)00047-3}
  {\bibfield  {journal} {\bibinfo  {journal} {Astroparticle Physics}\ }\textbf
  {\bibinfo {volume} {6}},\ \bibinfo {pages} {87} (\bibinfo {year}
  {1996})}\BibitemShut {NoStop}%
\bibitem [{\citenamefont {O'Hare}(2021)}]{OHare:2021utq}%
  \BibitemOpen
  \bibfield  {author} {\bibinfo {author} {\bibfnamefont {C.~A.~J.}\
  \bibnamefont {O'Hare}},\ }\href
  {https://doi.org/10.1103/PhysRevLett.127.251802} {\bibfield  {journal}
  {\bibinfo  {journal} {Phys. Rev. Lett.}\ }\textbf {\bibinfo {volume} {127}},\
  \bibinfo {pages} {251802} (\bibinfo {year} {2021})},\ \Eprint
  {https://arxiv.org/abs/2109.03116} {arXiv:2109.03116 [hep-ph]} \BibitemShut
  {NoStop}%
\bibitem [{\citenamefont {Knapen}\ \emph {et~al.}(2022)\citenamefont {Knapen},
  \citenamefont {Kozaczuk},\ and\ \citenamefont {Lin}}]{Knapen_2022}%
  \BibitemOpen
  \bibfield  {author} {\bibinfo {author} {\bibfnamefont {S.}~\bibnamefont
  {Knapen}}, \bibinfo {author} {\bibfnamefont {J.}~\bibnamefont {Kozaczuk}},\
  and\ \bibinfo {author} {\bibfnamefont {T.}~\bibnamefont {Lin}},\ }\bibfield
  {journal} {\bibinfo  {journal} {Physical Review D}\ }\textbf {\bibinfo
  {volume} {105}},\ \href {https://doi.org/10.1103/physrevd.105.015014}
  {10.1103/physrevd.105.015014} (\bibinfo {year} {2022})\BibitemShut {NoStop}%
\bibitem [{\citenamefont {Essig}\ \emph {et~al.}(2018)\citenamefont {Essig},
  \citenamefont {Sholapurkar},\ and\ \citenamefont {Yu}}]{Essig:2018tss}%
  \BibitemOpen
  \bibfield  {author} {\bibinfo {author} {\bibfnamefont {R.}~\bibnamefont
  {Essig}}, \bibinfo {author} {\bibfnamefont {M.}~\bibnamefont {Sholapurkar}},\
  and\ \bibinfo {author} {\bibfnamefont {T.-T.}\ \bibnamefont {Yu}},\ }\href
  {https://doi.org/10.1103/PhysRevD.97.095029} {\bibfield  {journal} {\bibinfo
  {journal} {Phys. Rev. D}\ }\textbf {\bibinfo {volume} {97}},\ \bibinfo
  {pages} {095029} (\bibinfo {year} {2018})},\ \Eprint
  {https://arxiv.org/abs/1801.10159} {arXiv:1801.10159 [hep-ph]} \BibitemShut
  {NoStop}%
\bibitem [{\citenamefont {Workman}\ and\ \citenamefont
  {Hart}(2005)}]{mantle_composition}%
  \BibitemOpen
  \bibfield  {author} {\bibinfo {author} {\bibfnamefont {R.~K.}\ \bibnamefont
  {Workman}}\ and\ \bibinfo {author} {\bibfnamefont {S.~R.}\ \bibnamefont
  {Hart}},\ }\href {https://doi.org/https://doi.org/10.1016/j.epsl.2004.12.005}
  {\bibfield  {journal} {\bibinfo  {journal} {Earth and Planetary Science
  Letters}\ }\textbf {\bibinfo {volume} {231}},\ \bibinfo {pages} {53}
  (\bibinfo {year} {2005})}\BibitemShut {NoStop}%
\bibitem [{\citenamefont {Kahn}\ and\ \citenamefont {Lin}(2022)}]{Kahn_2022}%
  \BibitemOpen
  \bibfield  {author} {\bibinfo {author} {\bibfnamefont {Y.}~\bibnamefont
  {Kahn}}\ and\ \bibinfo {author} {\bibfnamefont {T.}~\bibnamefont {Lin}},\
  }\href {https://doi.org/10.1088/1361-6633/ac5f63} {\bibfield  {journal}
  {\bibinfo  {journal} {Reports on Progress in Physics}\ }\textbf {\bibinfo
  {volume} {85}},\ \bibinfo {pages} {066901} (\bibinfo {year}
  {2022})}\BibitemShut {NoStop}%
\bibitem [{\citenamefont {Pines}(1962)}]{pines1962many}%
  \BibitemOpen
  \bibfield  {author} {\bibinfo {author} {\bibfnamefont {D.}~\bibnamefont
  {Pines}},\ }\href {https://books.google.ca/books?id=AmMsAAAAYAAJ} {\emph
  {\bibinfo {title} {The Many-body Problem}}},\ Frontiers in physics\ (\bibinfo
   {publisher} {Benjamin},\ \bibinfo {year} {1962})\BibitemShut {NoStop}%
\bibitem [{\citenamefont {Nozi\`eres}\ and\ \citenamefont
  {Pines}(1958)}]{noziere_pines}%
  \BibitemOpen
  \bibfield  {author} {\bibinfo {author} {\bibfnamefont {P.}~\bibnamefont
  {Nozi\`eres}}\ and\ \bibinfo {author} {\bibfnamefont {D.}~\bibnamefont
  {Pines}},\ }\href {https://doi.org/10.1103/PhysRev.109.741} {\bibfield
  {journal} {\bibinfo  {journal} {Phys. Rev.}\ }\textbf {\bibinfo {volume}
  {109}},\ \bibinfo {pages} {741} (\bibinfo {year} {1958})}\BibitemShut
  {NoStop}%
\bibitem [{\citenamefont {Abe}\ \emph {et~al.}(2021)\citenamefont {Abe},
  \citenamefont {Hamaguchi},\ and\ \citenamefont {Nagata}}]{Abe_2021}%
  \BibitemOpen
  \bibfield  {author} {\bibinfo {author} {\bibfnamefont {T.}~\bibnamefont
  {Abe}}, \bibinfo {author} {\bibfnamefont {K.}~\bibnamefont {Hamaguchi}},\
  and\ \bibinfo {author} {\bibfnamefont {N.}~\bibnamefont {Nagata}},\ }\href
  {https://doi.org/10.1016/j.physletb.2021.136174} {\bibfield  {journal}
  {\bibinfo  {journal} {Physics Letters B}\ }\textbf {\bibinfo {volume}
  {815}},\ \bibinfo {pages} {136174} (\bibinfo {year} {2021})}\BibitemShut
  {NoStop}%
\bibitem [{\citenamefont {Hochberg}\ \emph {et~al.}(2021)\citenamefont
  {Hochberg}, \citenamefont {Kahn}, \citenamefont {Kurinsky}, \citenamefont
  {Lehmann}, \citenamefont {Yu},\ and\ \citenamefont
  {Berggren}}]{Hochberg_2021}%
  \BibitemOpen
  \bibfield  {author} {\bibinfo {author} {\bibfnamefont {Y.}~\bibnamefont
  {Hochberg}}, \bibinfo {author} {\bibfnamefont {Y.}~\bibnamefont {Kahn}},
  \bibinfo {author} {\bibfnamefont {N.}~\bibnamefont {Kurinsky}}, \bibinfo
  {author} {\bibfnamefont {B.~V.}\ \bibnamefont {Lehmann}}, \bibinfo {author}
  {\bibfnamefont {T.~C.}\ \bibnamefont {Yu}},\ and\ \bibinfo {author}
  {\bibfnamefont {K.~K.}\ \bibnamefont {Berggren}},\ }\bibfield  {journal}
  {\bibinfo  {journal} {Physical Review Letters}\ }\textbf {\bibinfo {volume}
  {127}},\ \href {https://doi.org/10.1103/physrevlett.127.151802}
  {10.1103/physrevlett.127.151802} (\bibinfo {year} {2021})\BibitemShut
  {NoStop}%
\bibitem [{\citenamefont {Moldabekov}\ \emph {et~al.}(2015)\citenamefont
  {Moldabekov}, \citenamefont {Ludwig}, \citenamefont {Bonitz},\ and\
  \citenamefont {Ramazanov}}]{Moldabekov_2015}%
  \BibitemOpen
  \bibfield  {author} {\bibinfo {author} {\bibfnamefont {Z.}~\bibnamefont
  {Moldabekov}}, \bibinfo {author} {\bibfnamefont {P.}~\bibnamefont {Ludwig}},
  \bibinfo {author} {\bibfnamefont {M.}~\bibnamefont {Bonitz}},\ and\ \bibinfo
  {author} {\bibfnamefont {T.}~\bibnamefont {Ramazanov}},\ }\bibfield
  {journal} {\bibinfo  {journal} {Physical Review E}\ }\textbf {\bibinfo
  {volume} {91}},\ \href {https://doi.org/10.1103/physreve.91.023102}
  {10.1103/physreve.91.023102} (\bibinfo {year} {2015})\BibitemShut {NoStop}%
\bibitem [{\citenamefont {Mermin}(1970)}]{mermin}%
  \BibitemOpen
  \bibfield  {author} {\bibinfo {author} {\bibfnamefont {N.~D.}\ \bibnamefont
  {Mermin}},\ }\href {https://doi.org/10.1103/PhysRevB.1.2362} {\bibfield
  {journal} {\bibinfo  {journal} {Phys. Rev. B}\ }\textbf {\bibinfo {volume}
  {1}},\ \bibinfo {pages} {2362} (\bibinfo {year} {1970})}\BibitemShut
  {NoStop}%
\bibitem [{\citenamefont {Bonitz}(2016)}]{bonitz2016quantum}%
  \BibitemOpen
  \bibfield  {author} {\bibinfo {author} {\bibfnamefont {M.}~\bibnamefont
  {Bonitz}},\ }\href@noop {} {\emph {\bibinfo {title} {Quantum kinetic
  theory}}},\ Vol.\ \bibinfo {volume} {412}\ (\bibinfo  {publisher}
  {Springer},\ \bibinfo {year} {2016})\BibitemShut {NoStop}%
\bibitem [{\citenamefont {Vos}\ and\ \citenamefont
  {Grande}(2019)}]{slpa_mermin_og_paper}%
  \BibitemOpen
  \bibfield  {author} {\bibinfo {author} {\bibfnamefont {M.}~\bibnamefont
  {Vos}}\ and\ \bibinfo {author} {\bibfnamefont {P.~L.}\ \bibnamefont
  {Grande}},\ }\href
  {https://doi.org/https://doi.org/10.1016/j.jpcs.2018.09.020} {\bibfield
  {journal} {\bibinfo  {journal} {Journal of Physics and Chemistry of Solids}\
  }\textbf {\bibinfo {volume} {124}},\ \bibinfo {pages} {242} (\bibinfo {year}
  {2019})}\BibitemShut {NoStop}%
\bibitem [{\citenamefont {Abril}\ \emph {et~al.}(1998)\citenamefont {Abril},
  \citenamefont {Garcia-Molina}, \citenamefont {Denton}, \citenamefont
  {P\'erez-P\'erez},\ and\ \citenamefont
  {Arista}}]{og_linear_combo_mermin_elf_model}%
  \BibitemOpen
  \bibfield  {author} {\bibinfo {author} {\bibfnamefont {I.}~\bibnamefont
  {Abril}}, \bibinfo {author} {\bibfnamefont {R.}~\bibnamefont
  {Garcia-Molina}}, \bibinfo {author} {\bibfnamefont {C.~D.}\ \bibnamefont
  {Denton}}, \bibinfo {author} {\bibfnamefont {F.~J.}\ \bibnamefont
  {P\'erez-P\'erez}},\ and\ \bibinfo {author} {\bibfnamefont {N.~R.}\
  \bibnamefont {Arista}},\ }\href {https://doi.org/10.1103/PhysRevA.58.357}
  {\bibfield  {journal} {\bibinfo  {journal} {Phys. Rev. A}\ }\textbf {\bibinfo
  {volume} {58}},\ \bibinfo {pages} {357} (\bibinfo {year} {1998})}\BibitemShut
  {NoStop}%
\bibitem [{\citenamefont {Vos}\ and\ \citenamefont
  {Grande}(2017)}]{kk_and_slpa}%
  \BibitemOpen
  \bibfield  {author} {\bibinfo {author} {\bibfnamefont {M.}~\bibnamefont
  {Vos}}\ and\ \bibinfo {author} {\bibfnamefont {P.~L.}\ \bibnamefont
  {Grande}},\ }\href
  {https://doi.org/https://doi.org/10.1016/j.jpcs.2016.12.015} {\bibfield
  {journal} {\bibinfo  {journal} {Journal of Physics and Chemistry of Solids}\
  }\textbf {\bibinfo {volume} {104}},\ \bibinfo {pages} {192} (\bibinfo {year}
  {2017})}\BibitemShut {NoStop}%
\bibitem [{\citenamefont {Peralta}\ \emph {et~al.}(2022)\citenamefont
  {Peralta}, \citenamefont {Fiori}, \citenamefont {Mendez},\ and\ \citenamefont
  {Montanari}}]{mermin_levine_parameter_free_elf_model}%
  \BibitemOpen
  \bibfield  {author} {\bibinfo {author} {\bibfnamefont {J.~P.}\ \bibnamefont
  {Peralta}}, \bibinfo {author} {\bibfnamefont {M.}~\bibnamefont {Fiori}},
  \bibinfo {author} {\bibfnamefont {A.~M.~P.}\ \bibnamefont {Mendez}},\ and\
  \bibinfo {author} {\bibfnamefont {C.~C.}\ \bibnamefont {Montanari}},\ }\href
  {https://doi.org/10.1103/PhysRevA.105.062814} {\bibfield  {journal} {\bibinfo
   {journal} {Phys. Rev. A}\ }\textbf {\bibinfo {volume} {105}},\ \bibinfo
  {pages} {062814} (\bibinfo {year} {2022})}\BibitemShut {NoStop}%
\bibitem [{\citenamefont {Knapen}\ \emph {et~al.}(2021)\citenamefont {Knapen},
  \citenamefont {Kozaczuk},\ and\ \citenamefont {Lin}}]{Knapen_2021}%
  \BibitemOpen
  \bibfield  {author} {\bibinfo {author} {\bibfnamefont {S.}~\bibnamefont
  {Knapen}}, \bibinfo {author} {\bibfnamefont {J.}~\bibnamefont {Kozaczuk}},\
  and\ \bibinfo {author} {\bibfnamefont {T.}~\bibnamefont {Lin}},\ }\bibfield
  {journal} {\bibinfo  {journal} {Physical Review D}\ }\textbf {\bibinfo
  {volume} {104}},\ \href {https://doi.org/10.1103/physrevd.104.015031}
  {10.1103/physrevd.104.015031} (\bibinfo {year} {2021})\BibitemShut {NoStop}%
\bibitem [{\citenamefont {Chen}\ \emph {et~al.}(1993)\citenamefont {Chen},
  \citenamefont {Kwei},\ and\ \citenamefont {Tung}}]{silicate_shell_data}%
  \BibitemOpen
  \bibfield  {author} {\bibinfo {author} {\bibfnamefont {Y.~F.}\ \bibnamefont
  {Chen}}, \bibinfo {author} {\bibfnamefont {C.~M.}\ \bibnamefont {Kwei}},\
  and\ \bibinfo {author} {\bibfnamefont {C.~J.}\ \bibnamefont {Tung}},\ }\href
  {https://doi.org/10.1103/PhysRevB.48.4373} {\bibfield  {journal} {\bibinfo
  {journal} {Phys. Rev. B}\ }\textbf {\bibinfo {volume} {48}},\ \bibinfo
  {pages} {4373} (\bibinfo {year} {1993})}\BibitemShut {NoStop}%
\bibitem [{pal(1997)}]{palik_solids_1}%
  \BibitemOpen
  in\ \href {https://doi.org/https://doi.org/10.1016/B978-012544415-6.50000-5}
  {\emph {\bibinfo {booktitle} {Handbook of Optical Constants of Solids}}},\
  \bibinfo {editor} {edited by\ \bibinfo {editor} {\bibfnamefont {E.~D.}\
  \bibnamefont {Palik}}}\ (\bibinfo  {publisher} {Academic Press},\ \bibinfo
  {address} {Burlington},\ \bibinfo {year} {1997})\ pp.\ \bibinfo {pages}
  {xv--xvi}\BibitemShut {NoStop}%
\bibitem [{\citenamefont {K{\"o}nemann}(1978)}]{etde_5770448}%
  \BibitemOpen
  \bibfield  {author} {\bibinfo {author} {\bibfnamefont {B.}~\bibnamefont
  {K{\"o}nemann}},\ }\href {https://doi.org/10.1017/S0022377800021334}
  {\bibfield  {journal} {\bibinfo  {journal} {Journal of Plasma Physics}\
  }\textbf {\bibinfo {volume} {20}},\ \bibinfo {pages} {17} (\bibinfo {year}
  {1978})}\BibitemShut {NoStop}%
\bibitem [{\citenamefont {Riemann}(1991)}]{KRiemann_1991}%
  \BibitemOpen
  \bibfield  {author} {\bibinfo {author} {\bibfnamefont {K.~U.}\ \bibnamefont
  {Riemann}},\ }\href {https://doi.org/10.1088/0022-3727/24/4/001} {\bibfield
  {journal} {\bibinfo  {journal} {Journal of Physics D: Applied Physics}\
  }\textbf {\bibinfo {volume} {24}},\ \bibinfo {pages} {493} (\bibinfo {year}
  {1991})}\BibitemShut {NoStop}%
\bibitem [{\citenamefont {Blanco}\ and\ \citenamefont
  {Fournier}(2003)}]{S_Blanco_2003}%
  \BibitemOpen
  \bibfield  {author} {\bibinfo {author} {\bibfnamefont {S.}~\bibnamefont
  {Blanco}}\ and\ \bibinfo {author} {\bibfnamefont {R.}~\bibnamefont
  {Fournier}},\ }\href {https://doi.org/10.1209/epl/i2003-00208-x} {\bibfield
  {journal} {\bibinfo  {journal} {Europhysics Letters}\ }\textbf {\bibinfo
  {volume} {61}},\ \bibinfo {pages} {168} (\bibinfo {year} {2003})}\BibitemShut
  {NoStop}%
\end{thebibliography}%

\end{document}